\documentclass[11pt]{article}
\usepackage[T1]{fontenc}
\usepackage{lmodern}
\usepackage[margin=1in]{geometry}
\usepackage{amsmath,amssymb,amsthm,mathtools,microtype,booktabs,array,enumitem}
\usepackage[hypertexnames=false,colorlinks=true,linkcolor=blue!50!black,citecolor=blue!50!black,urlcolor=blue!50!black]{hyperref}
\usepackage{xcolor,bookmark,mathrsfs}
\allowdisplaybreaks[2]
\newtheorem{theorem}{Theorem}[section]
\newtheorem{lemma}[theorem]{Lemma}
\newtheorem{proposition}[theorem]{Proposition}
\newtheorem{corollary}[theorem]{Corollary}
\theoremstyle{definition}\newtheorem{definition}[theorem]{Definition}
\theoremstyle{remark}
\newcommand{\F}{\mathbb F}
\newcommand{\E}{\mathbb E}
\newcommand{\sig}{\sigma}
\newcommand{\rank}{\operatorname{rank}}
\newcommand{\wt}{\operatorname{wt}}
\newcommand{\im}{\operatorname{im}}
\newcommand{\Tr}{\operatorname{Tr}}
\newcommand{\ind}{\mathbf1}
\newcommand{\Prb}{\mathbb P}
\newcommand{\Sym}{\mathrm{sym}}

\DeclareMathOperator{\Bin}{Bin}
\numberwithin{equation}{section}
\begin{document}
\title{More on Correlation Bounds for Polynomials}
\author{Xin Li \thanks{
Department of Computer Science, Johns Hopkins University, \texttt{lixints@cs.jhu.edu}. 
}}
\date{} \thispagestyle{plain}
\maketitle
\begin{abstract}
We study correlation bounds between explicit Boolean functions on $n$ bits and low-degree polynomials. A recent work of Chattopadhyay, Hatami, Lee, Lovett, Tal, and Viola (ECCC 2026) proves that the XOR of majority functions on disjoint blocks has correlation \(2^{-\Omega(n/d^2)}\) with degree-\(d\) polynomials over \(\mathbb F_2\), breaking the longstanding logarithmic-degree barrier for exponentially small correlation bounds. Here we give several complementary results.

\begin{itemize}
    \item For degree $d$ polynomials, the XOR-of-Majority construction with blocks of size \(\Theta(d^2)\) achieves correlation \(2^{-\Omega(n/d^2)}\) using a function of algebraic degree \(\Theta(d^2)\) over \(\mathbb F_2\). We achieve the same correlation bound with degree \(d+1\), the minimum possible, whenever $n \geq C(d+1)^2$ for some constant $C>1$. 
    \item We show that the XOR of any symmetric functions on disjoint blocks has correlation at least $2^{-O( n/d^2)}$ with some degree $d$ polynomial over $\F_2$, thus this kind of construction cannot achieve better asymptotic bounds. This also extends to every input distribution.
    \item We show that for any $p\ge 3$ and prime power $q$ such that $\gcd(p,q)=1$, the XOR of MOD$_p$ functions on disjoint blocks of odd size $\Theta(p^2 d^2)$ has correlation $2^{-\Omega_p(n/d^2)}$ with all Boolean-valued degree-$d$ polynomials over $\F_q$. Furthermore, for $p\ge 2$ coprime to \(q\) the modular phase \(x\mapsto e^{2\pi i|x|/p}\) itself has the same asymptotic correlation bound whenever \(n\ge Cp^2d^2\) for some constant $C>1$, without an XOR of Boolean MOD functions. 
\end{itemize}

Our upper bounds rely on a filtration-based rank argument, which captures the versatile-function argument by Chattopadhyay, Hatami, Lee, Lovett, Tal, and Viola as a special case over $\F_2$, and an extension of the versatile-function argument to unbalanced functions over arbitrary fields. For the lower bounds, we combine a complex-analytic residue argument with coordinate sampling and probabilistic polynomial approximation.

\end{abstract}
\thispagestyle{empty}
\newpage\tableofcontents \thispagestyle{empty}
\newpage
\pagenumbering{arabic}

\section{Introduction}\label{sec:introduction}

Understanding how well low-degree polynomials approximate explicit
Boolean functions is a basic problem in computational complexity.
The polynomial method of Razborov and
Smolensky~\cite{Razborov87,Smolensky87,Smolensky} makes such approximation
bounds a central tool for proving circuit lower bounds. Connections with
multiparty communication, matrix rigidity, and pseudorandomness give
further reasons to seek explicit Boolean functions with very small correlation against
all low-degree polynomials, as this is a prerequisite step towards progress on several long standing problems; see~\cite{BNS92,VW08,IPV23,mainrev} and the survey \cite{Viola22} for detailed discussions.
The challenge here is quantitative: while exhibiting an explicit function of degree greater
than $d$ is easy, proving that every degree-$d$ polynomial has only
a negligible advantage in predicting it can be much harder.

Throughout this paper, we identify $\{0, 1\}^n$ with $\F_2^n$, and measure the correlation between two Boolean functions $f, g: \F_2^n\to\F_2$ as $\mathsf{Corr}(f, g):=|\E_{x\in\F_2^n}(-1)^{f(x)+g(x)}|$, where the input $x$ is chosen from the uniform distribution unless another distribution is specified. We use $\deg f$ to denote the degree of the unique multilinear polynomial over $\F_2$ representing $f$. For $f:\F_2^n\to\F_2$ and an integer
$d\ge0$, define
\begin{equation}\label{eq:intro-correlation}
 \rho_d(f)=\max_{\substack{P:\F_2^n\to\F_2\\\deg P\le d}}
 \mathsf{Corr}(f, P).
\end{equation}
Thus $\rho_d(f)\le\epsilon$ means that every degree-at-most-$d$
polynomial has correlation at most $\epsilon$ with $f$. 

\paragraph{The classical correlation bounds.}
For many years, the main explicit constructions offered two different
tradeoffs. The Razborov--Smolensky method gives
$\rho_d(\operatorname{MAJ}_n)=O(d/\sqrt n)$ for Majority on an odd
number of bits~\cite{Razborov87,Smolensky87,Smolensky}. This 
is tight up to constants in its nontrivial range, by the approximating polynomials of
Viola~\cite{Viola21}. A different line of work, based on multiparty
discrepancy and generalized inner product, gives exponential bounds:
the methods of Babai, Nisan, and Szegedy and of Chung and
Tetali~\cite{BNS92,CT93} yield the correlation bound of
$\exp[-\Omega(n/(d2^d))]$, and Viola~\cite{Viola06} obtained an
explicit function with correlation $\exp[-\Omega(n/2^d)]$. 

Similarly, modular functions have been another central source of candidate hard
functions. Bourgain~\cite{Bourgain05} proved exponential-sum bounds
for fixed-degree polynomials, and Green, Roy, and
Straubing~\cite{GRS05} supplied the argument for all coprime moduli,
including even coefficient moduli. For a fixed odd $p$, the subsequent
Gowers-norm analysis of Viola and Viola--Wigderson~\cite{Viola06,VW08}
gives bounds of the form
\[
 \max_{\deg P\le d}
 \left|\E_{x\in\F_2^n}(-1)^{P(x)}e^{2\pi i|x|/p}\right|
 \le\exp[-\Omega_p(n/4^d)].
\]
That is, the correlation is measured with a complex phase encoding $|x|\bmod p$.
It is related to the Boolean MOD function by the roots-of-unity identity:
MOD$_p := \ind[|x|\equiv0\pmod p]=p^{-1}\sum_{j=0}^{p-1}e^{2\pi i j|x|/p}$. The related Boolean MOD bounds
are often stated using a non-uniform distribution that balances the two outputs of $0$ and $1$, since under the uniform distribution a single Boolean MOD function has
nonzero bias.

The latter bounds are strong for small degrees, but their exponential
dependence on $d$ makes them ineffective around the logarithmic-degree
threshold. Before the recent work of~\cite{mainrev}, even improving
the majority bound asymptotically for degree $d\ge\log n$ was a
long-standing obstacle.

\paragraph{XOR amplification and its limitations.} Following Yao's XOR lemma \cite{Yao82}, a standard technique in complexity theory to amplify hardness is the following construction: divide the $n$ input bits into $t$ blocks of $m$ bits each, with $n=tm$. Then, take a function $f:\F_2^m\to\F_2$ as the core, and compute
\[
 f^{\oplus t}(x^{(1)},\ldots,x^{(t)})
 =\bigoplus_{i=1}^t f(x^{(i)}),
\]
on disjoint input blocks. If $f$ only has mild correlation with degree $d$ polynomials, and the test polynomial $P$ is itself a sum of separate block polynomials on the $x^{(i)}$'s, then the construction indeed decreases the correlation exponentially. However, a general
degree-$d$ test polynomial can contain monomials with inputs from several blocks, 
so a bound on $\rho_d(f)$ alone does not establish a product bound
for $\rho_d(f^{\oplus t})$.
Viola and Wigderson~\cite{VW08} proved general polynomial XOR lemmas
using norms related to Gowers uniformity, with losses exponential in
the degree. Chattopadhyay, Hatami, Hosseini, Lovett, and
Zuckerman~\cite{CHHLZ20} introduced a Fourier-analytic approach for
resilient functions and obtained bounds for XOR of majority against
constant-degree polynomials. Ivanov, Pavlovic, and
Viola~\cite{IPV23} subsequently disproved the proposed
polynomial-in-degree strengthening of the Fourier hitting-set property
underlying that approach. A separate limitation was identified by Bhowmick and
Lovett~\cite{BL15}: several earlier proof methods also apply to
nonclassical polynomials, for which logarithmic-degree obstructions
make the corresponding bounds tight. More recently, Viola \cite{Viola26XOR} gave counterexamples to near-product XOR amplification for low-degree polynomials based only on the one-copy correlation. This further motivates identifying structural hypotheses on the core that guarantee amplification.

\paragraph{Exponential bounds from XOR of majority.} In a recent breakthrough,
Chattopadhyay, Hatami, Lee, Lovett, Tal, and
Viola~\cite{mainrev} overcame the logarithmic-degree limitation by
proving that XOR of $t$ majority blocks, each of odd size $m$, has
correlation at most
\[
 \left(\frac{4d}{\sqrt m}\right)^t
\]
with every Boolean-valued degree-$d$ polynomial over any field.
Their proof handles arbitrary cross-block monomials and applies more
generally to versatile functions, such as parity when the field has odd characteristic. Taking $m$ to be a sufficiently
large constant multiple of $d^2$ then gives
$\exp[-\Omega(n/d^2)]$ correlation. By combining with previous works, their result also yields new pseudorandom
generators and circuit lower bounds~\cite{mainrev}.

\paragraph{Motivating questions and our contributions.}
The XOR of Majority result above raises several natural questions. First of all, it achieves exponentially small correlation, but the resulting hard function has a relatively large degree over $\F_2$: indeed, taking $m=\Theta(d^2)$ and applying majority results in a polynomial over $\F_2$ of degree $\Theta(d^2)$. In fact, this is also true for any versatile function core in the XOR construction. On the other hand, the work of Ben-Eliezer, Hod, and Lovett \cite{BEHL12} shows that, for \(d\le\delta n\) where $\delta>0$ is some constant, a random degree-\((d+1)\) polynomial has correlation \(2^{-\Omega(n/d)}\) with every degree-at-most-\(d\) polynomial, with very high probability. Therefore a natural question is whether we can get an explicit construction matching this bound, or, at least as good as the $2^{-\Omega(n/d^2)}$ bound.

Second, while the notion of versatile functions in \cite{mainrev} captures functions such as majority and parity over a field with odd characteristic, many natural functions (such as MOD$_p$ over $\F_2$ for an odd integer $p$) fall outside. Thus one can naturally ask what other
properties of a function can ensure such XOR based hardness amplification, or give the desired hardness directly. 

Finally, notice that majority is a symmetric function and the correlation bound of $2^{-\Omega(n/d^2)}$ is tight for XOR of majority by the approximating polynomials for Majority in \cite{Viola21}. One may ask if we can get better bounds by choosing other symmetric functions in the XOR, even without restrictions on their degrees or block sizes. In other words, is the bound $2^{-\Omega(n/d^2)}$ an inherent barrier for XOR of symmetric functions? 


In this paper we address these questions. We start by using elementary symmetric polynomials
and a multiplication-rank criterion. For an integer $D\ge0$, put
\begin{equation}\label{eq:intro-elementary}
 \sigma_{D,m}(x)=\sum_{\substack{S\subseteq[m]\\|S|=D}}
                   \prod_{i\in S}x_i\quad\text{over }\F_2.
\end{equation}
Here $[m]=\{1,\ldots,m\}$ and $\sigma_{D,m}(x)=0$ if $D>m$.\
When $D$ is a power of two, Lucas's identity gives
\begin{equation}\label{eq:intro-hamming-digit}
 \sigma_{D,m}(x)=\binom{|x|}{D}\bmod2
 =\left\lfloor\frac{|x|}{D}\right\rfloor\bmod2.
\end{equation}
Thus the function can be computed by reading one binary digit of the Hamming
weight, despite its potentially large expanded representation.
For these functions, we compute the exact degree-$(D-1)$
correlation, including after disjoint XOR. A sum/product recursion
then gives explicit homogeneous cores of every exact degree $d+1$
with correlation $\exp[-\Theta(n/d^2)]$ after amplification.
Obviously, degree $d+1$ is the minimum possible here. For the proof, we develop a general filtration based rank criterion over $\F_2$ that guarantees XOR based amplification, which also captures the versatile argument in \cite{mainrev} over $\F_2$ as a special case. Therefore, our criterion gives a direct proof of the XOR of majority bound in \cite{mainrev} as well.

We also prove that XORs of disjoint symmetric cores cannot achieve the
correlation bound $\exp[-\omega(n/d^2)]$, even if the cores may differ in
degree and size. This is a restriction on the symmetric-core
construction, as again the work~\cite{BEHL12}
shows that when \(d\le\delta n\), a random degree-$(d+1)$ polynomial has correlation
$2^{-\Omega(n/d)}$ against degree-$d$ polynomials, with very high
probability. On the other hand, our degree $d+1$
cores are generally asymmetric, but we can still construct attaining degree $d$ tests
showing that their $\exp[-\Theta(n/d^2)]$ correlation is also tight.

For every input distribution, Viola~\cite[Section~1.3, Theorem~5]{Viola22}
proved that every symmetric Boolean function on $m$ bits has correlation
at least $2^{-O(m\log^2(m)/d^2)}$ with a polynomial of degree at most
$d$ over $\F_2$, and asked whether the logarithmic loss could be removed.
We resolve this question and obtain correlation $2^{-O(m/d^2)}$ for every input distribution. Our proof uses
two-part residue tests and a sample of coordinates to locate the Hamming
weight. The probabilistic polynomials of Alman and Williams~\cite{AW}
allow the test to use this sample within the degree budget.

Finally, we extend the versatile-function XOR theorem in \cite{mainrev} to unbalanced
cores over arbitrary fields by an interpolation and balanced-extension
reduction. Applied to MOD$_p$ cores over $\F_q$, for \(p\ge3\) and \(\gcd(p,q)=1\), this gives correlation \(\exp[-\Theta(t/p)]\) when \(m\ge Cp^2d^2\) is odd, and hence also the bound $\exp[-\Theta(n/d^2)]$ by choosing $m=\Theta(d^2)$ for a fixed $p$. We also extend these to
arbitrary Boolean maps of polynomial outputs and prime-field
polynomial phases, with a dependence on field-size.
A further basis-exchange argument gives an exponentially small correlation bound for the modular phase on all input bits, without using XOR:
for fixed $p\ge2$ coprime to $q$, the phase $e^{2\pi i|x|/p}$ has
correlation $\exp[-\Omega_p(n/d^2)]$ with Boolean-valued degree-$d$
polynomials over $\F_q$, once $n\ge C_p d^2$. The constants in $\Omega_p( \cdot )$ are
independent of $q$. This includes the MOD$_p$ phase for every odd $p$ over $\F_2$, and
extends to Boolean maps of polynomial outputs and additive-character
tests over finite extension fields, with a dependence on field-size.
The roots-of-unity identity also yields exponentially small correlation
for centered MOD indicators. The precise results are given below.

\subsection{Our results}\label{subsec:intro-main-results}

We first state the exact correlation bound for elementary cores. An
integer $D$ is called dyadic if $D=2^a$ for an integer $a\ge0$. Put
\begin{equation}\label{eq:intro-eta}
 \eta(m,D)=2^{-m}\sum_{r=0}^{D-1}
       \left|\sum_{j\ge0}(-1)^j\binom m{r+jD}\right|,
\end{equation}
where binomial coefficients outside their usual range are zero.

\begin{theorem}[Exact elementary-core correlation]
\label{thm:intro-elementary}
Let $D\ge2$ be dyadic, and let $m_1,\ldots,m_t$ be nonnegative
integers. On disjoint blocks of these lengths,
\begin{equation}\label{eq:intro-exact}
 \rho_{D-1}\left(\bigoplus_{i=1}^t\sigma_{D,m_i}\right)
 =\prod_{i=1}^t\eta(m_i,D).
\end{equation}
If every $m_i\ge D^2$ and $n=\sum_i m_i$, then
\begin{equation}\label{eq:intro-dyadic}
 \rho_{D-1}\left(\bigoplus_i\sigma_{D,m_i}\right)
 \le\exp\left(-\frac{n}{2D^2}\right).
\end{equation}
\end{theorem}

Recall here $\rho_{D-1}$ measures the maximum correlation against all degree-$(D-1)$ tests. Choosing the least power of two $D>d\ge1$ gives
$D\le2d$ and correlation at most $\exp[-n/(8d^2)]$. The detailed
statement and proof appear in Theorem~\ref{thm:maincore}.

We can remove the dyadic degree restriction and obtain the following
construction with the smallest possible degree.

\begin{theorem}[Cores of every exact degree]
\label{thm:intro-exact-degree}
For every integer $s\ge1$, there is an explicit homogeneous Boolean
polynomial $F_s$ of degree exactly $s$ on $M(s)\le9s^2$ variables
such that $\rho_{s-1}(F_s)\le1/3$. Its correlation tensorizes exactly:
\[
 \rho_{s-1}(F_s^{\oplus t})=\rho_{s-1}(F_s)^t\qquad(t\ge1).
\]
Consequently, for every $d\ge1$ and $n\ge9(d+1)^2$, there is an
explicit homogeneous polynomial $H_{n,d}$ of degree exactly $d+1$
such that
\begin{equation}\label{eq:intro-exact-degree}
 \exp\left(-\frac{\pi^2n}{4(d+1)^2}\right)
 \le\rho_d(H_{n,d})
 \le\exp\left(-\frac{\ln3}{18}\frac{n}{(d+1)^2}\right).
\end{equation}
\end{theorem}

The lower bound concerns this explicit family. Random polynomials may
have much smaller correlation, as discussed above. The construction
and the attaining tests are given in Section~\ref{sec:exactdegree}.

\paragraph{A sufficient condition for arbitrary cores.}
The upper bounds above follow from a general filtration criterion proved in
Section~\ref{sec:generalcriterion}. Assign weights to a basis of the
$2^m$-dimensional Boolean function space so that multiplication by
any input coordinate raises weight by at most one. If the part of
multiplication by $f$ with the largest weight increase has rank
$\alpha 2^m$, and this increase is greater than $d$, then
\[
 \rho_d(f^{\oplus t})\le(1-2\alpha)^t.
\]

As an illustration of this general criterion, we obtain the following
majority bound as in \cite{mainrev}, by a single explicit filtration; see also
Theorem~\ref{thm:majority-filtration}. We also give an equivalent condition that counts all useful weight
gaps and an exact rank-distance formulation.\ Optimizing over these
weights gives the quantity $R_d(f)$ in
Definition~\ref{def:optimized-rank}, with
$\rho_d(f^{\oplus t})\le(1-2R_d(f))^t$.

\begin{theorem}[Disjoint XOR of majority]
\label{thm:intro-majority}
Let $m=2r+1$, $M_m(x)=\mathbf1[|x|\ge r+1]$, and
$0\le d\le r$. For every $t\ge1$,
\[
 \rho_d(M_m^{\oplus t})
 \le\left(2^{-m}\sum_{k=r-d+1}^{r+d}\binom mk\right)^t
 \le\min\{1,2d/\sqrt m\}^{\,t}.
\]
\end{theorem}

We next show that the bound
cannot be improved by using other symmetric cores.

For an input distribution $\mathcal D$, let $\rho_{d,\mathcal D}(f)$ denote
the maximum absolute correlation with a degree-at-most-$d$ polynomial
under $\mathcal D$. We retain $\rho_d(f)$ for uniform inputs.
\begin{theorem}[A lower bound for all disjoint symmetric cores]
\label{thm:intro-symmetric}
For every integer $d\ge1$ and every symmetric Boolean function $f$
on $m\ge0$ bits,
\begin{equation}\label{eq:intro-symmetric}
 \rho_d(f)\ge\exp\left(-128\frac{m}{d^2}\right).
\end{equation}
Consequently, for arbitrary symmetric functions $f_i$ on disjoint
blocks of sizes $m_i$,
\begin{equation}\label{eq:intro-symmetric-xor}
 \rho_d\left(\bigoplus_i f_i\right)
 \ge\exp\left(-128\frac{n}{d^2}\right),\qquad n=\sum_i m_i.
\end{equation}
More generally, for an absolute constant $C$ and every input distribution
$\mathcal D$, the respective lower bounds are
$\rho_{d,\mathcal D}(f)\ge e^{-Cm/d^2}$ and
$\rho_{d,\mathcal D}(\bigoplus_i f_i)\ge e^{-Cn/d^2}$.
\end{theorem}

There is no restriction on the degrees or sizes of the cores.
In particular, mixing different symmetric functions or taking blocks
much larger than $d^2$ does not evade this bound. For small blocks we
also obtain $\rho_d(f)\ge1-4\exp[-d^2/(8m)]$ when $m>0$. The uniform proof extends the periodic tests for Majority in~\cite{Viola21} to two-part residue tests. For arbitrary input distributions we also approximate a function of the sampled Hamming weight. The proof and an extension to cores with a small number of selector
bits appear in Section~\ref{sec:symmetricuniversal}.

\paragraph{Interpolation and balanced extension over arbitrary fields.}
For an arbitrary field $K$ and a Boolean function $H$, let $\rho^{\mathrm B}_{K,d}(H)$ be the
maximum of $|\E(-1)^{H+P}|$ over Boolean-valued degree-at-most-$d$
polynomials $P$ over $K$, with uniform Boolean inputs. Outputs in the
exponent are interpreted as bits. If $f$ is a Boolean function on $m=2r+1$ bits and degree-at-most-$r$
polynomials interpolate every assignment on $f^{-1}(1)$, then, writing
$a=\Pr[f=1]$, Theorem~\ref{bd:thm:balanced-transfer} proves
\[
 \rho^{\mathrm B}_{K,d}(f^{\oplus t})
 \le\left(\min\left\{1,\,1-2a+\frac{4d}{\sqrt m}\right\}\right)^t.
\]
This transfer theorem applies in every characteristic, including zero.
Its application to MOD blocks gives the following field-uniform result.

\begin{theorem}[XOR of MOD blocks over coprime finite fields]
\label{thm:intro-mod-transfer}
There are absolute constants $C,c_1,c_2>0$ such that, for every
integer $p\ge3$, prime power $q$ with $\gcd(p,q)=1$, integers
$d,t\ge1$, and odd $m\ge Cp^2d^2$, the function
\[
 H(x)=\bigoplus_{i=1}^t
       \ind[\,|x^{(i)}|\equiv0\pmod p\,]
\]
on $t$ disjoint $m$-bit blocks satisfies
\[
 \exp(-c_2t/p)\le\rho^{\mathrm B}_{\F_q,d}(H)
                 \le\exp(-c_1t/p).
\]
For $m=\Theta(p^2d^2)$ and $n=tm$, the correlation is
$\exp[-\Theta(n/(p^3d^2))]$. The constants are independent of $q$. 
\end{theorem}

Here $p$ is the modulus of the Boolean core, independently of the
coefficient characteristic. We remark that for \(p=2\), the upper bound also holds, by the versatility of parity over odd-characteristic fields; the matching  lower bound concerns \(p\ge3\). The upper bound follows from interpolation, a balanced versatile
extension, and the arbitrary-field XOR theorem of~\cite{mainrev}.
The constant polynomial test gives the matching lower bound. Full statements and
proofs appear in Section~\ref{sec:interpolation-transfer}. The same transfer also gives analogues of items~(2) and~(3) of
\cite[Corollary~3.4]{mainrev}, where one considers correlations with an arbitrary map $g:\F_q\to\{0,1\}$ applied to a degree-$d$ polynomial $P$ over $\F_q$, or a complex phase.

\paragraph{Complex modular phases.}
The XOR theorem also transfers to a complex phase after choosing a
versatile witness by maximizing the weight of an evaluation basis.
This yields the following bound on a single phase of the total
Hamming weight, without an XOR of Boolean MOD indicators.

\begin{theorem}[Modular phase correlation over coprime fields]
\label{thm:intro-mod-phase}
Let $p\ge2$ be an integer and $q$ a prime power with $\gcd(p,q)=1$.
For integers $d\ge1$ and $n\ge174p^2d^2$, every Boolean-valued
polynomial $P$ over $\F_q$ of degree at most $d$ satisfies
\[
 \left|\E_{x\in\{0,1\}^n}(-1)^{P(x)}e^{2\pi i j|x|/p}\right|
 \le\exp\!\left(-\frac{n}{1856p^4d^2}\right)
 \qquad(1\le j<p).
\]
In particular, for each fixed $p$ this is
$\exp[-\Omega_p(n/d^2)]$, uniformly in the coefficient field.
\end{theorem}

Theorem~\ref{phase:thm:coprime} gives an explicit floor bound valid
at every input length. Corollary~\ref{phase:cor:maps-characters}
extends it to arbitrary Boolean maps of polynomial outputs by replacing
$d$ with $(q-1)d$, and to nontrivial additive characters of $\F_q$
with an additional prefactor $q/2$. For fixed coprime $p,q$, these
also give $\exp[-\Omega_{p,q}(n/d^2)]$ when $n\ge C_{p,q}d^2$. 

\paragraph{Applications.}
The standard reductions used in~\cite{mainrev} also apply to our
explicit hard functions. For each fixed depth, the binary elementary
and exact-degree constructions have correlation $2^{-n^{\Omega(1)}}$
with $\mathsf{AC}^{0}[2]$ circuits of size $2^{n^{\Omega(1)}}$.
For every fixed prime power $q$ and fixed $p\ge3$ coprime to $q$,
our XOR-of-MOD$_p$ construction gives the corresponding result for
$\mathsf{AC}^{0}[q]$. Block sizes are chosen for the circuit size
and depth; the constants and exponents depend on the fixed depth
and moduli. For gate modulus $q=\ell^a$, the
Razborov--Smolensky simulation uses polynomials over the prime field
$\F_\ell$; coprimality with $q$ implies coprimality with $\ell$.
The discriminator lemma then gives size lower bounds
$2^{n^{\Omega(1)}}$ for a majority gate applied to these circuits.
The single MOD$_p$ function also gives the same circuit lower bounds, without
an outer XOR: Theorem~\ref{thm:intro-mod-phase} and
Corollary~\ref{phase:cor:centered}, combined with the same polynomial
simulation, give centered correlation $2^{-n^{\Omega(1)}}$ against
$\mathsf{AC}^{0}[q]$ circuits of size $2^{n^{\Omega(1)}}$.
Writing $f(x)=\ind[|x|\equiv0\pmod p]$ and $a=\E f$, their
prediction success is at most $1-a+2^{-n^{\Omega(1)}}$ for
sufficiently large $n$. Thus they cannot significantly outperform
the constant predictor, and computing $f$ exactly requires
exponential size on this scale. The centered correlation bound also yields the top-majority lower bound, since any representation \(f=\operatorname{Maj}(C_1,\ldots,C_s)\) forces some constituent to have centered correlation at least \(2a(1-a)/s\).

The binary elementary and exact-degree constructions, together with the XOR-of-MOD constructions over their corresponding coefficient fields, can also be used in the Nisan--Wigderson
construction to obtain generators for low-degree polynomials with seed length
polynomial in the degree and $\log(n/\epsilon)$ (for fixed moduli). Combined with the reductions in \cite{mainrev}, these generators also yield polylogarithmic-seed generators for sparse polynomials and the corresponding circuit classes, as well as the associated pseudorandom-function applications.  The sharper Fourier bounds and polarizing-walk generators
of~\cite{mainrev} use its Fourier reduction based on XOR of majority and do not follow merely from our new elementary-core or MOD correlation bounds. We claim no improvement to
their generator parameters; the elementary and MOD constructions
supply additional explicit hard functions for the standard reductions.

\subsection{Overview of the techniques}\label{subsec:intro-overview}

Here we give an informal overview of the main ideas. We start with
the correlation upper bound, since it provides the common argument
for elementary cores, majority, and the exact-degree construction.
Our goal is to find a small core whose algebraic certificate can be
amplified even when the test polynomial involves all the blocks.

\paragraph{From correlation to multiplication rank.}
We first express correlation in terms of a linear map. Consider the
Boolean function algebra
$B=\F_2[x_1,\ldots,x_m]/(x_i^2-x_i)$, of dimension $L=2^m$.
For a function $g$, let $\mu_g:B\to B$ be multiplication by $g$,
so that $\mu_g(h)=gh$. For every input $a\in\F_2^m$, let
$\delta_a$ be the function equal to one at $a$ and zero elsewhere.
The $L$ functions $\delta_a$ form a basis of $B$, and
\[
 \mu_g(\delta_a)=g(a)\delta_a.
\]
Thus the matrix of $\mu_g$ in this basis is diagonal, with a one
for each input where $g=1$ and a zero for each input where $g=0$.
In particular, its rank counts the points in the one-fiber of $g$.

For a test polynomial $P$, put $H=f+P$. Let $n_0$ and $n_1$ be
the numbers of inputs where $H=0$ and $H=1$, respectively. Then
\[
 n_1=\rank\mu_H,\qquad n_0=\rank\mu_{H+1},\qquad n_0+n_1=L,
\]
and the signed correlation is $(n_0-n_1)/L$. Therefore a lower
bound $r$ on both multiplication ranks gives
\[
 \left|\E(-1)^{f+P}\right|
 =\frac{|n_0-n_1|}{L}
 =1-\frac{2\min\{n_0,n_1\}}{L}
 \le1-\frac{2r}{L}.
\]
We need both ranks because the absolute correlation can be large
when either output value is much more frequent than the other.

The next task is to find a rank lower bound that is unchanged by
every degree-$d$ perturbation $P$. Choose a basis of $B$, assign
weights of our choice to its vectors, and let $F_s$ be the span of the vectors
of weight at most $s$. We require
$x_jF_s\subseteq F_{s+1}$ for every input coordinate $x_j$.
Multiplication by a monomial of degree $e$ then raises weight by
at most $e$, by applying its coordinate multipliers successively.
Taking linear combinations shows that multiplication by any
degree-at-most-$d$ polynomial raises weight by at most $d$.

Suppose the largest weight increase in $\mu_f$ is $D>d$.
We distinguish the multiplication operator $\mu_f:B\to B$ from
its \emph{leading graded operator} $T$, which acts on a different
vector space and retains only the components with increase exactly $D$.
Write $F_{s^-}$ for the span of basis vectors with weight strictly
less than $s$, and define
\[
 V_s=F_s/F_{s^-},\qquad V=\operatorname{gr}_F B=\bigoplus_s V_s.
\]
Only finitely many $V_s$ are nonzero. The quotient $V_s$ retains
the weight-$s$ component and discards smaller weights. Multiplication
by $f$ induces the component map
\[
 T_s:V_s\longrightarrow V_{s+D},\qquad
 u+F_{s^-}\longmapsto fu+F_{(s+D)^-}.
\]
This is well defined: changing $u$ by a vector of weight less than
$s$ changes $fu$ only in weights less than $s+D$. We call this a \emph{filtration} because it is similar to a \emph{filtered algebra} and its associated \emph{graded algebra}, except that we only require $x_jF_s\subseteq F_{s+1}$ rather than $F_sF_t\subseteq F_{s+t}$. Now define the single linear map $T:V\to V$ explicitly by
\[
 T\left(\sum_s v_s\right)=\sum_s T_s(v_s),\qquad v_s\in V_s,
\]
where each $T_s(v_s)$ is placed in the summand $V_{s+D}$ of $V$.
Equivalently, the weight-$t$ component of $T(v)$ is
$T_{t-D}(v_{t-D})$, with missing graded pieces interpreted as zero.
Thus $T|_{V_s}=T_s$; the maps $T_s$ are the restrictions of one
operator to its input graded pieces.

The standard term \emph{degree-$D$ symbol} refers to this very
same graded operator, not to a separate object. We write
$\operatorname{gr}_D(A)$ for the graded operator induced by a
linear map $A:B\to B$ of shift at most $D$. In particular,
\[
 T=\operatorname{gr}_D(\mu_f):V\to V.
\]
Since multiplication by $P$ or $P+1$ has shift at most $d<D$,
neither contributes to the weight-increase-$D$ components. Hence
\[
 \operatorname{gr}_D(\mu_{f+P})
 =\operatorname{gr}_D(\mu_{f+P+1})
 =\operatorname{gr}_D(\mu_f)=T.
\]

We now explain why a linear operator has rank at least the rank
of its induced graded operator. This is the step that lets us return from the
graded space to the original function space. Let $A:B\to B$
be any linear map of shift at most $D$, and put
$T=\operatorname{gr}_D(A)$. For each input weight $s$, put $r_s=\rank T_s$. Choose
classes $\overline u_{s,1},\ldots,\overline u_{s,r_s}$ such that
their images under $T_s$ are independent. Choose representatives
$u_{s,j}\in F_s$ and consider the actual image vectors
\[
 y_{s,j}=Au_{s,j}\in F_{s+D}.
\]
Their classes modulo $F_{(s+D)^-}$ are exactly
$T_s\overline u_{s,j}$. Since different input weights $s$ have different output
weights $s+D$, we have $\rank T=\sum_s r_s$.

We claim that all the vectors $y_{s,j}$ are independent in $B$,
even though they may have additional lower-weight components.
Suppose there were a nontrivial relation
\[
 \sum_{s,j}c_{s,j}y_{s,j}=0,
\]
and choose the largest $s_*$ for which at least one coefficient
$c_{s_*,j}$ is nonzero. Every term with $s<s_*$ lies in
$F_{s+D}\subseteq F_{(s_*+D)^-}$. Thus these terms disappear
when we take the relation modulo $F_{(s_*+D)^-}$. The remaining
relation in the quotient $F_{s_*+D}/F_{(s_*+D)^-}$ is
\[
 \sum_j c_{s_*,j}T_{s_*}\overline u_{s_*,j}=0.
\]
But these images were chosen to be independent, so all the
coefficients $c_{s_*,j}$ must be zero, contradicting the choice
of $s_*$. Hence the $\sum_s r_s$ actual images are independent,
and
\[
 \rank A\ge\sum_s r_s=\rank T.
\]
The essential point is that lower-weight terms cannot cancel an
independent collection of components at the highest weight present
in a proposed relation.

Finally apply this rank comparison separately to
$A=\mu_{f+P}$ and $A=\mu_{f+P+1}$. Both induce the graded operator $T$, so
both fiber sizes are at least $r=\rank T$. Substituting into
the correlation identity gives
\[
 \rho_d(f)\le1-\frac{2\rank T}{L}.
\]
The same leading graded operator works for every allowed $P$, which is
why this is a uniform correlation bound. The formal rank comparison
is Lemma~\ref{lem:filtered-rank-general}.

\paragraph{Certificate amplification under XOR.}
We next explain the extra structure of the leading operator and why
it gives a product bound. There are two different maps here:
$\mu_f$ acts on the original Boolean function algebra $B$, whereas
$T$ acts on the graded vector space $V=\operatorname{gr}_F B$ and
retains only the components of $\mu_f$ that raise weight by $D$.
Both spaces have dimension $L=2^m$, but the two maps need not
satisfy the same algebraic identity.

First, since $f$ takes values in $\{0,1\}$, pointwise multiplication
gives $f^2=f$. Thus applying multiplication by $f$ twice is the
same as applying it once:
\[
 \mu_f^2(h)=f(fh)=f^2h=fh=\mu_f(h).
\]
Consider what can happen to an input of weight $s$. Each application
of $\mu_f$ raises its weight by at most $D$. To reach weight
$s+2D$ after two applications, both applications must raise weight
by exactly $D$. Consequently, the component of $\mu_f^2$
that raises weight by $2D$ is exactly $T^2$: it keeps precisely the
paths that use the leading component in both applications.
However, $\mu_f^2=\mu_f$, and the latter raises weight by at most
$D$. Since $D>0$, we have $2D>D$, so this component must be zero.
Therefore $T^2=0$. This conclusion permits cancellation among the
paths of total increase $2D$; it says that their sum is zero.

For a small example, take $f=x$ on one bit, with weights zero and
one on the basis $(1,x)$. In $B$, we have $\mu_x(1)=x$ and
$\mu_x(x)=x$. The first arrow raises weight by one and the second
raises it by zero. Keeping only the first gives
$T(\overline1)=\overline x$ and $T(\overline x)=0$ on the graded
space, where the bars denote the corresponding classes in the graded
pieces. Thus $\mu_x$ is a projection, while its leading operator is
square-zero.

Second, a square-zero map has a particularly simple basis. Write
$r=\rank T$, choose a basis $v_1,\ldots,v_r$ of its image, and
choose preimages $u_i$ with $Tu_i=v_i$. The identity $T^2=0$
implies $Tv_i=0$, so the image lies inside the kernel. By rank--nullity,
the kernel has dimension $L-r$. Extend its $r$ vectors $v_i$ to
a basis of the kernel by adding $L-2r$ vectors $z_j$.
The vectors $u_i,v_i,z_j$ together form a basis of $V$: applying
$T$ to a linear combination first forces all coefficients of the $u_i$
to vanish, and the remaining linear combination is in the chosen kernel basis.
In this basis the action is simply
\[
 Tu_i=v_i,\qquad Tv_i=0,\qquad Tz_j=0.
\]
For each $i$, let $W_i=\operatorname{span}\{u_i,v_i\}$.
The vectors $u_i,v_i$ are linearly independent, so $W_i$ is
two-dimensional. We say that $W_i$ is \emph{invariant under $T$}
because $T(W_i)\subseteq W_i$: applying $T$ to a vector in
this subspace keeps it in the same subspace. Indeed, for any
scalars $a,b\in\F_2$,
\[
 T(au_i+bv_i)=av_i\in W_i.
\]
There are exactly $r$ such pairs, together with $L-2r$ invariant
lines on which $T$ is zero, and the basis above gives
\[
 V=\bigoplus_{i=1}^{r}W_i
   \ \oplus\ \bigoplus_{j=1}^{L-2r}\operatorname{span}\{z_j\}.
\]
Thus every vector has a unique decomposition into components in
these subspaces, and $T$ acts separately on each component.
This is a direct-sum decomposition of $V$ into pairs
and zero lines, where the $r$ pairs account for the full rank of $T$.
The invariance here concerns the leading graded operator
$T:V\to V$, not the original multiplication operator $\mu_f:B\to B$.
The chosen basis need not consist of monomials or respect the
original weights.
We write
\[
 h(T)=L-2r
\]
for the number of zero lines. It is not the dimension of the whole
kernel: each pair also contributes its vector $v_i$ to the kernel.

Now put two cores on disjoint inputs, with graded spaces $V,W$
and leading operators $T,S$ of the same shift $D$. The function
algebra on the two blocks is a tensor product. Give a tensor of
basis vectors the sum of their weights. Multiplication by the XOR
is the sum of multiplication on the first factor and multiplication
on the second, so its leading operator is
\[
 N=T\boxplus S:=T\otimes I_W+I_V\otimes S,
 \qquad N(v\otimes w)=Tv\otimes w+v\otimes Sw.
\]
Here $I_V,I_W$ are the identity maps. The two summands commute,
and over $\F_2$ their mixed terms cancel when we square:
\[
 N^2=T^2\otimes I_W+2T\otimes S+I_V\otimes S^2=0.
\]

We can now count its zero lines by tensoring the pair/line
decompositions. A zero line tensored with a zero line gives one
zero line. A pair tensored with a zero line, in either order,
gives a pair. Finally, two pairs give two pairs and no zero lines.
For the last assertion, suppose $Tu=v$, $Tv=0$ and
$Su'=v'$, $Sv'=0$. On their four-dimensional tensor product,
the following four vectors form a basis and exhibit the two pairs:
\[
 \begin{aligned}
 u\otimes u'&\ \longmapsto\ v\otimes u'+u\otimes v'
                    \ \longmapsto\ 0,\\
 u\otimes v'&\ \longmapsto\ v\otimes v'
                    \ \longmapsto\ 0.
 \end{aligned}
\]
In the first line, the second image is
$v\otimes v'+v\otimes v'=0$, using characteristic two.
Thus only zero-line/zero-line combinations contribute zero lines,
which proves
\[
 h(T\boxplus S)=h(T)h(S).
\]

For $t$ identical cores, let $T_t$ be the sum of the operators
that apply $T$ on one tensor factor and the identity on all others.
The graded space has dimension $L^t$, and iteration gives
$h(T_t)=h(T)^t=(L-2r)^t$. Equivalently,
\[
 \rank T_t=\frac{L^t-(L-2r)^t}{2}.
\]
Every input coordinate still raises total weight by at most one.
Hence any test $P$ of total degree at most $d<D$, including one
whose monomials cross blocks, has smaller shift than $D$ and cannot
change this symbol. Applying the preceding two-fiber rank argument
to $f^{\oplus t}+P$ gives
\[
 \left|\E(-1)^{f^{\oplus t}+P}\right|
 \le1-\frac{2\rank T_t}{L^t}
 =\frac{(L-2r)^t}{L^t}
 =\left(1-\frac{2r}{L}\right)^t.
\]
Taking the maximum over $P$ proves the XOR bound. The product
identity is used for the leading operators; we never assume that
the test polynomial splits into separate blockwise tests.
Lemmas~\ref{lem:filtered-rank-general} and~\ref{lem:general-squarezero},
and Theorem~\ref{thm:general-filtration}, give the formal argument.

The above argument uses only the largest weight increase,
and it might discard other increases that are also greater than $d$.
Appendix A shows how to retain all gaps greater than \(d\): an adapted projection basis identifies these gaps, and a modification of the coordinate-compatible filtration caps them at a common shift.

\paragraph{An example: majority.} We illustrate our rank criterion by reproving the XOR of Majority bound in \cite{mainrev}.
For majority on $m=2r+1$ bits, let $V_k$ denote the polynomials of
degree at most $k$. By standard techniques in Smolensky’s works \cite{Smolensky87, Smolensky}, we have $B=V_r\oplus M_mV_r$ (recall that $B$ is the Boolean function algebra).

For $0\le d\le r$, we take the filtration whose successive nonzero
spaces are $V_{r-d},V_{r-d+1},\ldots,V_r,B$, at weights
$0,1,\ldots,d,d+1$. Thus the only component with weight increase $d+1$
is $V_{r-d}\to B/V_r$, given by multiplication by $M_m$.
The direct-sum identity makes this map injective, thus its rank is
$\sum_{k\le r-d}\binom mk$. Our general theorem then gives exactly
the central-binomial expression in
Theorem~\ref{thm:intro-majority}. Bounding each of its $2d$ levels
by $1/\sqrt m$ gives the simpler bound $(2d/\sqrt m)^t$.

\paragraph{Computing the certificate for elementary cores.}
For homogeneous polynomials, ordinary degree is the natural choice
of weights. Its associated graded algebra is
$\mathcal A_m=\F_2[x_1,\ldots,x_m]/(x_i^2)$: the relation
$x_i^2=x_i$ becomes $x_i^2=0$ after lower-degree terms are discarded.
The leading operator of a homogeneous core $f$ is multiplication by
$f$ in $\mathcal A_m$. Let
$\nu(f)=1-2^{1-m}\rank_{\mathcal A_m}\mu_f$ denote the \emph{normalized rank defect} of the operator $\mu_f$. The general bound is
\begin{equation}\label{eq:intro-leading-rank}
 |\E(-1)^{f+P}|\le\nu(f)\qquad(\deg P<\deg f).
\end{equation}
Thus the remaining task  is a rank computation
in a finite-dimensional algebra.

We obtain this rank by pairing variables. A triangular invertible
linear change of coordinates in $\mathcal A_m$ gives
\[
 \sigma_{2D,m}(x)=\sigma_{D,\lfloor m/2\rfloor}
       (u_1v_1,\ldots,u_{\lfloor m/2\rfloor}v_{\lfloor m/2\rfloor}).
\]
Put $\ell=\lfloor m/2\rfloor$ and $z_i=u_iv_i$, then $\sigma_{2D,m}(x)=\sigma_{D,\ell}(z)$. For each pair $(u_i, v_i)$,
the four-dimensional space splits into two invariant subspaces,
\[
 U_i=\operatorname{span}\{1,z_i\},\qquad
 Z_i=\operatorname{span}\{u_i,v_i\}.
\]
On $U_i$, multiplication by $z_i$ sends $1$ to $z_i$ and $z_i$ to
zero. On $Z_i$ it is zero, since $u_i^2=v_i^2=0$. Call $U_i$ active.
Expanding $\bigotimes_i(U_i\oplus Z_i)$ gives one summand for each
$S\subseteq[\ell]$, with $U_i$ selected for $i\in S$ and $Z_i$ for
$i\notin S$. Each summand has dimension $2^\ell$ because both choices
at every index have dimension two. Write the summand indexed by $S$ as
\[
 W_S=\bigotimes_{i\in S}U_i\otimes\bigotimes_{i\notin S}Z_i.
\]
For $i\notin S$, multiplication by $z_i$ annihilates its factor,
\[
 z_i u_i=u_i^2v_i=0,\qquad z_i v_i=u_iv_i^2=0.
\]
Hence a monomial containing such a $z_i$ acts as zero on $W_S$.
In the expansion
\[
 \sigma_{D,\ell}(z)=
 \sum_{\substack{J\subseteq[\ell]\\|J|=D}}\prod_{j\in J}z_j,
\]
only terms with $J\subseteq S$ survive. For $i\in S$, multiplication
on the basis $(1,z_i)$ of $U_i$ is $1\mapsto z_i\mapsto0$.
Under $1\leftrightarrow1$ and $z_i\leftrightarrow y_i$, this is
exactly multiplication by $y_i$ in $\F_2[y_i]/(y_i^2)$.
Thus each active factor supplies one square-zero variable. Generally, writing $k=|S|$ and relabeling the active variables gives
\[
 \left.\mu_{\sigma_{D,\ell}(z)}\right|_{W_S}
 \cong \mu_{\sigma_{D,k}}\otimes I_{2^{\ell-k}},
\]
where the first operator acts on $\mathcal A_k$ and the identity
acts on the inactive factors. If $k<D$, the polynomial
$\sigma_{D,k}$ and this restricted operator are both zero.
The identity factor multiplies rank and dimension
by the same amount, so the normalized rank defect of this summand is
$a_D(k)=\nu(\sigma_{D,k})$. When $m$ is odd, the unpaired variable
also contributes an identity factor.

Ranks add across the direct sum. Since the summands have equal
dimension, the overall normalized rank defect is their arithmetic mean:
\begin{equation}\label{eq:intro-binomial}
 a_{2D}(m)=2^{-\ell}\sum_{S\subseteq[\ell]}a_D(|S|)
 =\sum_{k=0}^{\ell}2^{-\ell}\binom{\ell}{k}a_D(k)
 =\E_{K\sim\operatorname{Bin}(\ell,1/2)}a_D(K).
\end{equation}
The binomial distribution  comes from counting summands:
in a uniformly chosen subset $S$, each pair is active independently
with probability $1/2$. The initial values are $a_1(0)=1$ and $a_1(m)=0$ for
$m\ge1$. A direct induction using the binomial theorem proves
\begin{equation}\label{eq:intro-rational}
 a_D(m)\le\left(\frac32-\frac1{2D^2}\right)
                 \left(1-\frac1{D^2}\right)^m
 \qquad(D\text{ dyadic}),
\end{equation}
with $0^0=1$ at $D=1,m=0$. For $m\ge D^2$, this is at most
$e^{-m/(2D^2)}$, which already proves the required upper bound.

\paragraph{Obtaining the exact correlation.}
To prove equality, we identify the same recurrence with a random walk.
Let a simple symmetric walk start at zero and stop when it reaches
$-D$ or $D$. Its probability of surviving $m$ steps is $\eta(m,D)$,
by reflection. For a walk with boundaries $\pm2D$, group its steps
into pairs. A pair moves by $-2,0,2$, with probabilities
$1/4,1/2,1/4$. Deleting the zero moves and dividing the others by
two gives a walk with boundaries $\pm D$ and a binomial number of
steps. This is precisely \eqref{eq:intro-binomial}, so
$a_D(m)=\eta(m,D)$ for dyadic $D$.

It remains to produce a test polynomial with this much correlation. Every
Boolean function of $|x|\bmod D$ has degree at most $D-1$: its
input bits are the lower Hamming-weight digits
$\sigma_{1,m},\sigma_{2,m},\ldots,\sigma_{D/2,m}$, whose degrees
sum to $D-1$. Choose a separate sign on each residue class to align
the signed binomial sums in \eqref{eq:intro-eta}. The resulting
test attains $\eta(m,D)$. Adding these tests across blocks gives
the product lower bound, while the tensor rank argument gives the
matching upper bound for all cross-block tests.

\paragraph{Reducing the degree to exactly $d+1$.}
Choosing a dyadic $D>d$ gives degree at most $2d$, but it need not
give degree $d+1$. To achieve every exact degree, we use two simple
rules for disjoint homogeneous cores:
\begin{equation}\label{eq:intro-tensor}
 \nu(f+g)=\nu(f)\nu(g),\qquad
 \nu(fg)=1-\frac{(1-\nu(f))(1-\nu(g))}{2}.
\end{equation}
For the sum we use cores of the same degree. The first identity is
the square-zero tensor rule; the second follows because
$\mu_{fg}=\mu_f\otimes\mu_g$ and tensor-product ranks multiply.
The product adds degrees, while a disjoint sum improves the
correlation certificate without changing the degree.

Let $E_a=\sigma_{a,3a^2}$ for dyadic $a\ge2$, so that
$\nu(E_a)<1/13$. Set $F_1=x_1$ and use $F_a=E_a$ at dyadic
degrees $a\ge2$. For a non-dyadic $s$, write $s=a+u$, where $a$
is the largest power of two below $s$ and $1\le u<a$, and put
\[
 F_s=\bigoplus_{j=1}^3 E_a(X^{(j)})F_u(Y^{(j)})
\]
on fresh disjoint variables. If $\nu(F_u)\le1/3$, the product
certificate is at most $9/13$, and the three-copy sum reduces it
below $1/3$. The variable count satisfies
$M(s)=3(3a^2+M(u))\le9s^2$, using $u<a$.
This gives degree exactly $s$ on quadratically many variables.
Moreover, attaining lower-degree corrections are preserved by these
sum and product operations. Together with a lower bound for the
dyadic seeds, this gives the matching correlation lower bound for
our recursive family.

\paragraph{A lower bound for arbitrary symmetric cores.}
The preceding computation concerns specific cores. For an arbitrary
symmetric function $f(x)=h(|x|)$ on $m$ bits, we exploit the freedom to
use a test that distinguishes two groups of variables. Choose a power
of two $q\ge 4$ with $2(q-1)\le d$. For each $A\subseteq[m]$, let
\[
  R_A(x)=(|x_A|\bmod q,\,|x_{A^c}|\bmod q),\qquad
  c_{a,b}(A)=\mathbb E_x\!\left[(-1)^{f(x)}
                   \mathbf 1_{\{R_A(x)=(a,b)\}}\right].
\]
As above, any function of one residue has degree at most $q-1$.
Thus every Boolean table $g(R_A(x))$ has degree at most $2(q-1)$.
Choosing $(-1)^{g(a,b)}$ to match the sign of $c_{a,b}(A)$ in each
cell gives correlation $\sum_{a,b}|c_{a,b}(A)|\le\rho_d(f)$.

Write $s_w=(-1)^{h(w)}$ and
$p_m(w)=2^{-m}\binom mw$ for the probability of weight $w$ under uniform inputs. For each
residue $r$ modulo $q$, form the polynomial
\[
  H_r(z)=\sum_{\substack{0\le w\le m\\w\equiv r\pmod q}}
                s_w p_m(w)z^w .
\]
Include each coordinate in $A$ independently with probability $\alpha$.
For $\zeta=e^{2\pi i/q}$ and $z=1-\alpha+\alpha\zeta$, a fixed input of
weight $w$ satisfies $\mathbb E_A\zeta^{|x_A|}=z^w$. Grouping inputs
by their two residues gives
\[
  H_r(z)=\mathbb E_A\!\sum_{a+b\equiv r\pmod q}\zeta^a c_{a,b}(A),
  \qquad
  \sum_r|H_r(z)|\le\mathbb E_A\sum_{a,b}|c_{a,b}(A)|\le\rho_d(f).
\]
As $\alpha$ varies, $z$ traces one edge of the regular $q$-gon.
Since $H_r(\zeta z)=\zeta^r H_r(z)$, the bound holds on every edge.
Applying the maximum-modulus principle to $\sum_r u_r H_r(z)$ for
each choice of $|u_r|=1$, and then maximizing over the phases, gives
the same bound throughout the polygon.

We first extract a single coefficient. On the inscribed circle of
radius $R=\cos(\pi/q)$, Cauchy's coefficient formula gives, for any
$0\le w\le m$ with $w\equiv r\pmod q$,
\[
  s_w p_m(w)R^w
    =\frac{1}{2\pi}\int_0^{2\pi}H_r(Re^{it})e^{-iwt}\,dt .
\]
The factor $e^{-iwt}$ makes every term except the one of weight $w$
integrate to zero. Taking absolute values removes the sign $s_w$.
We can now
choose one weight per residue and sum the bounds, since each
$|H_r|$ then appears only once. In particular, every interval $I$ of
$q$ consecutive integers contains one representative of each residue,
so
\[
  \sum_{w\in I\cap[0,m]}p_m(w)R^w
  \le \frac{1}{2\pi}\int_0^{2\pi}\sum_r |H_r(Re^{it})|\,dt
  \le \rho_d(f).
\]
We now choose $I$ to maximize the left-hand side. The advantage of
consecutive weights is that we can use binomial concentration. The weights
$p_m(w)R^w$ have total mass $((1+R)/2)^m=e^{-O(m/q^2)}$ and, after
normalization, give the law of $Y\sim\mathrm{Bin}(m,R/(1+R))$.
Since $\mathrm{Var}(Y)\le m/4$, an interval of length $2\sqrt m$
captures at least $3/4$ of this law. Covering it by intervals of $q$
consecutive integers shows that the best one captures an
$\Omega(q/\sqrt m)$ fraction when $m\ge q^2/4$. For $m<q^2/4$,
a test of $|x|\bmod q$ agrees with $h$ on a central interval of $q$
integers, giving correlation at
least $1-2m/q^2$. Taking $q$ of order $d$ yields the desired
$e^{-O(m/d^2)}$ lower bound.

For an arbitrary input distribution $\mathcal D$ (Theorem~5.11),
the weight $W=|x|$
may be spread over many intervals. We use a sample to decide which
interval to use. Assuming $m>0$, sample $s$ coordinates uniformly and independently
with replacement, and let $J$ count the sampled ones. For each fixed
$x$, we have $J\sim\mathrm{Bin}(s,W/m)$, so $mJ/s$ estimates $W$ to
within $m/\sqrt s$ with probability at least $3/4$. By averaging, we
can fix a sample for which this holds with probability at least $3/4$
over $x\sim\mathcal D$. For each $j$, cover the weights within
$m/\sqrt s$ of $mj/s$ by $O(1+m/(q\sqrt s))$ intervals of $q$
consecutive integers. Choosing the interval $I_j$ of largest joint
mass with $J=j$ gives
\[
  \sum_j\Pr_{\mathcal D}[J=j,\,W\in I_j]
       \ge \frac{c}{1+m/(q\sqrt s)}
\]
for an absolute constant $c>0$.

Let $B$ be the maximum correlation under $\mathcal D$ over all
partitions and all Boolean tables of $(J,R_A(x))$. We need one
partition that works for all $j$. To this end, replace $p_m(w)$ in
$H_r$ by $\Pr_{\mathcal D}[J=j,W=w]$ to obtain $H_{j,r}$.
Choosing the signs of all cells $(j,a,b)$ for the same $A$ and then averaging
over $A$ gives $\sum_{j,r}|H_{j,r}(z)|\le B$ throughout the polygon.
Extracting one coefficient from each $H_{j,r}$ using the representative
of $r$ in $I_j$ now gives
\[
  B\ge\sum_j\sum_{w\in I_j\cap[0,m]}
            \Pr_{\mathcal D}[J=j,\,W=w]R^w
    \ge \frac{cR^m}{1+m/(q\sqrt s)} .
\]

Take a table attaining $B$. To approximate it in degree $d$, we treat
each residue pair separately. For fixed residues
$(a,b)$, the corresponding column is a symmetric function of the $s$
sampled bits. By Alman and Williams~\cite{AW}, it has a probabilistic
polynomial of degree $O(\sqrt{s\log(1/\epsilon)})$ with pointwise
error at most $\epsilon$. Multiply each such polynomial by its
residue-pair indicator and sum. Exactly one indicator is active at
each input, so the error is still at most $\epsilon$. Averaging gives
a fixed polynomial of correlation at least $B-2\epsilon$.

For $d\ge16$, take $d/8<q\le d/4$, leaving at least half the degree
for the columns. Put $v=m/d^2$, $u=\max\{v,U\}$ for a sufficiently
large absolute constant $U$, and $s=\max\{1,\lfloor d^2/u^2\rfloor\}$.
Then $m/(q\sqrt s)=O(u^2)$ and $R^m\ge e^{-O(v)}$, so
$B\ge e^{-O(u)}$. Taking $\epsilon=B/4$ costs degree
$O(d/\sqrt u)\le d/2$ when $s>1$, and for $s=1$ the columns are
exact in degree one. This gives $e^{-O(v)}$ correlation whenever
$v$ is bounded away from zero. For sufficiently small $v>0$, applying
the same approximation theorem directly to $f$ with error $e^{-c'/v}$
for a small absolute $c'>0$ gives degree at most $d$ and correlation
at least $1-2e^{-c'/v}\ge e^{-v}$. For bounded $d$, a linear test
suffices by Fourier orthogonality.

Finally, complementing a test lets us take its signed correlation to
be nonnegative. Thus the bound for every input distribution gives,
by minimax, a random
polynomial $P_i$ of degree at most $d$ on each block such that
$\mathbb E_{P_i}(-1)^{f_i(x_i)+P_i(x_i)}\ge e^{-Cm_i/d^2}$ for every
$x_i$. Drawing the $P_i$ independently makes the advantage of
$\bigoplus_i P_i$ the product of the individual advantages at each
fixed input. Averaging over any
joint distribution of the blocks and fixing the tests gives the XOR
bound $e^{-Cn/d^2}$, even when the blocks are dependent.

\paragraph{Transferring a versatile XOR bound to an unbalanced core.} The XOR amplification in our rank criterion uses characteristic two: XOR is represented by addition, and the mixed terms in the square of a tensor sum cancel. This tensor argument does not directly apply to fields with odd characteristic. For Boolean functions over such fields, we extend the argument of versatile functions in~\cite{mainrev}, which we first recall. Let $K$ be any field,
$m=2r+1$, and $V_r$ the space of multilinear polynomials of degree
at most $r$ on $m$ bits. A Boolean function $h$ is versatile if
$V_r$ interpolates arbitrary $K$-valued assignments on each fiber
$h^{-1}(0)$ and $h^{-1}(1)$. Equivalently, every function on the
cube has a unique representation $u+hv$ with $u,v\in V_r$.
Tensoring these representations gives a basis adapted to the block
functions. On the agreement set of $P$ with their XOR, the analysis eliminates
selected basis terms by substituting the agreement identity, and a
decreasing weight guarantees termination. Dimension counting then
bounds the agreement set. Applying this to both $P$ and $1-P$ yields,
for Boolean-valued degree-$d$ tests,
\[
 \left|\E(-1)^{h^{\oplus t}+P}\right|
 \le \left(\frac{4d}{\sqrt m}\right)^t.
\]

Our extension instead assumes that \(V_r\) interpolates arbitrary values on only one fiber of \(f\). By complementing \(f\) if necessary, we may assume this fiber to be \(A=f^{-1}(1)\). This allows $f$ to be unbalanced. Write
$a=\Pr[f=1]\le1/2$. Surjectivity of restriction $V_r\to K^A$
means that the evaluations indexed by $A$ are linearly independent.
Extend them to an evaluation basis indexed by $E\supseteq A$, with
$|E|=\dim V_r=2^{m-1}$. Under the nondegenerate bilinear form
$\langle u,v\rangle
=\sum_{x\in\{0,1\}^m}(-1)^{|x|}u(x)v(x)$ over $K$, we can show that $V_r$ is its own orthogonal
complement. Consequently, $E^c$ is also an interpolation set.
Thus $h=\ind_E$ is balanced and versatile, and $h\ge f$. Hence we can apply the theorem in \cite{mainrev} to $h$.

To transfer the bound from $h$ back to $f$, we use the real sign identity
\[
 (-1)^f=(-1)^h+b,\qquad b=2\ind_{E\setminus A}\ge0,
 \qquad\E b=1-2a.
\]
Expand the product of these identities over $t$ disjoint blocks.
In a term with $s$ factors $(-1)^h$, condition on all $t-s$ blocks
carrying $b$. The remaining test is still Boolean-valued of degree
at most $d$, so the theorem in \cite{mainrev} bounds its correlation with the
remaining XOR by $(4d/\sqrt m)^s$. Averaging the nonnegative
$b$-factors costs $(1-2a)^{t-s}$, by independence of the blocks.
The triangle inequality and binomial theorem therefore give
\[
 \left|\E(-1)^{f^{\oplus t}+P}\right|
 \le\sum_{s=0}^{t}\binom ts(1-2a)^{t-s}
              \left(\frac{4d}{\sqrt m}\right)^s
 =\left(1-2a+\frac{4d}{\sqrt m}\right)^t.
\]
For $s=0$ we use the trivial bound $1$. The two additional steps
are therefore the balanced versatile extension of a single
interpolating fiber and this remainder expansion; the correlation
estimate for the surviving versatile blocks comes from~\cite{mainrev}.

For MOD$_p$ in coprime characteristic, adjoin a primitive $p$-th root $\omega$ and set
$T(x)=\omega^{|x|}$. The basis $y_S=\prod_{i\in S}\omega^{x_i}$
gives $B=V_r\oplus TV_r$: multiplying a degree-at-most-$r$
$x$-monomial by $T$ uses only $y$-monomials of degree at least $r+1$.
On the MOD fiber $T=1$, so this decomposition gives the required
interpolation; rank is unchanged by the field extension. Finally,
$\Pr[f=1]=\Theta(1/p)$ for $m\ge C_0p^2$, and
$m\ge Cp^2d^2$ makes the transfer base at most $1-c/p$.
This proves the field-uniform bound for Boolean-valued tests.
For an arbitrary Boolean map of a polynomial output, univariate
interpolation increases the test degree by at most $q-1$. For a
prime-field phase, sum the signed fiber masses against the $q$-th
roots of unity. The common bias term vanishes because these roots sum
to zero, so the phase reduction also applies to our unbalanced targets.

\paragraph{From an evaluation basis to a complex modular phase.}
To control $\zeta^{|x|}$, where $\zeta=e^{2\pi i/p}$, we use
the same splitting $B=V_r\oplus TV_r$ but select the evaluation
basis differently. For each $k\in\{0,\ldots,p-1\}$, give each point
the real weight
$w_k(x)=\operatorname{Re}(e^{-i\pi/(2p)}\zeta^{|x|+k})$
and choose an evaluation basis $E_k$ maximizing its total weight.
Its complement $F_k$ is also an evaluation basis by weighted
self-duality, so $h_k=\ind_{F_k}$ is versatile.

Write $u|_{F_k}=M(u|_{E_k})$ for $u\in V_r$. A nonzero entry
$M_{f,e}$ allows the basis exchange $E_k-e+f$, so maximality
implies $w_k(e)\ge w_k(f)$. Over an extension containing the
algebraic root $\xi$, let $D_{E_k},D_{F_k}$ be diagonal matrices
of the values $T(x)=\xi^{|x|}$. The direct-sum splitting implies
that $D_{F_k}M-MD_{E_k}$ is invertible: a kernel vector would give
a nonzero $u\in V_r$ with $Tu\in V_r$. A nonzero determinant term
therefore matches every $e\in E_k$ to an $f\in F_k$ with both
$M_{f,e}\ne0$ and $T(e)\ne T(f)$.

The $p$ distinct projected values are
$c_a=\cos((a+1/2)\pi/p)$, $0\le a<p$. Let $\delta_a$ be the
distance from $c_a$ to its nearest other projected value. Each
matched pair contributes at least the average of its two endpoint
distances. The elementary gap estimate $\sum_a\delta_a\ge7/4$,
averaged over the $p$ rotations, therefore gives some $k$ for which
\[
 \operatorname{Re}\E[\phi S]\ge\kappa,\qquad
 \phi=e^{-i\pi/(2p)}\zeta^{|x|+k},\quad
 S=(-1)^{h_k},\quad \kappa=\frac{\sqrt3}{2p}.
\]
The algebraic root $\xi$ is used only in the rank argument; the
complex root $\zeta$ is used only in the real weights and correlation.

Put $c=\kappa/2$ and $b=\phi-cS$. Since $|\phi|=|S|=1$,
Cauchy--Schwarz gives $\E|b|\le\sqrt{1-3\kappa^2/4}$.
Expanding $\prod_i(cS_i+b_i)$ and conditioning on the blocks
carrying $b$ gives the bound
\[
 \left(\sqrt{1-3\kappa^2/4}
                  +\frac{2\kappa d}{\sqrt m}\right)^t.
\]
This remainder may be complex, so its cost is $\E|b|$.
Choosing $m=86p^2d^2+1$ makes the base at most $1-3/(32p^2)$.
Products of the block phases equal the phase of the total Hamming
weight, up to a constant rotation. This proves the
$\exp[-\Omega(n/(p^4d^2))]$ bound once $n\ge174p^2d^2$;
leftover bits are conditioned on. The proof needs only
$\gcd(p,q)=1$ and the arbitrary-field versatile XOR theorem.
The auxiliary maximizing bases need not be constructed to evaluate
the explicit target phase. Finally, interpolation of output maps
and character cancellation give the finite-field extensions,
while the roots-of-unity filter gives the centered Boolean MOD bounds.

\subsection{Comparison with the versatile-function method}
\label{subsec:versatile-comparison}

Here we compare our method with the versatile-function method of
Chattopadhyay, Hatami, Lee, Lovett, Tal, and Viola~\cite{mainrev}.
Over $\mathbb F_2$, their versatility hypothesis supplies a special case
of our filtration certificate. The common foundation is algebraic
dimension counting; our formulation isolates a partial-rank certificate
and a general tensor identity that also apply to non-versatile functions. On the other hand, the versatile-function method applies better to Boolean functions over fields of odd characteristics. Indeed, our results in this case are obtained by extending their method.

\paragraph{Versatility supplies the majority certificate.}
Write $m=2r+1$, let $B$ be the Boolean function algebra, and let $V_j$
be its subspace of polynomials of degree at most $j$. In this notation,
versatility means that every function has a unique representation
$q+fu$ with $q,u\in V_r$, or equivalently
\[
 B=V_r\oplus fV_r.
\]
For Boolean-valued $f$, this is equivalent to unique degree-$r$
interpolation on each fiber, and in particular implies balance
\cite[Section~3.1]{mainrev}.

Here is the explicit reduction to our theorem, over $\mathbb F_2$.
For $0\le d\le r$, as we did for majority, take the filtration
\[
 F_j=0\ (j<0),\qquad F_j=V_{r-d+j}\ (0\le j\le d),
 \qquad F_j=B\ (j\ge d+1),
\]
extended between integer indices by $F_s=F_{\lfloor s\rfloor}$.
Coordinates raise its index by at most one. The shift-$(d+1)$ symbol
of multiplication by $f$ has just one possible nonzero component,
\[
 T:V_{r-d}\longrightarrow B/V_r,\qquad u\longmapsto fu+V_r.
\]
Versatility makes this component injective. Indeed, $fu\in V_r$
would give a relation between the two summands, and uniqueness forces
$u=0$. Thus $\rank T=\sum_{j=0}^{r-d}\binom mj$. Our tensor theorem gives
\[
 \rho_d(f^{\oplus t})\le
 \left(1-2^{1-m}\sum_{j=0}^{r-d}\binom mj\right)^t
 \le \min\{1,2d/\sqrt m\}^{\,t}.
\]
Consequently the proof of our majority application already proves the
same assertion for every Boolean function versatile over $\mathbb F_2$;
majority is used only to establish the direct-sum property. 

\paragraph{Partial rank suffices without versatility.}
For any Boolean $f$, the same filtration supplies the quantity
\[
 a_d(f)=\rank\bigl(V_{r-d}\longrightarrow B/V_r,
                         \ u\longmapsto fu+V_r\bigr).
\]
It follows that
\[
 \rho_d(f^{\oplus t})\le(1-2a_d(f)/2^m)^t,
 \qquad R_d(f)\ge a_d(f)/2^m.
\]
If $a_d(f)=0$, the first assertion is simply the trivial bound.
Versatility guarantees the largest possible rank in this particular
map. Our criterion only requires many independent images, and further
allows optimization over other compatible filtrations. For example,
$f(x_1,x_2,x_3)=x_1x_2$ is unbalanced and hence not versatile. For the
ordinary degree filtration its leading multiplication operator has rank
$2$: its nonzero images are generated by $x_1x_2$ and $x_1x_2x_3$.
The criterion gives $\rho_1(f^{\oplus t})\le2^{-t}$. The constant test
attains $2^{-t}$, since $\mathbb E(-1)^f=1/2$, so equality holds.


\subsection{Organization and notation}\label{subsec:intro-organization}
Section 2 proves the general leading-rank criterion and the majority application. Appendix~\ref{app:full-criterion} proves its equivalent formulations. Section~\ref{sec:elementary} treats dyadic elementary cores and
the exact formula via random-walk reflection; Section~\ref{sec:exactdegree}
constructs exact-degree cores and proves matching bounds;
Section~\ref{sec:symmetricuniversal} proves the universal
symmetric-core obstruction under uniform and arbitrary input distributions, and the selector-slice extension;
Section~\ref{sec:interpolation-transfer} proves the arbitrary-field
interpolation transfer and the MOD$_p$ XOR application over coprime
finite fields, with corollaries for Boolean maps of polynomial outputs
and prime-field polynomial phases. It then proves the complex
modular-phase bound by basis exchange and a complex remainder, with
corollaries for Boolean maps, additive characters over extension fields,
and centered MOD indicators. 

Unless otherwise specified, a Boolean polynomial is represented
multilinearly, all degree bounds are nonnegative integers, all inputs
are uniform, and addition over $\mathbb F_2$ is XOR. A degree-$d$
test means a polynomial of degree at most $d$. Under uniform inputs, disjoint blocks are independent; the arbitrary-distribution statements also allow dependence between blocks.  We write $|x|$ for Hamming weight,
$[m]=\{1,\ldots,m\}$ and $x_S=\prod_{i\in S}x_i$; binomial
coefficients with out-of-range indices are zero.  We reserve $n$ for the input length of a hard correlation function.
In Section~\ref{sec:generalcriterion},
$L=2^m$ is the dimension of the one-core function space. Unless indicated
otherwise, logarithms
are base two; $\ln$ denotes the natural logarithm.  Constants
in $O(\cdot)$ are absolute unless a dependence on the field or
another parameter is indicated.

\paragraph{Basic notation.}
For a vector $a$ over any finite field, $\wt(a)$ is the number of its
nonzero coordinates; on Boolean vectors it equals $|a|$. We write
$\mathbf1_E$, or $\mathbf1[E]$, for the indicator of an event or condition
$E$, and $u\cdot v=\sum_i u_iv_i$ for the field dot product.
$\E$ denotes expectation, and $\Pr$ and $\mathbb P$ both denote
probability.
$\operatorname{Bin}(n,p)$ is the binomial distribution of a sum of $n$
independent bits equal to one with probability $p$, and
$\operatorname{Var}$ denotes variance. A dyadic integer has the form $2^a$ for an integer $a\ge0$.

For a linear map $A:V\to W$ over a field $k$, its image is
$\im A=\{Av:v\in V\}$, its kernel is $\ker A=\{v:Av=0\}$, and
$\rank A=\dim_{k}\im A$. The span of vectors means their
linear span over the ambient field. If $U,W$ are subspaces, then
$U+W=\{u+w:u\in U,\ w\in W\}$, whereas $U\oplus W$ indicates that
the sum is direct, with a unique decomposition. An external direct sum
of separate spaces consists of tuples with finitely many nonzero
coordinates. The notation $U\le V$ means that $U$ is a linear subspace
of $V$.

The tensor product $V\otimes W$ is the vector space generated by symbols
$v\otimes w$, subject to bilinearity; tensors of basis vectors form a
basis. For linear maps $A,C$, the operator $A\otimes C$ sends
$v\otimes w$ to $Av\otimes Cw$. We write $I_V$ for the identity on $V$
and omit the subscript when its factor is clear. A tensor sum
$A\boxplus C=A\otimes I_W+I_V\otimes C$ acts on $V\otimes W$;
$\boxplus_i A_i$ means the sum of the operators acting on the separate
tensor factors. This differs from the block-diagonal direct sum
$A\oplus C$, which acts on $V\oplus W$. When applied to Boolean
functions, $\bigoplus_i f_i$ denotes XOR, or their sum in $\F_2$.

\section{A general filtration criterion and XOR of majority}
\label{sec:generalcriterion}

The binary upper bounds in Sections 3–4, together with the majority application below, are instances of a criterion for arbitrary Boolean functions. The filtration may depend on the function and need not
be the ordinary-degree filtration or an algebra filtration. We use
$L=2^m$ for the dimension of the function space, to distinguish it from
the number of input variables.

\subsection{Coordinate-compatible filtrations and the tensor theorem}
Let $B=\F_2[x_1,\ldots,x_m]/(x_i^2-x_i)$, and write
$\mu_f:B\to B$, $h\mapsto fh$, for multiplication by $f$ in $B$.
A finite rationally indexed filtration is an increasing family of linear
subspaces $(F_s)_{s\in\mathbb Q}$ with finitely many rational thresholds
$q_1<\cdots<q_a$ at which the subspace changes. Between consecutive
thresholds it remains unchanged: $F_s=F_{q_i}$ whenever
$q_i\le s<q_{i+1}$. It is zero before the first threshold and equals
$B$ from the last threshold onward. At a threshold we use the new,
larger subspace (the right-continuous convention). Write
$F_{s^-}=\bigcup_{u<s}F_u$ for the subspace immediately before $s$.
Here ``constant between thresholds'' refers to the subspace, not to
the functions belonging to it.
The subspace $F_s$ consists of the functions assigned filtration weight
at most $s$. The indices measure this chosen weight, which need not equal
ordinary polynomial degree. The filtration is
\emph{coordinate-compatible} if
\begin{equation}\label{eq:coordinate-filtration}
 x_j F_s\subseteq F_{s+1}\qquad(j\in[m]).
\end{equation}
In words, if $h\in F_s$, multiplying $h$ by any input coordinate $x_j$
puts it in $F_{s+1}$: coordinate multiplication raises weight by at most
one. Iterating this inclusion, multiplication by a monomial of degree
$e$ raises weight by at most $e$. Taking linear combinations and using
that the filtration is increasing gives
\[
 \mu_P F_s\subseteq F_{s+d}\qquad\text{whenever }\deg P\le d.
\]
This is the property needed in the correlation proof: a degree-$d$ test
cannot affect multiplication components that raise weight by more than
$d$.

The ordinary-degree filtration, with $F_s$ spanned by monomials of degree
at most $\lfloor s\rfloor$, is one example. In general the subspaces may
be chosen to suit $f$ and may be spanned by arbitrary linear combinations
of monomials. We do \emph{not} require the algebra-filtration condition
$F_sF_u\subseteq F_{s+u}$, and no condition on the weight of $1$ is imposed.
For example, on two bits, the filtration with
$F_0=\operatorname{span}\{1,x_1,x_2\}$ and $F_1=B$ (zero below $0$ and
constant between jumps) is coordinate-compatible, although
$x_1x_2\notin F_0$ and hence $F_0F_0\nsubseteq F_0$.

\paragraph{Quotients and the associated graded space.}
For subspaces $W\subseteq V$, the quotient $V/W$ is the vector space
of classes $v+W$, where two representatives are equivalent precisely
when their difference lies in $W$. This is a quotient of vector spaces,
not division of polynomials. Define
\[
 \operatorname{gr}_s B=F_s/F_{s^-},\qquad
 \operatorname{gr}_F B=\bigoplus_{s\in\mathbb Q}\operatorname{gr}_s B.
\]
The sum is external: an element is a tuple of classes, with each class
in its own weight piece and only finitely many nonzero components.
Only jump weights can have nonzero pieces. These pieces are naturally
subspaces of $\operatorname{gr}_F B$, not initially of $B$. Choosing
complements to $F_{s^-}$ in $F_s$, or an adapted weighted basis,
identifies the graded space with $B$ as a vector space; its dimension
is therefore $L$. No such choice is part of the quotient definition.

For ordinary degree, let $V_k$ be the span of multilinear monomials
of degree at most $k$, with $V_k=0$ for $k<0$. Then
$\operatorname{gr}B=\bigoplus_{k\ge0}V_k/V_{k-1}$. A class in
$V_k/V_{k-1}$ retains only the degree-$k$ part; for example,
$[x_1x_2+x_1+1]_2=[x_1x_2]_2$. The monomials of degree exactly $k$
give a basis of this quotient, of dimension $\binom mk$.

If a filtration also satisfies $F_sF_u\subseteq F_{s+u}$, its graded
space has an induced algebra structure, with
$[a]_s[b]_u=[ab]_{s+u}$. Multiplication of tuples is therefore
\emph{not} entrywise: for ordinary degree, its degree-$k$ component is
$\sum_{i+j=k}\xi_i\eta_j$. In that case $[x_i]_1^2=[x_i^2]_2
=[x_i]_2=0$, since $x_i\in V_1$, giving
$\operatorname{gr}B\cong\F_2[x_1,\ldots,x_m]/(x_i^2)$.
Our arbitrary coordinate-compatible filtrations need not be algebra
filtrations. For them we use only the associated graded \emph{vector
space} and the linear operators induced on it, not an induced algebra
multiplication.

\paragraph{Operator shifts and symbols.}
A linear operator $A:B\to B$ has shift at most $D\in\mathbb Q$
if $AF_s\subseteq F_{s+D}$ for every $s$.
Put $V_s=F_s/F_{s^-}$ and $V=\operatorname{gr}_F B=\bigoplus_s V_s$.
Its \emph{degree-$D$ graded operator}, also called its
\emph{degree-$D$ symbol}, is the linear map
\[
 \operatorname{gr}_D(A):V\longrightarrow V,\qquad
 \operatorname{gr}_D(A)\left(\sum_s(u_s+F_{s^-})\right)
 =\sum_s\left(Au_s+F_{(s+D)^-}\right),
\]
where $u_s\in F_s$ and the summand on the right lies in $V_{s+D}$.
All sums have finite support. If $D$ is the largest nonzero shift,
we call $\operatorname{gr}_D(A)$ the \emph{leading graded operator}
of $A$, or simply its leading operator. The word ``symbol'' names
this operator on $V$; it does not denote the original operator on $B$. A weighted
basis is an equivalent description: $F_s$ is spanned by basis vectors
of weight at most $s$, and \eqref{eq:coordinate-filtration} says that
each coordinate multiplier raises weight by at most one. More explicitly,
if the chosen basis is $b_1,\ldots,b_L$, with weights $w_1,\ldots,w_L$, then
\[
 x_jb_a=\sum_b c^{(j)}_{ba}b_b,
 \qquad c^{(j)}_{ba}\ne0\ \Longrightarrow\ w_b\le w_a+1.
\]
For clarity, if $f b_a=\sum_b M_{ba}b_b$ and $f\ne0$, the leading
shift of multiplication by $f$ is exactly
\[
 D=\max_{M_{ba}\ne0}(w_b-w_a).
\]
It is the largest weight increase that actually occurs, or equivalently
the smallest shift bound for $\mu_f$. Its leading operator keeps only
the matrix entries attaining that increase:
\[
 T(\overline b_a)=
 \sum_{b:w_b-w_a=D}M_{ba}\,\overline b_b.
\]
Here $\overline b_a$ denotes the class of $b_a$ in its weight piece of
the associated graded space; smaller weight increases are discarded.
The operator $T$ is generally different from multiplication by $f$
on the original function space. For example, for $f=x_1x_2$ with
ordinary-degree weights on $1,x_1,x_2,x_1x_2$, the leading shift is $2$.
Then $T(\overline1)=\overline{x_1x_2}$ and $T$ kills the other three
basis vectors, so $\rank T=1$, even though $fx_1=fx_2=f$ in $B$.

The associated graded space has the same dimension $L=2^m$ as $B$;
for $t$ disjoint copies, the corresponding dimension is $L^t$.

\paragraph{Why rational indices, and an equivalent integer convention.}
Rational indexing is a normalization convenience, not an essential
assumption of the proof. Integer-indexed filtrations are allowed and
already suffice for the ordinary-degree and majority constructions below.
Rational weights let us rescale different certificates to the same leading
shift while keeping coordinate cost at most one. For example, multiplying
all weights of a shift-$5$ certificate by $3/5$ changes its leading shift
to $3$ and cannot increase the coordinate cost. This is the normalization
used in the product statement of Theorem~\ref{thm:general-filtration}.

An entirely equivalent formulation uses an integer-indexed filtration
$(H_k)_{k\in\mathbb Z}$ with an explicit positive integer coordinate cost
$c$:
\[
 x_jH_k\subseteq H_{k+c}.
\]
Then every degree-$d$ test has shift at most $cd$, so the theorem requires
a leading shift $K>cd$ and gives exactly the same rank bound. To pass from
rational to integer indices, choose $c$ clearing the denominators of all
jump values and put $H_k=F_{k/c}$. The leading shift becomes $K=cD$ and
its rank is unchanged. Conversely, divide all integer weights by $c$.
The same conversion preserves every gap condition $b-a>d$, replacing it
by $c(b-a)>cd$, so it also preserves the full criterion in Appendix~\ref{app:full-criterion}. Clearing
denominators scales both the coordinate cost and the degree threshold;
simply rounding weights while retaining unit cost is not this conversion.

\begin{lemma}[Rank does not increase on taking a symbol]
\label{lem:filtered-rank-general}
If $A$ has shift at most $D$ and degree-$D$ symbol $T$, then
$\rank A\ge\rank T$.
\end{lemma}
\begin{proof}
Write $\operatorname{gr}_s B=F_s/F_{s^-}$, so that
$\operatorname{gr}_F B=\bigoplus_s\operatorname{gr}_s B$, with only
finitely many nonzero summands. The assumption on $A$ implies
\[
 AF_{s^-}\subseteq F_{(s+D)^-}.
\]
Indeed, if $v\in F_{s^-}$, then $v\in F_u$ for some $u<s$, and hence
$Av\in F_{u+D}\subseteq F_{(s+D)^-}$. Thus the map
\[
 T_s:\operatorname{gr}_s B\longrightarrow\operatorname{gr}_{s+D}B,
 \qquad v+F_{s^-}\longmapsto Av+F_{(s+D)^-},
\]
is well defined. Explicitly, $T=\operatorname{gr}_D(A)$ is defined by
\[
 T\left(\sum_s v_s\right)=\sum_s T_s(v_s),\qquad
 v_s\in\operatorname{gr}_s B,
\]
with each output placed in $\operatorname{gr}_{s+D}B$.
Thus $T_s$ is the restriction of $T$ to $\operatorname{gr}_s B$.

For each $s$, put $r_s=\rank T_s$ and choose classes
$\overline v_{s,1},\ldots,\overline v_{s,r_s}$ whose images under $T_s$
are linearly independent. Choose representatives $v_{s,j}\in F_s$.
Different input grades $s$ map to different output grades $s+D$, so
\[
 \rank T=\sum_s r_s.
\]
We claim that the actual vectors $Av_{s,j}$, taken over all these choices,
are linearly independent in $B$.

Suppose, to the contrary, that there is a relation
\[
 \sum_{s,j}c_{s,j}Av_{s,j}=0
\]
with at least one nonzero coefficient. Let $s_*$ be the largest input
weight with some $c_{s_*,j}\ne0$. Every term with $s<s_*$ lies in
$F_{s+D}\subseteq F_{(s_*+D)^-}$, whereas all terms of the relation lie
in $F_{s_*+D}$. Project the relation to
$F_{s_*+D}/F_{(s_*+D)^-}$. All smaller-weight terms disappear, leaving
\[
 \sum_j c_{s_*,j}T_{s_*}(\overline v_{s_*,j})=0.
\]
This contradicts the chosen independence at weight $s_*$. Therefore the
$\sum_s r_s$ vectors $Av_{s,j}$ are independent and belong to $\im A$,
which proves $\rank A\ge\sum_s r_s=\rank T$. If $T=0$, the inequality
is immediate.
\end{proof}

\begin{lemma}[Square-zero tensor identity]\label{lem:general-squarezero}
Let $V,W$ be finite-dimensional vector spaces over a field of
characteristic two, and let $T:V\to V$ and $S:W\to W$ satisfy
$T^2=S^2=0$. For a square-zero operator $R$ on a space $U$, put
$h(R)=\dim U-2\rank R$. Then
$N=T\otimes I_W+I_V\otimes S$ is square-zero and
\[
 h(N)=h(T)h(S).
\]
\end{lemma}
\begin{proof}
\emph{Step 1: describe a square-zero operator.}
Let $n=\dim V$ and $r=\rank T$. Since $T^2=0$, we have
$\im T\subseteq\ker T$. Choose a basis $v_1,\ldots,v_r$ of $\im T$
and vectors $u_i$ with $Tu_i=v_i$. Extend the $v_i$ to a basis of
$\ker T$ by vectors $z_1,\ldots,z_{n-2r}$. The number of additional
vectors is $(n-r)-r=n-2r$, which is nonnegative.

The vectors $u_i,v_i,z_j$ form a basis of $V$: applying $T$ to a
relation first forces all coefficients of the $u_i$ to vanish, and the
remaining coefficients vanish because the $v_i,z_j$ form a basis of the
kernel. In this basis,
\[
 Tu_i=v_i,\qquad Tv_i=0,\qquad Tz_j=0.
\]
Thus $T$ is a direct sum of $r$ two-dimensional pairs and $h(T)=n-2r$
one-dimensional zero maps. Also $h(R)$ is additive under invariant
direct sums, since both dimension and rank are additive.

\emph{Step 2: tensoring a pair contributes zero to $h$.}
First note that $T\otimes I$ and $I\otimes S$ commute. In
characteristic two,
\[
 N^2=T^2\otimes I+2T\otimes S+I\otimes S^2=0.
\]
Consider a pair $U=\operatorname{span}\{u,v\}$ with $Tu=v$ and $Tv=0$.
Identify $U\otimes W$ with $W\oplus W$ by writing a vector as
$u\otimes a+v\otimes b$. On this summand, $N$ acts as
\[
 (a,b)\longmapsto(Sa,a+Sb).
\]
Its kernel consists exactly of the vectors $(Sb,b)$ with $b\in W$.
Indeed, the second coordinate vanishes precisely when $a=Sb$, and then
the first coordinate is $S^2b=0$. This parametrization is injective
because it retains $b$ as its second coordinate. Hence the kernel has
dimension $\dim W$, and rank--nullity gives rank $\dim W$ on the
$2\dim W$-dimensional summand. Its contribution to $h(N)$ is therefore
$2\dim W-2\dim W=0$.

\emph{Step 3: tensoring a zero line contributes $h(S)$.}
On $\operatorname{span}\{z_j\}\otimes W$, the operator $N$ is simply
$S$, because $Tz_j=0$. Each of the $h(T)$ zero lines therefore
contributes $h(S)$. All pair summands contribute zero by Step 2.
Adding the contributions proves $h(N)=h(T)h(S)$.

In particular, the tensor sum remains square-zero, so the identity can
be iterated on any number of factors. This is where the characteristic-two
assumption is needed in the iteration.
\end{proof}

\begin{theorem}[General leading-rank sufficient condition]
\label{thm:general-filtration}
Let $f:\F_2^m\to\F_2$, and set $L=\dim_{\F_2}B=2^m$.
Suppose a coordinate-compatible filtration of $B$ gives $\mu_f$ leading
shift $D>d\ge0$ and leading operator $T$ of rank $r$. Then, for every $t\ge1$,
\begin{equation}\label{eq:general-filtration-bound}
 \rho_d(f^{\oplus t})\le(1-2r/L)^t.
\end{equation}
More generally, disjoint cores with such certificates of normalized ranks
$\alpha_i$ satisfy $\rho_d(\bigoplus_i f_i)\le\prod_i(1-2\alpha_i)$.
Every competing polynomial has unrestricted cross-block terms.
\end{theorem}
\begin{proof}
\emph{Step 1: the leading operator $T$ is square-zero.}
Every element of the Boolean function algebra satisfies $f^2=f$;
equivalently, multiplication by $f$ satisfies $\mu_f^2=\mu_f$.
Composition of two operators of shift at most $D$ has shift at most
$2D$, and its degree-$2D$ symbol is the composition of their degree-$D$
symbols. To see this directly, start with a vector of weight $s$.
Only its weight-$(s+D)$ component after the first application can
contribute at weight $s+2D$ after the second: every smaller-weight
component remains strictly below $s+2D$. Thus the degree-$2D$ symbol of
$\mu_f^2$ is $T^2$.

But $\mu_f^2=\mu_f$ has shift at most $D$, and $D>d\ge0$ implies
$D<2D$. Its degree-$2D$ symbol is therefore zero. Consequently
\[
 T^2=0,\qquad \im T\subseteq\ker T,\qquad 0\le r\le L/2.
\]
In particular the base $1-2r/L$ in the claimed bound lies in $[0,1]$.

\emph{Step 2: a lower-degree perturbation has the same symbol.}
Let $P$ be any polynomial of degree at most $d$. Coordinate compatibility
implies $\mu_PF_s\subseteq F_{s+d}$. Since $s+d<s+D$, this image is
contained in $F_{(s+D)^-}$, so the degree-$D$ symbol of $\mu_P$ is zero.
Multiplication by the constant $1$ is the identity and has shift zero,
so it also has zero degree-$D$ symbol. Therefore both
\[
 \mu_{f+P}=\mu_f+\mu_P
 \quad\text{and}\quad
 \mu_{f+P+1}=\mu_f+\mu_P+I
\]
have shift at most $D$ and degree-$D$ symbol $T$. By
Lemma~\ref{lem:filtered-rank-general}, both operators have rank at
least $r$.

\emph{Step 3: multiplication rank counts a fiber, giving the one-copy bound.}
For each $a\in\F_2^m$, let
\[
 \delta_a(x)=\prod_{j:a_j=1}x_j\prod_{j:a_j=0}(1+x_j).
\]
This is the indicator of the point $a$. The $L$ point indicators form a
basis of $B$, and for any Boolean function $H$,
\[
 \mu_H\delta_a=H(a)\delta_a.
\]
Thus multiplication by $H$ is diagonal in this basis, with one nonzero
diagonal entry for each point in its one-fiber. In particular,
\[
 \rank\mu_H=|\{a:H(a)=1\}|,\qquad
 \rank\mu_{H+1}=|\{a:H(a)=0\}|.
\]
Apply this to $H=f+P$. Step 2 bounds both fiber sizes below by $r$.
If $p=\Prb[H(X)=1]$, uniformity of $X$ gives
\[
 \frac rL\le p\le1-\frac rL,
 \qquad
 \left|\E(-1)^{H(X)}\right|=|1-2p|\le1-\frac{2r}{L}.
\]
This proves the asserted estimate for $t=1$. The same reasoning works
on any number of variables, once its leading symbol and rank are known.

\emph{Step 4: construct the filtration on all $t$ blocks.}
The function algebra on $t$ disjoint $m$-bit blocks is
$B^{\otimes t}$, of dimension $L^t$. Give a tensor of weighted basis
vectors the sum of their weights; equivalently, its filtration is
\[
 \mathcal F_s=
 \sum_{s_1+\cdots+s_t\le s}F_{s_1}\otimes\cdots\otimes F_{s_t}.
\]
Each input coordinate acts on just one factor and raises that factor's
weight by at most one. It therefore raises total weight by at most one.
Every degree-at-most-$d$ polynomial in \emph{all} $tm$ variables has
shift at most $d$ on this tensor filtration: apply this observation to
each coordinate of a monomial and then take linear combinations.
The argument uses total degree only, so monomials may meet any number of
blocks.

Put $H(x^{(1)},\ldots,x^{(t)})=\sum_{i=1}^t f(x^{(i)})$.
Its multiplication operator is
\[
 \mu_H=\sum_{i=1}^t
 I^{\otimes(i-1)}\otimes\mu_f\otimes I^{\otimes(t-i)}.
\]
It has shift at most $D$. On the associated graded space, naturally
identified with $(\operatorname{gr}_F B)^{\otimes t}$, its degree-$D$
symbol is
\[
 T_t=\sum_{i=1}^t
 I^{\otimes(i-1)}\otimes T\otimes I^{\otimes(t-i)}.
\]
Indeed, a summand changes only its own factor, and its total weight
increase is $D$ precisely when that factor contributes its degree-$D$
symbol. Lower-shift components disappear in this symbol.

\emph{Step 5: compute the rank of $T_t$ and bound both global fibers.}
By Step 1 and Lemma~\ref{lem:general-squarezero}, $T_t$ is square-zero
and repeated application of the tensor identity gives
\[
 h(T_t)=h(T)^t=(L-2r)^t.
\]
If $r_t=\rank T_t$, this says
\[
 L^t-2r_t=(L-2r)^t,
 \qquad
 1-\frac{2r_t}{L^t}=\left(1-\frac{2r}{L}\right)^t.
\]
Now take any degree-at-most-$d$ polynomial $P$ on all $tm$ variables.
By Step 4 it has shift at most $d<D$. Hence both $\mu_{H+P}$ and
$\mu_{H+P+1}$ have degree-$D$ symbol $T_t$. Lemma~\ref{lem:filtered-rank-general}
and the point-indicator argument show that both fibers of $H+P$ have
at least $r_t$ points. Therefore
\[
 \left|\E(-1)^{H+P}\right|
 \le1-\frac{2r_t}{L^t}
 =\left(1-\frac{2r}{L}\right)^t.
\]
Maximizing over all such $P$ proves \eqref{eq:general-filtration-bound}.
Notice that we never factored the correlation with $P$ across blocks;
the tensor identity is applied to the leading operators instead.

\emph{Step 6: different cores give the product bound.}
Let core $i$ have function-space dimension $L_i$, leading shift $D_i>d$,
and leading rank $r_i$, with $\alpha_i=r_i/L_i$. To align the shifts,
put $D_*=\min_iD_i$ and multiply every weight in factor $i$ by
$\lambda_i=D_*/D_i\le1$. A coordinate now raises weight by at most
$\lambda_i\le1$, so coordinate compatibility is preserved. The leading
shift becomes $D_*$, and the leading matrix and its rank are unchanged.
All weights remain rational.

Use the tensor filtration for these rescaled factors. The degree-$D_*$
symbol is the tensor sum of their leading operators $T_i$. Its dimension
is $L_{\mathrm{tot}}=\prod_iL_i$, and the iterated identity gives
\[
 \frac{h(\boxplus_iT_i)}{L_{\mathrm{tot}}}
 =\prod_i\frac{L_i-2r_i}{L_i}
 =\prod_i(1-2\alpha_i).
\]
The same two-fiber argument bounds the correlation by this quantity.
If a factor is assigned the trivial rank-zero certificate, give all its
basis vectors weight zero. Its multiplication operator has shift zero
and contributes a zero operator to the degree-$D_*$ symbol; its
normalized $h$ contribution is one, as required. If all factors have
rank-zero certificates, the claimed bound is simply $\rho_d\le1$.
\end{proof}

\subsection{A complete majority proof from a single filtration}
\label{subsec:majority-filtration}

Let $m=2r+1$ and $M_m(x)=\ind[|x|\ge r+1]$. We first record the
elementary interpolation fact that supplies the certificate.

\begin{lemma}[Interpolation on the two halves of the cube]
\label{lem:majority-interpolation}
Restriction of $V_r$ to either $\{|x|\le r\}$ or $\{|x|\ge r+1\}$
is a linear isomorphism. In particular,
\begin{equation}\label{eq:majority-direct-sum}
 B=V_r\oplus M_m V_r.
\end{equation}
\end{lemma}
\begin{proof}
Both half-cubes and $V_r$ have dimension $2^{m-1}$, using binomial
symmetry. On the lower half, label inputs by their support $T$, $|T|\le r$.
The evaluation matrix of monomials $x_S$, $|S|\le r$, has entries
$\ind[S\subseteq T]$. In an ordering by cardinality it is triangular
with diagonal one, so it is invertible over every field. Complementing
all input bits preserves degree and exchanges the two halves, proving
the other assertion. If $a+M_m b=0$ with $a,b\in V_r$, restriction to
the lower half forces $a=0$, and restriction to the upper half then
forces $b=0$. Dimensions prove \eqref{eq:majority-direct-sum}.
\end{proof}

\begin{theorem}[XOR of majority via the general criterion]
\label{thm:majority-filtration}
For odd $m=2r+1$, $0\le d\le r$, and $t\ge1$, put
\[
 \beta_{m,d}=1-2^{1-m}\sum_{k=0}^{r-d}\binom mk
            =2^{-m}\sum_{k=r-d+1}^{r+d}\binom mk.
\]
Then
\begin{equation}\label{eq:majority-main}
 \boxed{\rho_d(M_m^{\oplus t})\le\beta_{m,d}^{\,t}
       \le\min\{1,2d/\sqrt m\}^{\,t}.}
\end{equation}
More generally, for disjoint odd block sizes $m_i=2r_i+1$ with $d\le r_i$,
the correlation is at most $\prod_i\beta_{m_i,d}$.
\end{theorem}
\begin{proof}
Use the integer-jump filtration
\begin{equation}\label{eq:majority-filtration}
 F_j=\begin{cases}
 0,&j<0,\\
 V_{r-d+j},&0\le j\le d,\\
 B,&j\ge d+1,
 \end{cases}
\end{equation}
extended by $F_s=F_{\lfloor s\rfloor}$. A coordinate raises polynomial
degree by at most one, so this filtration is compatible. Multiplication
by $M_m$ has shift at most $D=d+1$. Its degree-$D$ symbol has only the
component
\[
 V_{r-d}=F_0\longrightarrow B/F_d=B/V_r,
 \qquad u\longmapsto M_m u\pmod{V_r}.
\]
This component is injective by \eqref{eq:majority-direct-sum}. Its rank
is $\sum_{k\le r-d}\binom mk$, and it is nonzero. The general theorem
therefore gives the first inequality and the unequal-block version.

Binomial symmetry gives the displayed expression for $\beta_{m,d}$.
Its central interval contains $2d$ levels, each of mass at most
$2^{-m}\binom mr\le1/\sqrt m$. Here is an elementary proof of the
last estimate. With $a_r=4^{-r}\binom{2r}r$, induction gives
$a_r\le1/\sqrt{2r+1}$: the induction step follows from
$(2r+1)(2r+3)\le(2r+2)^2$ and
$a_{r+1}/a_r=(2r+1)/(2r+2)$. The odd central mass is
$(2r+1)a_r/(2r+2)\le1/\sqrt{2r+1}$. This proves the second inequality.
For $d=0$ the interval is empty and the correlation is zero, as required
by balance.
\end{proof}

Choosing any odd $m\ge16d^2$, $d\ge1$, makes the bound at most $2^{-t}$.
Taking $m$ to be the least such odd integer gives $m\le17d^2$ and hence
$\rho_d(M_m^{\oplus t})\le\exp[-(\ln2)n/(17d^2)]$ for $n=tm$.
This recovers the majority XOR scale of~\cite{mainrev} directly from our
filtration condition, without an assumption that the adversarial test
splits across blocks. It is an upper bound, not a claim of exact attainment.

\section{Elementary symmetric cores: exact correlation}\label{sec:elementary}
For a dyadic integer $D\ge2$, define
\[
\sigma_{D,m}(x)=\sum_{\substack{S\subseteq[m]\\|S|=D}}x_S,
\qquad
\eta(m,D)=2^{-m}\sum_{r=0}^{D-1}
\left|\sum_{j\ge0}(-1)^j\binom m{r+jD}\right|.
\]
The first expression is zero when $D>m$.
\begin{theorem}[Elementary-core correlation]\label{thm:maincore}
The elementary core is the Hamming-weight digit
$\sigma_{D,m}(x)=\binom{|x|}{D}\bmod2
=\lfloor |x|/D\rfloor\bmod2$.
For any disjoint blocks of sizes $m_1,\ldots,m_b$,
\[
\rho_{D-1}\left(\bigoplus_{i=1}^b\sig_{D,m_i}\right)
=\prod_{i=1}^b\eta(m_i,D).
\]
The upper bound allows every polynomial of total degree at most $D-1$,
including arbitrary monomials crossing the blocks.
Writing $\lambda_D=\cos(\pi/(2D))$, for $m\ge D^2$ one has
\[
\lambda_D^m\le\eta(m,D)\le\tfrac32e^{-m/D^2}
\le\exp[-m/(2D^2)].
\]
Consequently, if $D$ is the least power of two strictly exceeding $d\ge1$,
\begin{equation}\label{eq:Dchoice}d<D\le2d,\end{equation}
and $n=\sum_i m_i$ with every $m_i\ge D^2$, then
\[
\rho_d\left(\bigoplus_i\sig_{D,m_i}\right)
 \le\exp[-n/(8d^2)].
\]
\end{theorem}
The elementary core has the simple Hamming-weight form
\[
\boxed{\sigma_{D,m}(x)=\binom{|x|}{D}\bmod2
                 =\left\lfloor |x|/D\right\rfloor\bmod2.}
\]
It is symmetric under all input permutations and, when $m\ge D$,
has algebraic degree exactly $D$. We prove the formula first, then
prove the pairing recurrence and a random-walk formula for equality.

\subsection{Hamming-weight digits and residue masks}
\begin{lemma}[Binary form of the elementary symmetric functions]
\label{lem:binaryform}
For $j\ge0$, $\sigma_{j,m}(x)=\binom{|x|}{j}\bmod2$.
Writing $j=\sum_t j_t2^t$ and $|x|=\sum_t w_t2^t$, this equals
$\prod_{t:j_t=1}w_t$. In particular $\sigma_{2^a,m}(x)=w_a$.
Every Boolean function of $|x|\bmod 2^a$ has algebraic degree
at most $2^a-1$.
\end{lemma}
\begin{proof}
Exactly $\binom{|x|}{j}$ degree-$j$ squarefree monomials equal one
at $x$. In $\mathbb F_2[T]$, repeated squaring gives
\[
(1+T)^{|x|}=\prod_{t:w_t=1}(1+T^{2^t}).
\]
The coefficient of $T^j$ is one precisely when every nonzero binary
digit of $j$ is also a nonzero digit of $|x|$. This proves the first
claims. A Boolean function of the lower $a$ digits has a multilinear
polynomial representation in those digits. Substituting
$w_t=\sigma_{2^t,m}(x)$ gives degree at most
$\sum_{t=0}^{a-1}2^t=2^a-1$; multilinear reduction cannot increase it.

Here is an explicit representation for the Boolean function just used.
For $g:\{0,1\}^a\to\F_2$, write
\[
g(z)=\sum_{u\in\{0,1\}^a}g(u)
       \prod_{t:u_t=1}z_t\prod_{t:u_t=0}(1+z_t).
\]
At a Boolean input $z$, exactly the summand indexed by $u=z$ survives.
Expanding gives a multilinear polynomial in the digits, and the weighted
degree after substitution is at most $\sum_{t<a}2^t$.
This also proves the claim for an arbitrary choice of residue signs,
without assuming that the residue function has any special structure.

For completeness, the coefficient comparison uses uniqueness of binary
expansion: a selection of distinct powers $2^t$ sums to $j$ if and only
if it selects exactly the nonzero binary digits of $j$. In particular,
when $j=D=2^a$, the coefficient is $w_a$. Writing
$w=2^{a+1}q+2^aw_a+r$ with $0\le r<2^a$ gives
\[
\left\lfloor\frac wD\right\rfloor=2q+w_a,
\qquad
\binom wD\bmod2=w_a
=\left\lfloor\frac wD\right\rfloor\bmod2.
\]
The power-of-two hypothesis is essential: $\binom43\bmod2=0$,
whereas $\lfloor4/3\rfloor\bmod2=1$.
\end{proof}
\subsection{From leading-part rank to correlation}\label{sec:algebra}

Let
\begin{equation}
\mathcal A_n=\F_2[x_1,\ldots,x_n]/(x_1^2,\ldots,x_n^2).
\end{equation}
It has basis $x_S=\prod_{i\in S}x_i$, indexed by subsets of $[n]$, and dimension $2^n$. This algebra is different from the Boolean function algebra
\begin{equation}
\mathcal B_n=\F_2[x_1,\ldots,x_n]/(x_1^2-x_1,\ldots,x_n^2-x_n).
\end{equation}
The latter is identified, by evaluation, with all $\F_2$-valued functions on the Boolean cube.

If $f\in\mathcal A_n$ is homogeneous of positive degree, multiplication $\mu_f:a\mapsto fa$ satisfies $\mu_f^2=0$: in characteristic two, $f^2$ is a sum of squared positive-degree monomials, all zero in $\mathcal A_n$. Define
\begin{equation}
h(f)=\dim\ker\mu_f-\dim\im\mu_f
=2^n-2\rank\mu_f.
\end{equation}
Here the rank is computed in $\mathcal A_n$; the multiplication
operator in $\mathcal B_n$ is different, although the same polynomial
can be represented in both algebras.

\begin{lemma}[Leading homogeneous part]\label{lem:leading}
Suppose $F\in\mathcal B_n$ has degree $D\ge1$ and leading homogeneous part $f$. Then
\begin{equation}\label{eq:leading-bound}
\left|\E(-1)^F\right|\le2^{-n}h(f).
\end{equation}
In particular, the same bound holds for $F=f+P$ whenever $\deg P<D$.
\end{lemma}
\begin{proof}
Use the ordinary-degree filtration of $\mathcal B_n$. Each coordinate
raises degree by at most one, its associated graded algebra is
$\mathcal A_n$, and the degree-$D$ symbol of $\mu_F$ is multiplication
by $f$ there. Apply the one-copy fiber argument of
Theorem~\ref{thm:general-filtration}, or equivalently apply that theorem
to the core $f$ with perturbation $F-f$ of degree at most $D-1$.
\end{proof}

For a homogeneous positive-degree polynomial $F$ on $m$ variables,
we use the normalized quantity
\begin{equation}\label{eq:nu-definition}
\nu(F)=2^{-m}h(F)=1-2^{1-m}\rank_{\mathcal A_m}(\mu_F).
\end{equation}
Unused variables multiply both $h(F)$ and the ambient dimension
by the same factor, and hence do not change $\nu(F)$.

\begin{lemma}[Disjoint sums]\label{lem:kunneth}
For positive-degree homogeneous $f,g$ of the same degree on disjoint variables,
$h(f+g)=h(f)h(g)$. Equivalently $\nu(f+g)=\nu(f)\nu(g)$.
\end{lemma}
\begin{proof}
The multiplication map of $f+g$ in the truncated algebra is
$\mu_f\otimes I+I\otimes\mu_g$. Apply
Lemma~\ref{lem:general-squarezero}.
\end{proof}

\subsection{A direct rational proof of the correlation upper bound}
\label{sec:rationalbinary}

The following argument evaluates the ordinary-degree certificate in
Theorem~\ref{thm:general-filtration}. It requires no inclusion-matrix
diagonalization or spectral formula; the general theorem already handles
arbitrary cross-block terms in the competing polynomial.

Write
\[
 a_D(m)=\nu(\sig_{D,m})
 =1-\frac{2\rank(\mu_{\sig_{D,m}})}{2^m};
\]
set $a_D(m)=1$ when $m<D$. We now obtain an exact binomial recurrence
for this \emph{certificate}, followed by a rational estimate.
\begin{lemma}[Pairing and the exact recurrence]\label{simp:lem:pairing}
For $r=\lfloor m/2\rfloor$ put
\[
 u_i=x_{2i-1}+\sum_{j=2i+1}^{m}x_j,\qquad
 v_i=x_{2i}+\sum_{j=2i+1}^{m}x_j\qquad(1\le i\le r).
\]
This is an invertible linear coordinate system, together with the leftover
$x_m$ when $m$ is odd. In $\mathcal A_m$,
\begin{equation}\label{simp:eq:pairing}
 \sig_{2D,m}(x)=\sig_{D,r}(u_1v_1,\ldots,u_rv_r).
\end{equation}
Consequently, for every $D\ge1$,
\begin{equation}\label{simp:eq:binary-recurrence}
 a_{2D}(m)=\E_{K\sim\Bin(\lfloor m/2\rfloor,1/2)}a_D(K),
 \qquad a_1(m)=\boldsymbol1_{\{m=0\}}.
\end{equation}
\end{lemma}
\begin{proof}
Every linear form squares to zero in $\mathcal A_m$, and the coordinate change is
triangular with diagonal entries one, so it is an algebra automorphism.
To remove the first pair, write $y$ for the remaining variables,
$L=\sum y_j$, and $e_j=\sig_j(y)$. Counting an extra variable gives
$Le_j=(j+1)e_{j+1}$. For $u=x_1+L$, $v=x_2+L$ we have $L^2=0$ and
\begin{align*}
 \sig_{2D}(x_1,x_2,y)
 &=e_{2D}+(x_1+x_2)e_{2D-1}+x_1x_2e_{2D-2}\\
 &=e_{2D}+(u+v)e_{2D-1}
       +\bigl(uv+(u+v)L\bigr)e_{2D-2}\\
 &=e_{2D}+uv\,e_{2D-2}.
\end{align*}
Repeat to obtain~\eqref{simp:eq:pairing}.

For $z_i=u_iv_i$, the four-dimensional algebra of one pair decomposes under
multiplication by $z_i$ as
\[
 \langle1,u_i,v_i,u_iv_i\rangle
 =\underbrace{\langle1,z_i\rangle}_{J_2}
  \oplus\underbrace{\langle u_i,v_i\rangle}_{J_1\oplus J_1}.
\]
Choose the first summand on $S\subseteq[r]$ and the second elsewhere.
Each such summand has dimension $2^r$ and contains copies of the regular
square-zero algebra on $|S|$ active variables. Its normalized deficit is
$a_D(|S|)$. Averaging equal-dimensional summands gives the binomial recurrence.
The leftover variable does not affect normalization. A nonzero linear form
is a coordinate, so multiplication by it has rank $2^{m-1}$, proving the
initial condition.
\end{proof}

\begin{lemma}[Rational induction]\label{simp:lem:rational}
For dyadic $D\ge1$ and every $m\ge0$,
\begin{equation}\label{simp:eq:rational}
 a_D(m)\le C_D b_D^m,\qquad
 C_D=\frac32-\frac1{2D^2},\qquad b_D=1-\frac1{D^2}.
\end{equation}
For $D=1$ use $0^0=1$.
\end{lemma}
\begin{proof}
The initial condition proves the case $D=1$. If the claim holds at $D$,
put $r=\lfloor m/2\rfloor$ and use the binomial theorem:
\[
 a_{2D}(m)\le C_D\E b_D^K
 =C_D\left(1-\frac1{2D^2}\right)^r
 \le C_D b_{2D}^{2r}
 \le\frac{C_D}{b_{2D}}b_{2D}^m.
\]
The first inequality in the last chain uses
$1-1/(2D^2)\le(1-1/(4D^2))^2$. The final coefficient is at most $C_{2D}$
because the exact difference is
\[
 C_{2D}b_{2D}-C_D=\frac1{32D^4}>0.
\]
This proves the induction without trigonometric or spectral estimates.
\end{proof}

\begin{corollary}[Unrestricted rational elementary-core bound]
\label{cor:rationalbinary}
For dyadic $D\ge2$ and all $m\ge0$,
\[
 \rho_{D-1}(\sig_{D,m})\le a_D(m)
 \le\left(\frac32-\frac{1}{2D^2}\right)
       \left(1-\frac1{D^2}\right)^m
 \le\frac32e^{-m/D^2}.
\]
If $m\ge D^2$, then $a_D(m)\le e^{-m/(2D^2)}$. Hence disjoint
cores on blocks $m_i\ge D^2$ with $n=\sum_i m_i$ satisfy
\[
 \rho_{D-1}\!\left(\bigoplus_i\sig_{D,m_i}\right)
 \le\prod_i a_D(m_i)\le e^{-n/(2D^2)}.
\]
For the first power of two $D>d\ge1$, this gives
$\rho_d\le e^{-n/(8d^2)}$. Every competing polynomial of degree at
most $d$ is allowed, even if its monomials cross all core blocks.
\end{corollary}
\begin{proof}
If $m<D$, the core is zero and its upper bound is the trivial value one.
Otherwise the ordinary-degree filtration has leading shift $D$ and
normalized rank $(1-a_D(m))/2$. Therefore
Theorem~\ref{thm:general-filtration} gives both the one-block bound and
the product bound for all competing tests. The numerical estimate is
Lemma~\ref{simp:lem:rational}. Since $\ln(3/2)<1/2$,
$(3/2)e^{-m/D^2}\le e^{-m/(2D^2)}$ for $m\ge D^2$.
Finally $D\le2d$.
\end{proof}

The bound needed for the exact-degree recursion is even shorter:
for dyadic $a\ge2$,
\begin{equation}\label{eq:rational-seed}
 \nu(\sig_{a,3a^2})\le\frac32e^{-3}<\frac1{13}.
\end{equation}
This replaces the use of the spectral estimate in the constructive
upper-bound argument of Section~\ref{sec:exactdegree}.

\subsection{The exact formula from an absorbed random walk}
\label{subsec:walkexact}
There is a short way to identify the rank deficit $a_D(m)$ exactly,
without computing the graded multiplication ranks.

\begin{lemma}[Reflection identity and survival]\label{lem:walkreflection}
Let $S_t$ be a simple symmetric random walk on $\mathbb Z$, starting
at zero, and let $\tau_D=\inf\{t\ge0:|S_t|=D\}$. For every integer
$D\ge1$ and $m\ge0$,
\begin{equation}\label{eq:walketa}
 \eta(m,D)=\Prb(\tau_D>m).
\end{equation}
When $D$ is dyadic, this satisfies precisely the binomial recurrence
\begin{equation}\label{eq:walkrecurrence}
 \eta(m,2D)=\E_{K\sim\Bin(\lfloor m/2\rfloor,1/2)}\eta(K,D),
 \quad \eta(m,1)=\ind_{\{m=0\}}.
\end{equation}
\end{lemma}
\begin{proof}
Write $p_m(w)=2^{-m}\binom mw$, extended by zero. For $|z|\le D$
with $m+z$ even, define
\[
 q_m(z)=\sum_{j\in\mathbb Z}(-1)^j
       p_m\left(\frac{m+z}{2}+jD\right).
\]
The binomial recurrence shows
$q_{m+1}(z)=[q_m(z-1)+q_m(z+1)]/2$ wherever the terms are
reachable. Its initial condition is $q_0(z)=\ind_{\{z=0\}}$.
At the reachable boundary points $z=\pm D$, the summands cancel
in pairs under the reflection
$w\mapsto m-w$, using $p_m(w)=p_m(m-w)$; hence $q_m(\pm D)=0$.
These are exactly the transition, initial, and absorbing boundary
conditions of the killed walk. Therefore
$q_m(z)=\Prb(S_m=z,\tau_D>m)\ge0$.

As $z$ ranges over reachable interior positions, the residues
$(m+z)/2\pmod D$ occur exactly once except that, when $m$ and
$D$ have the same parity, one residue is represented by the
zero-valued boundary $z=D$. Each signed residue-binomial sum in
$\eta(m,D)$ is $q_m(z)$ up to an overall sign. Taking absolute
values and summing thus gives the survival probability.

To obtain the recurrence, group a walk stopped at $\pm2D$ into
pairs of steps. The displacement of each pair is $-2,0,+2$ with
probabilities $1/4,1/2,1/4$. The even boundary $\pm2D$ cannot
be visited at an odd time, so the final unpaired step, if present,
changes no survival event. Delete all zero-displacement pairs,
and divide the remaining displacements by two. Conditional on the
number $K\sim\Bin(\lfloor m/2\rfloor,1/2)$ of nonzero pairs,
this is an ordinary $K$-step symmetric random walk absorbed at
$\pm D$. This proves the recurrence and the stated base case.
\end{proof}

\begin{corollary}[Exact rank deficit and exact correlation]
\label{thm:core-exact}
For every dyadic $D\ge1$ and every $m\ge0$,
\begin{equation}\label{eq:etaequalsnu}
  \nu(\sig_{D,m})=a_D(m)=\eta(m,D).
\end{equation}
For dyadic $D\ge2$ and any disjoint blocks,
\[
 \rho_{D-1}\left(\bigoplus_i\sigma_{D,m_i}\right)
 =\prod_i\eta(m_i,D).
\]
\end{corollary}
\begin{proof}
The sequences $a_D(m)$ and $\eta(m,D)$ have the same base
at $D=1$ and, by Lemmas~\ref{simp:lem:pairing} and
\ref{lem:walkreflection}, the same doubling recurrence.
Induction on $\log_2D$ proves their equality.

Let $W=|x|$. A polynomial of degree below $D$ can implement any
prescribed Boolean sign on $W\bmod D$ by
Lemma~\ref{lem:binaryform}. Choosing its signs to align the
signed binomial residue sums gives degree-$(D-1)$ correlation
exactly $\eta(m,D)$ on one block, and independent choices give
a product witness on disjoint blocks. Conversely, the ordinary-degree
filtration has rank density $(1-a_D(m_i))/2$ on block $i$.
Theorem~\ref{thm:general-filtration} bounds every cross-block
degree-$(D-1)$ test by $\prod_i a_D(m_i)=\prod_i\eta(m_i,D)$.
If a block has $m_i<D$, its core is zero and its factor is one.
\end{proof}

\begin{corollary}[A matching lower bound for dyadic cores]
\label{prop:eta}
For dyadic $D\ge2$ and all $m\ge0$,
\begin{equation}\label{eq:eta-lower}
 \eta(m,D)\ge\cos\left(\frac{\pi}{2D}\right)^m
 \ge \exp\left(-\frac{\pi^2 m}{4D^2}\right).
\end{equation}
Combined with Corollary~\ref{cor:rationalbinary}, this implies
$\eta(m,D)=\exp[-\Theta(m/D^2)]$ uniformly for $m\ge D^2$.
\end{corollary}
\begin{proof}
Let $\zeta=e^{\pi i/D}$, so $\zeta^D=-1$. The signed residue sums
in $\eta$ are $A_r=\sum_j(-1)^jp_m(r+jD)$. By the triangle
inequality and the binomial theorem,
\[
 \eta(m,D)=\sum_{r<D}|A_r|
 \ge\left|\sum_{r<D}\zeta^r A_r\right|
 =\left|\E\zeta^W\right|
 =\left|\frac{1+\zeta}{2}\right|^m.
\]
For $D\ge2$, $0\le\pi/(2D)\le\pi/4$ and
$\ln\cos u\ge-u^2$ on this interval, giving the last estimate.
\end{proof}

\begin{proof}[Proof of Theorem~\ref{thm:maincore}]
The Hamming-weight identity is Lemma~\ref{lem:binaryform}; the exact
product identity is Corollary~\ref{thm:core-exact}. The rational
upper bound is Corollary~\ref{cor:rationalbinary}, and the lower
bound is Corollary~\ref{prop:eta}. Since $D\le2d$ for the first
dyadic integer strictly above $d$, the final estimate follows.
\end{proof}

\section{Homogeneous cores of every exact degree}
\label{sec:exactdegree}
In this section $F_s$ denotes a polynomial core, rather than a filtered
subspace as in Section~\ref{sec:generalcriterion}.
The dyadic construction can be corrected to degree exactly $s=d+1$
without changing the quadratic scale. The proof uses only the
square-zero tensor identities and an explicit attaining witness.

\begin{theorem}[Exact degree and matching correlation scale]
\label{thm:exact-degree-main}
For every $s\ge1$ there is an explicit homogeneous Boolean polynomial
$F_s$ of degree exactly $s$ on $M(s)\le9s^2$ variables such that
$\rho_{s-1}(F_s)=\nu(F_s)\le1/3$. For every $b\ge1$,
\begin{equation}\label{eq:exact-degree-product}
 \rho_{s-1}\left(\bigoplus_{j=1}^{b}F_s(x^{(j)})\right)
 =\nu(F_s)^b\le3^{-b}.
\end{equation}
If $s=d+1\ge2$ and $n\ge M(s)$, the sum $H_{n,d}$ of
$\lfloor n/M(s)\rfloor$ copies (ignoring unused variables) has
algebraic degree exactly $d+1$ and satisfies
\begin{equation}\label{eq:exactdegreesharp}
 \boxed{\exp\left(-\frac{\pi^2n}{4(d+1)^2}\right)
 \le \rho_d(H_{n,d})\le
 \exp\left(-\frac{\ln3}{18}\frac{n}{(d+1)^2}\right).}
\end{equation}
In particular, $n\ge9(d+1)^2$ suffices, and all the cores
are evaluable in polynomial time.
\end{theorem}

\begin{lemma}[Sum/product certificates and their attainment]
\label{lem:homologyproduct}
For homogeneous positive-degree $f,g$ on disjoint variables (of the same
degree for the sum assertions),
\begin{align}
 \nu(f+g)&=\nu(f)\nu(g),\label{eq:nusum}\\
 \nu(fg)&=1-\frac{(1-\nu(f))(1-\nu(g))}{2}.
 \label{eq:nuproduct}
\end{align}
Moreover, if each certificate is attained by a polynomial correction
of strictly smaller degree, then the corresponding sum/product
certificate is also attained.
\end{lemma}
\begin{proof}
The sum identity is Lemma~\ref{lem:kunneth}. For the product,
$\mu_{fg}=\mu_f\otimes\mu_g$ and tensor-product ranks multiply;
substituting $\rank\mu_f=2^{m_f}(1-\nu(f))/2$ and the analogous
formula for $g$ proves the second identity.

For attainment, choose lower-degree corrections $u,v$ such that
the corrected Boolean functions $f+u$ and $g+v$ have signed biases
$+\nu(f)$ and $+\nu(g)$ (adjusting constants if needed). Their XOR
has bias $\nu(f)\nu(g)$. The product $(f+u)(g+v)$ has leading
homogeneous part $fg$, while all other terms have degree strictly
below $\deg f+\deg g$. It equals one with probability
$\frac14(1-\nu(f))(1-\nu(g))$, hence its signed bias is
$1-(1-\nu(f))(1-\nu(g))/2=\nu(fg)$.
\end{proof}

\begin{lemma}[The recursive exact-degree core]
\label{thm:exactdegreecore}
For every integer $s\ge1$ there is an explicit homogeneous polynomial
$F_s$ satisfying
\begin{equation}\label{eq:exactdegreehomology}
 \deg F_s=s,\qquad M(s)\le9s^2,\qquad \nu(F_s)\le\frac13.
\end{equation}
Every $F_s$ also attains its certificate against degree-$(s-1)$ tests.
\end{lemma}
\begin{proof}
Put $E_a=\sigma_{a,3a^2}$ for dyadic $a\ge2$.
The rational bound~\eqref{eq:rational-seed} gives
$\nu(E_a)<1/13$. Define $F_1=x_1$. For dyadic $s\ge2$ set
$F_s=E_s$. If $s$ is not dyadic, write $s=a+t$ with $a$ the
largest power of two below $s$ and $1\le t<a$, and use disjoint
variables to define
\begin{equation}\label{eq:exactdegreerecursion}
 F_s=\bigoplus_{j=1}^3 E_a(X^{(j)})F_t(Y^{(j)}).
\end{equation}
Every nonzero summand has degree exactly $a+t=s$, and disjoint
supports prevent cancellation. Assuming $\nu(F_t)\le1/3$,
Lemma~\ref{lem:homologyproduct} gives
\[
 \nu(E_aF_t)\le1-\frac{(12/13)(2/3)}2=\frac9{13},
 \qquad\nu(F_s)\le(9/13)^3<\frac13.
\]
The variable recurrence satisfies
\[
 M(s)=3(3a^2+M(t))\le9a^2+27t^2
 \le9(a+t)^2=9s^2,
\]
since $t<a$. All dyadic leaves attain their certificates by
Corollary~\ref{thm:core-exact}; the one-variable leaf also does.
The attainment part of Lemma~\ref{lem:homologyproduct} therefore
propagates through the recursion. Each leaf is evaluated from a
single binary digit of its input Hamming weight, and the disjoint
recursive formula has polynomial size.
\end{proof}

\begin{proof}[Proof of Theorem~\ref{thm:exact-degree-main}]
The preceding lemma gives normalized ordinary leading rank
$(1-\nu(F_s))/2$. Theorem~\ref{thm:general-filtration} therefore gives
the upper product bound in \eqref{eq:exact-degree-product}, and the
attaining blockwise corrections give equality. For the upper bound take
$b=\lfloor n/M(s)\rfloor\ge n/(2M(s))\ge n/(18s^2)$.

For the lower bound, if $s$ is dyadic, then
$M(s)=3s^2$ and Corollary~\ref{prop:eta} gives
$\nu(F_s)\ge\exp(-3\pi^2/4)$. Hence
\[
 \nu(F_s)^b\ge\exp\left(-\frac{\pi^2n}{4s^2}\right).
\]
If $s$ is not dyadic, then for any square-zero certificates
$\nu(E_aF_t)\ge1/2$. Taking three disjoint copies gives
$\nu(F_s)\ge1/8$. Also $M(s)\ge9a^2>(9/4)s^2$, so
\[
 \nu(F_s)^b\ge\exp\left(-\frac{4\ln8}{9}\frac{n}{s^2}\right)
 \ge\exp\left(-\frac{\pi^2}{4}\frac{n}{s^2}\right).
\]
All correlations are attained; unused coordinates cannot increase
or decrease the maximum against degree-bounded tests. This proves
both inequalities and the assertions about degree and evaluation.
\end{proof}

\section{Universal lower bounds for symmetric cores and limited asymmetry}\label{sec:symmetricuniversal}
This section establishes a lower bound on the \emph{maximum} low-degree correlation, complementary to the constructive upper bounds in Sections~\ref{sec:elementary}--\ref{sec:exactdegree}. In contrast with the exact-correlation calculations for selected cores, the obstruction applies to all symmetric Boolean functions, without any restriction on block size or algebraic degree.

\subsection{Statements and proof overview}
All degrees in this section are multilinear degrees over $\mathbb F_2$,
and inputs are uniformly distributed unless a distribution $\mathcal D$ is specified. For a Boolean function $f$ write
\[
 \rho_d(f)=\max_{\deg P\le d}
       \left|\E_{x\in\mathbb F_2^m}(-1)^{f(x)+P(x)}\right|.
\]
A function is \emph{symmetric} when $f(x)=h(|x|)$ for a Boolean weight
table $h$. The polynomial $P$ in the maximum need \emph{not} be symmetric.

\begin{theorem}[Uniform obstruction for every symmetric core]\label{sym:thm:core}
For all integers $d\ge1$, $m\ge0$, and every symmetric Boolean
function $f$ on $m$ variables, without an assumption on $\deg f$,
\begin{equation}\label{sym:eq:core}
 \boxed{\rho_d(f)\ge \exp\!\left(-128\frac{m}{d^2}\right).}
\end{equation}
In particular, if $m\le Bd^2$ for any fixed $B>0$, then
$\rho_d(f)\ge e^{-128B}$, with an absolute constant in the exponent.
\end{theorem}

\begin{theorem}[Disjoint XORs of arbitrary symmetric cores]\label{sym:thm:xor}
Fix any $d\ge1$ and any symmetric functions
$f_i:\mathbb F_2^{m_i}\to\mathbb F_2$ on disjoint variable blocks,
without block-size restrictions. Define
\[
 F(x)=\bigoplus_{i=1}^t f_i(x^{(i)}),\qquad n=\sum_i m_i.
\]
Then
\begin{equation}\label{sym:eq:xor}
 \boxed{\rho_d(F)\ge\exp\!\left(-128\frac{n}{d^2}\right).}
\end{equation}
The bound survives invertible affine transformations within blocks
and an additional invertible affine transformation of all $n$ variables.
The maximum allows completely unrestricted degree-$d$ tests,
including cross-block terms.
\end{theorem}

Theorem~\ref{sym:thm:arbitrary} extends both bounds to arbitrary
input distributions with an absolute constant $C$ in place of $128$.
Its proof combines the polygon estimate with sampling and pointwise
probabilistic approximation.

\paragraph{Selector-slice extension.}
The uniform one-group bound also applies slice by slice when a limited
number of arbitrary selector variables are present. We include its
short degree-budget argument after the polygon proof.

\subsection{Elementary reductions}
\begin{lemma}[Affine invariance and a universal Fourier floor]\label{sym:lem:affine}
If $L:\mathbb F_2^m\to\mathbb F_2^m$ is an invertible affine map, then $\rho_d(f\circ L)=\rho_d(f)$. For $d\ge1$, every Boolean function on $m$ bits satisfies $\rho_d(f)\ge2^{-m/2}$.
\end{lemma}
\begin{proof}
An affine substitution and its inverse do not increase polynomial degree and preserve the uniform distribution. Substitution therefore permutes the tests in the definition of $\rho_d$. For the second assertion let $g=(-1)^f$. The characters $\chi_a(x)=(-1)^{a\cdot x}$ are an orthonormal basis: averaging $\chi_a\chi_b$ gives zero unless $a=b$. Fourier inversion and orthogonality imply $\sum_a(\E g\chi_a)^2=\E g^2=1$. There are $2^m$ coefficients, so one has absolute value at least $2^{-m/2}$. Its character is the phase of a degree-one polynomial.
\end{proof}

\begin{lemma}[Disjoint product of witnesses]\label{sym:lem:product}
For arbitrary Boolean functions on disjoint blocks,
\begin{equation}\label{sym:eq:product}
 \rho_d\left(\bigoplus_i f_i\right)\ge\prod_i\rho_d(f_i).
\end{equation}
\end{lemma}
\begin{proof}
For each block select an attaining polynomial $P_i$; the test class is finite. The polynomial $P=\sum_iP_i$ has degree at most $d$, not $td$. Independence of the input blocks gives
\[
 \left|\E(-1)^{\sum_i(f_i+P_i)}\right|
 =\prod_i\left|\E(-1)^{f_i+P_i}\right|.
\]
This is one admissible test in the unrestricted maximum, proving the inequality. No equality or upper product bound is asserted.
\end{proof}

\begin{lemma}[Binary weight digits]\label{sym:lem:digits}
Let $q$ be a power of two. Every Boolean function of $|x|\bmod q$ has a symmetric polynomial representation of degree less than $q$. Every symmetric polynomial of degree less than $q$ has this form.
\end{lemma}
\begin{proof}
Put $e_j(x)=\sum_{|S|=j}\prod_{i\in S}x_i$, with $e_0=1$ and $e_j=0$ for $j>m$. Uniqueness of multilinear representation shows that a symmetric polynomial has equal coefficients on monomials of the same size, hence is a sum of the $e_j$.

If $w=\sum_bw_b2^b$, then in $\mathbb F_2[z]$
\[
 (1+z)^w=\prod_{b:w_b=1}(1+z^{2^b}).
\]
Thus $e_j(x)=\binom{|x|}{j}\bmod2$ is the product of those binary digits of $|x|$ whose indices are the one-bits of $j$. For $j<q$ these are exactly the monomial basis on the low $\log_2q$ digits. Their span is the set of all Boolean functions of those digits. This proves both assertions, including when some possible residues are not realized on $m$ bits.
\end{proof}

When we restrict the competing polynomial to be symmetric, write
\[
 \rho_d^{\mathrm{sym}}(f)
 :=\max_{\substack{\deg P\le d\\P\text{ symmetric}}}
       |\E(-1)^{f+P}|.
\]
Thus $\rho_d^{\mathrm{sym}}(f)\le\rho_d(f)$. This restricted notation
is used only for estimates witnessed by symmetric tests; all main
correlation bounds concern the unrestricted quantity $\rho_d$.

\begin{lemma}[Small blocks]\label{sym:lem:small}
For every symmetric $f$ and every power of two $q\ge2$,
\begin{equation}\label{sym:eq:small}
 \rho^{\Sym}_{q-1}(f)\ge1-\frac{2m}{q^2}.
\end{equation}
\end{lemma}
\begin{proof}
Choose $q$ consecutive integer weights centered as nearly as possible about $m/2$. An integer outside this interval has distance at least $q/2$ from $m/2$. The interval uses each residue modulo $q$ once, so Lemma~\ref{sym:lem:digits} supplies a test agreeing with $f$ on all its weights. For $W\sim\operatorname{Bin}(m,1/2)$, Chebyshev's inequality and $\operatorname{Var}(W)=m/4$ give probability at most $m/q^2$ outside. The signed correlation is at least one minus twice that probability. Weights outside $[0,m]$ cause no problem.
\end{proof}

\subsection{Two-part residue tests and a polygon argument}\label{sym:sec:polygon}
The unrestricted test class is crucial: although the core is symmetric
under all permutations, the witness may distinguish two parts of a
partition. We use this freedom to obtain an absolute constant for
\emph{every} ratio $m/d^2$. No Gaussian approximation, compactness or
sublevel-set estimate is needed for the following proof.

\begin{lemma}[Degree of a two-part residue table]\label{sym:sym:lem:polygon-tables}
Let $q$ be a power of two and let $A\subseteq[m]$. Every Boolean function
of
\[
 (|x_A|\bmod q,\ |x_{A^c}|\bmod q)
\]
has polynomial degree at most $2(q-1)$.
\end{lemma}
\begin{proof}
For a set of variables $S$, let $e_j^S$ be its $j$th elementary
symmetric polynomial. On an input of weight $w$, it is
$\binom{w}{j}\bmod2$. Comparing coefficients in
\[
 (1+T)^w=\prod_{b:\,w_b=1}(1+T^{2^b})\quad\text{over }\F_2
\]
shows that $e_j^S$ is the product of the binary digits of $w$ indexed
by the nonzero digits of $j$. Therefore $e_0^S,\ldots,e_{q-1}^S$
span all Boolean functions of $w\bmod q$. Products
$e_a^Ae_b^{A^c}$, with $0\le a,b<q$, span all two-residue tables and
have degree $a+b\le2(q-1)$. Unattained residue pairs may be assigned
arbitrary table values.
\end{proof}

Fix $q\ge4$ dyadic and put $\rho=\rho_{2(q-1)}(f)$. Write
\[
 s_w=(-1)^{h(w)},\qquad p_m(w)=2^{-m}\binom mw,\qquad
 H_r(z)=\sum_{\substack{0\le w\le m\\w\equiv r\ (q)}}s_wp_m(w)z^w
 \quad(0\le r<q).
\]
Let $\zeta=e^{2\pi\mathrm i/q}$ and let $\mathcal P_q$ be the closed regular
polygon with vertices $1,\zeta,\ldots,\zeta^{q-1}$.

\begin{lemma}[Polygon control]\label{sym:lem:polygon}
For every $z\in\mathcal P_q$,
\begin{equation}\label{sym:eq:polygon}
 \sum_{r=0}^{q-1}|H_r(z)|\le\rho.
\end{equation}
\end{lemma}
\begin{proof}
For a fixed $A\subseteq[m]$, write
\[
 c_{a,b}(A)=\E\bigl[(-1)^{f(x)}
 \mathbf1_{\{|x_A|\equiv a,\ |x_{A^c}|\equiv b\ (q)\}}\bigr].
\]
The $c_{a,b}(A)$ are real. Choosing a Boolean residue table with phase
$\operatorname{sgn} c_{a,b}(A)$ (arbitrary when zero) gives, by
Lemma~\ref{sym:sym:lem:polygon-tables},
\[
 \sum_{a,b}|c_{a,b}(A)|\le\rho.
\]
Consequently, for any complex residue table $\Phi$ with $|\Phi|\le1$,
\begin{equation}\label{sym:eq:polygon-boundedtable}
 \left|\E\bigl[(-1)^{f(x)}\Phi(|x_A|\bmod q,|x_{A^c}|\bmod q)\bigr]\right|
 \le\rho.
\end{equation}
This does not identify a complex table with a Boolean polynomial phase;
it follows from the triangle inequality and the preceding optimized
Boolean table.

Let $0\le\alpha\le1$, and select each coordinate for $A$ independently
with probability $\alpha$. For fixed numbers $u_0,\ldots,u_{q-1}$ of
modulus one, apply \eqref{sym:eq:polygon-boundedtable} to the table
\[
 \Phi(a,b)=u_{a+b\bmod q}\zeta^a.
\]
For a fixed input of weight $w$,
\[
 \E_A\zeta^{|x_A|}=(1-\alpha+\alpha\zeta)^w.
\]
Average \eqref{sym:eq:polygon-boundedtable} over $A$ and use the triangle inequality.
For $z=1-\alpha+\alpha\zeta$, this yields
\[
 \left|\sum_r u_r H_r(z)\right|\le\rho.
\]
Choose the $u_r$ to align the complex numbers $H_r(z)$. This proves
\eqref{sym:eq:polygon} on the edge $[1,\zeta]$. Since
$H_r(\zeta^kz)=\zeta^{kr}H_r(z)$, the same bound holds on every edge.
For each fixed $u$, the scalar polynomial $\sum_ru_rH_r(z)$ is bounded
by $\rho$ on the boundary. The maximum-modulus principle bounds it by
$\rho$ inside as well. Maximizing over $u$ at each interior point gives
\eqref{sym:eq:polygon}.
\end{proof}

\begin{lemma}[A coefficient-window lower bound]\label{sym:lem:polygon-window}
Let $R=\cos(\pi/q)$. For every interval $I$ of $q$ consecutive integers,
\begin{equation}\label{sym:eq:polygon-window}
 \rho_{2(q-1)}(f)\ge\sum_{w\in I\cap[0,m]}p_m(w)R^w.
\end{equation}
Equivalently, putting $\theta=(1+R)/2$ and $p=R/(1+R)$,
\begin{equation}\label{sym:eq:polygon-tilt}
 \rho_{2(q-1)}(f)\ge
 \theta^m\max_{a\in\mathbb Z}
 \Prb\{\Bin(m,p)\in\{a,\ldots,a+q-1\}\}.
\end{equation}
\end{lemma}
\begin{proof}
The disk $|z|\le R$ is contained in $\mathcal P_q$.
For each residue $r$ choose its unique representative $w_r$ in $I$.
When $0\le w_r\le m$, the coefficient integral gives
\[
 p_m(w_r)R^{w_r}
 =\left|\frac1{2\pi}\int_0^{2\pi}
     H_r(Re^{\mathrm i t})e^{-\mathrm i w_rt}\,dt\right|.
\]
This identity follows simply by expanding the polynomial and integrating
its distinct integer frequencies. Sum over the valid representatives,
apply the triangle inequality, and then use \eqref{sym:eq:polygon}.
This proves \eqref{sym:eq:polygon-window}. Finally,
\[
 2^{-m}\binom mwR^w
 =\left(\frac{1+R}{2}\right)^m
   \binom mw\left(\frac R{1+R}\right)^w
              \left(\frac1{1+R}\right)^{m-w},
\]
which proves \eqref{sym:eq:polygon-tilt}.
\end{proof}

\begin{proposition}[A bound at the residue scale]\label{sym:prop:polygon-scale}
For every dyadic $q\ge4$ and every $m\ge0$,
\begin{equation}\label{sym:eq:polygon-scale}
 \rho_{2(q-1)}(f)\ge e^{-8m/q^2}.
\end{equation}
\end{proposition}
\begin{proof}
The case $m=0$ is immediate. Put $v=m/q^2$. If $v\le1/4$,
Lemma~\ref{sym:lem:small} and $\ln(1-u)\ge-2u$ for $0\le u\le1/2$ give
\[
 \rho_{2(q-1)}(f)\ge1-2v\ge e^{-4v}\ge e^{-8v}.
\]
Suppose $v\ge1/4$ and apply \eqref{sym:eq:polygon-tilt}.
For $Y\sim\Bin(m,p)$, $\operatorname{Var}(Y)\le m/4$, so
$\Prb(|Y-\E Y|<\sqrt m)\ge3/4$. The integer points in this interval
number at most $2\sqrt m+1$. Cover them by consecutive intervals of
$q$ integers. Some such interval has probability at least
\[
 \frac{3/4}{1+(2\sqrt m+1)/q}
 \ge\frac{3/4}{2\sqrt v+5/4}
 \ge\frac1{6\sqrt v}
 \ge e^{-5v}.
\]
For the third inequality use $\sqrt v\ge1/2$. For the last, the function
$5v-\ln(6\sqrt v)$ is positive at $v=1/4$ and has derivative
$5-1/(2v)>0$ thereafter.
Also, $\pi^2<10$ and $\cos t\ge1-t^2/2$ imply
\[
 \theta=\frac{1+\cos(\pi/q)}2
 \ge1-\frac5{2q^2},
 \qquad
 -\ln\theta\le\frac{5/(2q^2)}{1-5/(2q^2)}
 \le\frac{80}{27q^2}<\frac3{q^2},
\]
because $q\ge4$. Thus $\theta^m\ge e^{-3v}$, proving
\eqref{sym:eq:polygon-scale}.
\end{proof}

\begin{proof}[Proof of Theorem~\ref{sym:thm:core}]
For $d\ge6$, choose the largest power of two $q$ satisfying
$2(q-1)\le d$. Then $q\ge4$ and $q>(d+2)/4>d/4$.
Proposition~\ref{sym:prop:polygon-scale} gives
\[
 \rho_d(f)\ge e^{-8m/q^2}\ge e^{-128m/d^2}.
\]
For $1\le d\le5$, Fourier orthogonality for the sign function
$(-1)^f$ gives $\sum_{a\in\F_2^m}|\E(-1)^{f(x)+a\cdot x}|^2=1$.
At least one of these $2^m$ linear tests has correlation $2^{-m/2}$
or larger. Since $(\ln2)/2<128/d^2$ in this range, the same conclusion
follows. This argument also includes $m=0$.
\end{proof}

\subsection{Arbitrary input distributions}\label{sym:sec:arbitrary}
\begin{theorem}[Symmetric cores under arbitrary input distributions]
\label{sym:thm:arbitrary}
There is an absolute constant $C$ such that for every symmetric Boolean
function $f$ on $m$ bits, every input distribution $\mathcal D$, and every $d\ge1$,
\[
 \rho_{d,\mathcal D}(f):=\max_{\deg P\le d}
 \left|\E_{x\sim\mathcal D}(-1)^{f(x)+P(x)}\right|
 \ge e^{-Cm/d^2}.
\]
For $F=\bigoplus_i f_i$, where each $f_i$ is symmetric on its own block
of size $m_i$, the blocks are disjoint, and $n=\sum_i m_i$ is their total
size, the same bound $e^{-Cn/d^2}$ holds under every joint distribution
of the blocks.
\end{theorem}

\begin{proof}
We first prove the single-core statement. The case $m=0$ is immediate.
Write $W=|x|$ and $f(x)=h(W)$. Fix a dyadic $q\ge4$ and an integer
$s\ge1$. Sample $s$ coordinate indices independently and uniformly with
replacement, and let $J$ count the ones on this list. For each fixed input,
$J$ has the binomial distribution with parameters $s,W/m$, so $mJ/s$ has mean $W$
and variance at most $m^2/(4s)$. By Chebyshev and averaging, there is a
fixed list for which $|W-mJ/s|\le m/\sqrt{s}$ with $\mathcal D$-probability
at least $3/4$. For each $j$ cover the weights within $m/\sqrt{s}$ of
$mj/s$ by $O(1+m/(q\sqrt{s}))$ intervals of $q$ consecutive integers.
Choose an interval $I_j$ maximizing the joint mass with $J=j$ among
this cover. Summing over $j$ gives, for an absolute $c>0$,
\[
 \sum_j\Prb_{\mathcal D}[J=j,\ W\in I_j]
 \ge \frac{c}{1+m/(q\sqrt{s})}.
\]

Let $B$ be the maximum correlation under $\mathcal D$ over partitions
$A,A^c$ and all Boolean tables of $(J,|x_A|\bmod q,|x_{A^c}|\bmod q)$.
We claim that, for $R=\cos(\pi/q)$,
\begin{equation}\label{sym:eq:sample-window}
 B\ge\sum_j\sum_{w\in I_j}\Prb_{\mathcal D}[J=j,W=w]R^w
 \ge \frac{c R^m}{1+m/(q\sqrt{s})}.
\end{equation}
To prove this with one common partition for all sample counts, set
\[
 H_{j,r}(z)=\sum_{w\equiv r\ (q)}(-1)^{h(w)}
                  \Prb_{\mathcal D}[J=j,W=w]z^w .
\]
For fixed $A$, let $c_{j,a,b}(A)$ be the expectation of $(-1)^{f(x)}$
times the indicator of the cell with sample count $j$ and residues $a,b$.
Choosing each table sign separately gives $\sum_{j,a,b}|c_{j,a,b}(A)|\le B$.
Now include each coordinate in $A$ independently with probability $\alpha$.
For $\zeta=e^{2\pi i/q}$ and $z=1-\alpha+\alpha\zeta$,
$\E_A\zeta^{|x_A|}=z^{|x|}$ at every fixed input. Hence
\[
 H_{j,r}(z)=\E_A\sum_{a+b\equiv r\ (q)}\zeta^a c_{j,a,b}(A),
 \qquad \sum_{j,r}|H_{j,r}(z)|\le B.
\]
Rotation by $\zeta$ preserves this sum because
$H_{j,r}(\zeta z)=\zeta^r H_{j,r}(z)$. Applying the maximum-modulus
principle to every linear combination with unit-modulus coefficients
extends the bound to the inscribed circle of radius $R$. For each
$(j,r)$, extract the coefficient at the unique integer $w\in I_j$
of residue $r$, taking it as zero outside $[0,m]$. Cauchy's formula and
the triangle inequality bound the sum of these absolute coefficients
weighted by $R^w$ by the circle average of $\sum_{j,r}|H_{j,r}|$.
This proves~\eqref{sym:eq:sample-window}.

Take a table attaining $B$, complementing it if needed to make its signed
correlation positive. For fixed $a,b$ its column is a symmetric Boolean
function of the $s$ sampled bits. By Alman and Williams~\cite[Theorem~1.2]{AW},
it has a probabilistic polynomial over $\F_2$ of degree
$O(\sqrt{s\log(1/\epsilon)})$ with error at most $\epsilon$ at every input.
Multiply each column polynomial by the indicator of its residue pair and
sum over pairs. Lemma~\ref{sym:sym:lem:polygon-tables} bounds the degree
of each indicator by $2(q-1)$. On any input exactly one indicator equals
one, so the error remains at most $\epsilon$. Substitution of the sampled
coordinates, including repetitions, preserves the degree bound. Averaging
the signed correlation over the polynomial randomness yields a fixed
test of correlation at least $B-2\epsilon$.

For $d\ge16$, let $q$ be the largest power of two at most $d/4$, so
$d/8<q\le d/4$. Put $v=m/d^2$, $u=\max\{v,U\}$ for an absolute
constant $U\ge2$ chosen below, and $s=\max\{1,\lfloor d^2/u^2\rfloor\}$.
Then $\sqrt{s}\ge d/(\sqrt2 u)$ and $m/(q\sqrt{s})=O(u^2)$.
Since $-\log R=O(1/q^2)$ for $q\ge4$, \eqref{sym:eq:sample-window}
gives $B\ge e^{-C_0u}$ for an absolute $C_0$ independent of $U$.
Take $\epsilon=e^{-C_0u}/4$. When $s>1$, the column degree is at most
$O(d/\sqrt u)\le d/2$ on choosing $U$ sufficiently large. When $s=1$
each column is represented exactly in degree one. The residue indicators
cost at most $d/2$, giving correlation at least $e^{-C_0u}/2$ in degree
at most $d$.

For every fixed $v_0>0$ this gives $e^{-O(v)}$ for $v\ge v_0$.
To handle $0<v<v_0$, let $K_{\mathrm{AW}}>0$ be an absolute constant
such that the degree bound in the Alman--Williams theorem is at most
$K_{\mathrm{AW}}\sqrt{m\ln(1/\epsilon)}$ for $0<\epsilon\le1/3$.
First fix $c_0>0$ sufficiently small that
$K_{\mathrm{AW}}\sqrt{c_0}\le1$. Then choose an absolute $v_0>0$,
depending only on $c_0$, so that for every $0<v<v_0$,
\[
 e^{-c_0/v}\le\frac13,
 \qquad 2e^{-c_0/v}\le1-e^{-v}.
\]
Such a choice exists because $e^{-c_0/v}=o(v)$ as $v\downarrow0$.
For any $m\ge1$ and $d\ge16$ with $0<m/d^2<v_0$, apply the theorem
directly to $f$ with $\epsilon=e^{-c_0/v}$. Its degree is at most
\[
 K_{\mathrm{AW}}\sqrt{m\ln(1/\epsilon)}
 =K_{\mathrm{AW}}\sqrt{c_0}\,d\le d,
\]
and averaging over the polynomial randomness gives correlation at least
$1-2e^{-c_0/v}\ge e^{-v}$. These choices of $c_0$ and $v_0$ are
independent of $m,d,f$, and $\mathcal D$; after fixing them, enlarge the
absolute constant in the $v\ge v_0$ bound if necessary.
For $1\le d<16$, use the linear phases instead. Their squared correlations
sum to $2^m\sum_x\mathcal D(x)^2\ge1$ by character orthogonality, so one
has correlation at least $2^{-m/2}\ge e^{-O(m/d^2)}$.

Finally, by finite minimax, the single-core bound for all input distributions
gives a distribution on degree-at-most-$d$ polynomials $P_i$ with
$\E_{P_i}(-1)^{f_i(x_i)+P_i(x_i)}\ge e^{-Cm_i/d^2}$ at every input
$x_i$. Indeed, constants allow complementing any test to make its signed
correlation positive, so the minimum over input distributions of the maximum
signed payoff has this lower bound. Draw the $P_i$ independently.
For each fixed tuple of block inputs the expected signed payoff of
$\sum_i P_i$ is the product of the individual payoffs, at least
$e^{-C\sum_i m_i/d^2}$. Averaging under the specified joint distribution and fixing
the polynomials proves the XOR assertion.
\end{proof}

\subsection{Consequences, constructive witnesses, and block sizes}
\begin{proof}[Proof of Theorem~\ref{sym:thm:xor}]
For each block select an attaining polynomial $P_i$ of degree at
most $d$, with a constant bit adjusted so that the signed correlation
is nonnegative. Their sum $P=\sum_iP_i$ has degree at most $d$,
not $td$. Independence of the blocks gives
\[
 \rho_d(F)\ge\prod_i\rho_d(f_i)
 \ge\prod_i e^{-128m_i/d^2}=e^{-128n/d^2}.
\]
Invertible affine substitutions preserve the uniform measure and
permute the class of degree-at-most-$d$ polynomials. The chosen
blockwise witness is among all allowed tests, regardless of whether
other tests involve cross-block monomials.
\end{proof}

\begin{corollary}[Polynomial-time search for a witness]
\label{sym:cor:algorithm}
Given a symmetric core's weight table $h(0),\ldots,h(m)$ and $d\ge1$,
a deterministic algorithm polynomial in $m$ produces a compactly
represented degree-at-most-$d$ polynomial witnessing
$\rho_d(f)\ge e^{-128m/d^2}$. The result applies for arbitrary $m/d^2$.
\end{corollary}
\begin{proof}
If $d\ge m$, output $f$ itself in the elementary-symmetric basis.
For $1\le d\le5$, calculate the correlations with all $m+1$
parities of weight $k=0,\ldots,m$; by symmetry, these exhaust the
distinct magnitudes of linear Fourier coefficients, and the Fourier
floor used in the proof of Theorem~\ref{sym:thm:core} applies.

Otherwise choose the largest dyadic $q$ with $2(q-1)\le d$.
All partitions into sets of the same cardinality $k$ have identical
optimized signed residue masses by symmetry. For each
$k\in\{0,\ldots,m\}$, compute the integer table
\[
 B_{a,b}^{(k)}=
 \sum_{\substack{0\le u\le k,\ 0\le v\le m-k\\
 u\equiv a\pmod q,\ v\equiv b\pmod q}}
 (-1)^{h(u+v)}\binom{k}{u}\binom{m-k}{v}.
\]
Choose the sign of each residue pair to match
$\operatorname{sgn}B_{a,b}^{(k)}$ (arbitrarily at zero), and take the
best $k$, maximizing $2^{-m}\sum_{a,b}|B_{a,b}^{(k)}|$.
The two-part residue-table lemma shows that this sign table has
degree at most $2(q-1)$. The polygon proof and the small-block
interpolation proof guarantee that one of these choices attains the
claimed floor: a one-part residue witness is also a two-part residue
table. Every entry is a sum of polynomially many $O(m)$-bit integers,
and the residue table admits a compact product elementary-symmetric
basis expansion by Boolean subset inversion. Expanding all ordinary
monomials is unnecessary.
\end{proof}

\begin{corollary}[Robustness under truth-table perturbations]
\label{sym:cor:robust}
Suppose $g$ on $m$ variables is affine-equivalent to a symmetric
function, and $\eta=\Prb[f(X)\ne g(X)]$ under uniform $X$. Then,
for arbitrary $m,d\ge1$,
\[
 \rho_d(f)\ge e^{-128m/d^2}-2\eta.
\]
In particular, $\eta\le \tfrac14e^{-128m/d^2}$ implies
$\rho_d(f)\ge\tfrac12e^{-128m/d^2}$.
\end{corollary}
\begin{proof}
For every polynomial $P$, the corresponding signed correlations
for $f$ and $g$ differ by at most $2\eta$. Take an attaining test
for $g$ and apply Theorem~\ref{sym:thm:core} and affine invariance.
\end{proof}

\paragraph{Blocks of size $d^3$.}
With $m_i=d^3$ the unrestricted XOR bound reads
$\rho_d(F)\ge e^{-128td}=e^{-128n/d^2}$.
This does \emph{not} give a constant correlation floor for each core:
for the dyadic elementary core $\sigma_{D,d^3}$ with the least dyadic
$D>d$ and $d\ge4$, the binary upper-bound theorem in
Section~\ref{sec:elementary} gives
\[
 \rho_d(\sigma_{D,d^3})\le e^{-d^3/(2D^2)}\le e^{-d/8}.
\]
Thus the exponential scale survives arbitrary block sizes, but a
constant single-core floor is only guaranteed when $m/d^2$ is bounded.

\begin{corollary}[Small symmetric blocks]
\label{sym:cor:smallblocks}
Let $Q$ be the largest power of two at most $d+1$. Every symmetric
Boolean function $f$ on $m>0$ bits satisfies
\[
 \rho_d(f)\ge
 1-4\exp\!\left(-\frac{Q^2}{2m}\right)
 \ge 1-4\exp\!\left(-\frac{d^2}{8m}\right).
\]
In particular, if $m\le Kd$ for a fixed $K>0$, then
$\rho_d(f)\ge1-4e^{-d/(8K)}$. For disjoint such cores and
$d\ge8K\ln8$,
\[
 \rho_d\!\left(\bigoplus_i f_i\right)
 \ge\exp\!\left(-\frac{8n}{d}e^{-d/(8K)}\right).
\]
If every $m_i\le d$, the XOR has degree at most $d$ and its
correlation equals one.
\end{corollary}
\begin{proof}
Choose $Q$ consecutive weights centered at $m/2$ and interpolate
$f$ there by a degree-at-most-$(Q-1)$ residue polynomial, as in
Lemma~\ref{sym:lem:small}. For $W\sim\operatorname{Bin}(m,1/2)$,
\[
 \E e^{t(W-m/2)}=\cosh(t/2)^m\le e^{mt^2/8}.
\]
The exponential Markov inequality on each side yields
$\Prb(|W-m/2|\ge a)\le2e^{-2a^2/m}$; put $a=Q/2$.
Twice the error probability bounds the loss of correlation.
For $m_i\le d$ the whole function $f_i$ has degree at most $d$;
there is no loss from those blocks. For the remaining blocks,
$d<m_i\le Kd$, the error parameter
$\delta_i=4e^{-d^2/(8m_i)}$ is at most $1/2$ under the stated
hypothesis. Multiply the blockwise witnessing correlations, use
$\ln(1-\delta_i)\ge-2\delta_i$, and bound the number of
remaining blocks by $n/d$.
\end{proof}

\subsection{Selector bits with symmetric slices}
This extension does not impose an algebraic-degree bound on the core. A selector is an ordinary input bit; the polynomial test is allowed to depend on all selectors.

\begin{theorem}[Symmetric slices selected by a fraction of the degree budget]
\label{sym:thm:selectors}
Fix an integer $d\ge1$ and $0\le\alpha<1$. Let
$f:\mathbb F_2^u\times\mathbb F_2^m\to\mathbb F_2$,
where $u\le\alpha d$ and $m$ is arbitrary. Suppose that
$x\mapsto f(z,x)$ is symmetric for every $z\in\mathbb F_2^u$.
Then, writing $e=d-u\ge1$,
\[
 \rho_d(f)\ge\exp\!\left(-128\frac{m}{e^2}\right)
 \ge\exp\!\left(-\frac{128}{(1-\alpha)^2}\frac{m}{d^2}\right).
\]
In particular, when $m\le Bd^2$, this gives the constant floor
$e^{-128B/(1-\alpha)^2}$. There is no restriction on the degree of
$f$ or on the dependence of its slices on $z$.
\end{theorem}

\begin{lemma}[Combining all slice witnesses]\label{sym:lem:selectors}
For any Boolean function $f(z,x)$ with $u$ selector bits and any integer $e\ge0$,
\[
 \rho_{e+u}(f)\ge 2^{-u}\sum_{z\in\mathbb F_2^u}\rho_e(f_z),
 \qquad f_z(x)=f(z,x).
\]
\end{lemma}
\begin{proof}
For every $z$, choose a degree-at-most-$e$ polynomial $Q_z(x)$ attaining $\rho_e(f_z)$. If its signed correlation is negative, add the constant one, so that
\[
 \E_x(-1)^{f_z(x)+Q_z(x)}=\rho_e(f_z)\ge0.
\]
The polynomial
\[
 I_z(y)=\prod_{j=1}^u(1+y_j+z_j)
\]
is the indicator of $y=z$ on $\mathbb F_2^u$. Put
\[
 P(y,x)=\sum_{z\in\mathbb F_2^u}I_z(y)Q_z(x).
\]
Its degree is at most $u+e$. On input $y=z$, exactly one indicator is one, so $P(z,x)=Q_z(x)$. Averaging first over $x$ and then over $z$ gives the asserted average of nonnegative correlations. In particular, there is no loss of a factor $2^{-u}$ when all slices have the same lower bound. The representation may have $2^u$ terms; the definition of correlation restricts degree, not description length.
\end{proof}

\begin{proof}[Proof of Theorem~\ref{sym:thm:selectors}]
Set $e=d-u\ge(1-\alpha)d>0$. Apply
Theorem~\ref{sym:thm:core} to each symmetric slice, obtaining the
same bound $e^{-128m/e^2}$ with no upper restriction on $m$.
Lemma~\ref{sym:lem:selectors} interpolates all slice witnesses
within the degree budget $e+u=d$ and averages their nonnegative
correlations. The displayed inequalities follow. When $m=0$, the
full function depends only on its $u$ selector bits and has
correlation one.
\end{proof}

The same assertion holds after invertible affine coordinate changes.
For disjoint XORs of such cores, multiplying witnesses gives
$\rho_d(F)\ge\exp(-128\sum_i m_i/((1-\alpha)^2d^2))$.
If $n$ includes selector bits this implies the weaker bound with
$\sum_i m_i$ replaced by $n$.

\section{Interpolation transfer, MOD XORs, and modular phases}
\label{sec:interpolation-transfer}

This section uses uniform Boolean inputs. We first prove an
interpolation-to-XOR transfer theorem over arbitrary coefficient fields.
We then apply it to MOD blocks in coprime characteristic. Two corollaries
extend these bounds to arbitrary Boolean maps of finite-field polynomial
outputs and to complex polynomial phases, corresponding to items~(2)
and~(3) of \cite[Corollary~3.4]{mainrev}. We then prove a different
statement for the complex phase of the total Hamming weight modulo
$p$: it has $\exp[-\Omega_p(n/d^2)]$ correlation with Boolean-valued
degree-$d$ tests over any coprime finite field. The new ingredients
are a maximizing evaluation basis, a matching of valid basis exchanges,
and transfer through a complex remainder. The last subsection gives
Boolean-map, additive-character, and centered-indicator corollaries.

\subsection{Interpolation and balanced extension over arbitrary fields}
\label{bd:subsec:balanced-transfer}

We now allow the coefficient field $K$ to be arbitrary, including fields
of characteristic two or zero. For a Boolean function $H$ on $n$ bits,
write
\begin{equation}\label{bd:eq:arbitrary-field-model}
 \rho^{\mathrm B}_{K,d}(H)
 =\max_{\substack{P\in K[x_1,\ldots,x_n],\ \deg P\le d\\
                   P(\{0,1\}^n)\subseteq\{0,1\}}}
       \left|\E_x(-1)^{H(x)+P(x)}\right|.
\end{equation}
The expectation is uniform, the signs are real, and degree is total
multilinear degree over $K$. 
We transfer the versatile-function XOR bound of~\cite{mainrev} to
possibly unbalanced functions by interpolating their $1$-fibers.

Let $m=2r+1$, let $\Omega=\{0,1\}^m$, and let $V_r\subseteq K^\Omega$
be the space of polynomial functions of degree at most $r$.
Thus $\dim_K V_r=2^{m-1}$. A Boolean function $h$ is
\emph{versatile over $K$} if restriction from $V_r$ to each of
$h^{-1}(0)$ and $h^{-1}(1)$ is an isomorphism; equivalently, every
function on $\Omega$ is uniquely $u+hv$ with $u,v\in V_r$
\cite[Lemma~3.1]{mainrev}. In particular, $h$ is balanced.

\begin{theorem}[Interpolation-to-XOR transfer over arbitrary fields]
\label{bd:thm:balanced-transfer}
Let $K$ be any field, let $m=2r+1\ge1$, and let
$f:\{0,1\}^m\to\{0,1\}$. Put $A=f^{-1}(1)$ and
$a=|A|/2^m$. Suppose that
\begin{equation}\label{bd:eq:fiber-interpolation}
 V_r\longrightarrow K^A,\qquad u\longmapsto u|_A,
 \quad\text{is surjective}.
\end{equation}
Then $a\le1/2$, and for every integer $d\ge0$ and $t\ge1$,
\begin{equation}\label{bd:eq:balanced-transfer}
 \rho^{\mathrm B}_{K,d}(f^{\oplus t})
 \le\left(\min\left\{1,\,1-2a+\frac{4d}{\sqrt m}\right\}\right)^t.
\end{equation}
\end{theorem}

\begin{proof}
We first construct a balanced versatile function $h$ satisfying
$h\ge f$ pointwise. Surjectivity in \eqref{bd:eq:fiber-interpolation}
means that the evaluation functionals indexed by $A$ are independent
in $V_r^*$. All point evaluations span $V_r^*$, so extend this
independent set to an evaluation basis indexed by $E\subseteq\Omega$:
\[
 A\subseteq E,\qquad |E|=2^{m-1},\qquad
 V_r\xrightarrow{\ \sim\ }K^E.
\]
This also proves $a\le1/2$.

Restriction to $E^c$ is an isomorphism as well. To prove this, use
the nondegenerate bilinear pairing on $K^\Omega$
\begin{equation}\label{bd:eq:weighted-self-duality}
 \langle u,v\rangle
 =\sum_{x\in\Omega}(-1)^{|x|}u(x)v(x),
\end{equation}
where the signs in this pairing are interpreted in $K$.
Every multilinear monomial of degree less than $m$ omits a coordinate;
summing over that coordinate makes its signed sum zero.
For $u,v\in V_r$, multilinear reduction gives
$\deg(uv)\le2r=m-1$, so $\langle u,v\rangle=0$.
This argument is valid in characteristic two, where $1+1=0$.
In particular $V_r=V_r^\perp$, by the dimension count.

Suppose $u\in V_r$ vanishes on $E^c$. Orthogonality gives
\[
 0=\sum_{x\in E}(-1)^{|x|}u(x)v(x)\qquad(v\in V_r).
\]
Since $v|_E$ can be prescribed arbitrarily, $u|_E=0$.
Thus $V_r\to K^{E^c}$ is injective and hence is an isomorphism.
It follows that $h=\ind_E$ is balanced and versatile, and $h\ge f$.

We next transfer an XOR bound for $h$ to $f$. In real-valued functions,
\begin{equation}\label{bd:eq:nonnegative-remainder}
 (-1)^f=(-1)^h+b,\qquad
 b=2\ind_{E\setminus A}\ge0,\qquad
 \E b=1-2a=:\beta.
\end{equation}
For $s\ge1$, put $\tau_s=\rho^{\mathrm B}_{K,d}(h^{\oplus s})$
and put $\tau_0=1$. Given any admissible test $P$ on $t$ blocks,
expand the product in
\[
 \E\left[(-1)^P\prod_{i=1}^t
             \bigl((-1)^{h(x^{(i)})}+b(x^{(i)})\bigr)\right].
\]
In the term indexed by $S\subseteq[t]$, the $h$-factors occur
precisely on $S$. Condition on the inputs outside $S$. The restricted
test is still Boolean-valued and has degree at most $d$, so its
conditional correlation with the remaining XOR is at most $\tau_{|S|}$.
Nonnegativity of $b$ and independence of the blocks imply that the
absolute value of this term is at most
\[
 \tau_{|S|}\E\prod_{j\notin S}b(x^{(j)})
 =\tau_{|S|}\beta^{t-|S|}.
\]
Consequently the general transfer inequality is
\begin{equation}\label{bd:eq:general-xor-transfer}
 \rho^{\mathrm B}_{K,d}(f^{\oplus t})
 \le\sum_{s=0}^t\binom ts\beta^{t-s}\tau_s.
\end{equation}
There is no polynomial-degree requirement on $b$, because its entire
blocks were conditioned on before the correlation bound was applied.

The arbitrary-field versatile-function theorem
\cite[Corollary~3.4(1)]{mainrev} gives
$\tau_s\le(4d/\sqrt m)^s$ for every $s\ge1$.
Substitution in \eqref{bd:eq:general-xor-transfer} and the binomial
theorem give $(\beta+4d/\sqrt m)^t$. Combining with the trivial bound
one proves \eqref{bd:eq:balanced-transfer}. For $d=0$, the term $s=0$
is interpreted separately as $\beta^t$.
\end{proof}

\begin{corollary}[Boolean maps and polynomial phases after interpolation]
\label{bd:cor:maps-phases-transfer}
Assume the hypotheses of Theorem~\ref{bd:thm:balanced-transfer}
with $K=\F_q$, where $q$ is a prime power. Put $n=tm$,
$H=f^{\oplus t}$, and
\begin{equation}\label{bd:eq:maps-phases-base}
 \eta_{q,d}=
 \min\left\{1,\,1-2a+\frac{4(q-1)d}{\sqrt m}\right\}.
\end{equation}
For every polynomial $P:\{0,1\}^n\to\F_q$ of total degree at most
$d$, the following hold.
\begin{enumerate}[label=(\arabic*)]
\item For every function $g:\F_q\to\{0,1\}$,
\begin{equation}\label{bd:eq:maps-transfer}
 \left|\E_x(-1)^{H(x)+g(P(x))}\right|\le\eta_{q,d}^{\,t}.
\end{equation}
\item If $q$ is prime and $\omega_q=e^{2\pi i/q}$, then
\begin{equation}\label{bd:eq:phases-transfer}
 \left|\E_x(-1)^{H(x)}\omega_q^{P(x)}\right|
 \le\min\left\{1,\,\frac q2\eta_{q,d}^{\,t}\right\}.
\end{equation}
Here $P(x)$ in the complex exponent is any integer representative
of its residue in $\F_q$.
\end{enumerate}
There is no Boolean-valuedness assumption on $P$.
\end{corollary}

\begin{proof}
For the first assertion, Lagrange interpolation represents $g$ on
$\F_q$ by a univariate polynomial $\widetilde g$ of degree at most
$q-1$. Thus $\widetilde g(P(x))$ is Boolean-valued on the input cube
and has degree at most $(q-1)d$. Multilinear reduction cannot increase
this degree. Apply Theorem~\ref{bd:thm:balanced-transfer} with this
degree budget. This is the same interpolation step used for
\cite[Corollary~3.4(2)]{mainrev}.

For the second assertion, write $S(x)=(-1)^{H(x)}$ and
$\mu=\E S=(1-2a)^t$. For each $z\in\F_q$, let
\[
 g_z(u)=\ind[u=z],\qquad
 C_z=\E_x S(x)(-1)^{g_z(P(x))}.
\]
The first assertion gives $|C_z|\le\eta_{q,d}^{\,t}$. Since
$(-1)^{g_z(P)}=1-2\ind[P=z]$, we have
\[
 \E S\ind[P=z]=\frac{\mu-C_z}{2}.
\]
Although $H$ need not be balanced, $\sum_{z\in\F_q}\omega_q^z=0$,
so its bias cancels in the phase sum:
\begin{equation}\label{bd:eq:phase-bias-cancellation}
 \E S\omega_q^P
 =\frac12\sum_{z\in\F_q}\omega_q^z(\mu-C_z)
 =-\frac12\sum_{z\in\F_q}\omega_q^z C_z.
\end{equation}
The triangle inequality gives $(q/2)\eta_{q,d}^{\,t}$, and the
trivial bound is one. This supplies the analogue of
\cite[Corollary~3.4(3)]{mainrev} without assuming balance of the target.
\end{proof}

\subsection{XOR of MOD blocks over coprime finite fields}
\label{bd:subsec:mod-coprime}

In this subsection $p$ denotes the modulus of the Boolean function,
and need not be the characteristic of the coefficient field. In fact,
the argument works for every integer $p\ge3$, not only odd primes.
Set
\[
 f_{p,m}(x)=\operatorname{MOD}_{p,m}(x)
           :=\ind[\,|x|\equiv0\pmod p\,],\qquad
 a_{p,m}=\Pr[f_{p,m}=1].
\]
We first state the application and then prove its interpolation input
and parameter estimates.

\begin{theorem}[Characteristic-independent XOR bound for MOD]
\label{bd:thm:mod-coprime}
Let $p\ge3$ be an integer, let $q$ be a prime power with
$\gcd(p,q)=1$, and let $m\ge1$ be odd. For every integer $d\ge0$
and $t\ge1$, writing $a=a_{p,m}$, one has
\begin{equation}\label{bd:eq:mod-exact-base}
 (1-2a)^t
 \le \rho^{\mathrm B}_{\F_q,d}(f_{p,m}^{\oplus t})
 \le\left(\min\left\{1,\,1-2a+\frac{4d}{\sqrt m}\right\}\right)^t.
\end{equation}
There exist absolute constants $C,c_1,c_2>0$ such that, for
$d\ge1$ and odd $m\ge Cp^2d^2$,
\begin{equation}\label{bd:eq:mod-sharp-scale}
 \exp(-c_2t/p)
 \le\rho^{\mathrm B}_{\F_q,d}(f_{p,m}^{\oplus t})
 \le\exp(-c_1t/p).
\end{equation}
All constants are independent of $p,q,d,m,t$. In particular, choosing
an odd $m=\Theta(p^2d^2)$ with a sufficiently large absolute constant
and putting $n=tm$ gives
\begin{equation}\label{bd:eq:mod-N-scale}
 \rho^{\mathrm B}_{\F_q,d}(f_{p,m}^{\oplus t})
 =\exp[-\Theta(t/p)]
 =\exp[-\Theta(n/(p^3d^2))].
\end{equation}
These bounds include arbitrary Boolean-valued degree-$d$ polynomial
tests over $\F_q$, with arbitrary cross-block terms.
\end{theorem}

\begin{lemma}[Interpolation on a MOD fiber]\label{bd:lem:mod-interpolation}
Let $m=2r+1$, and let $K$ be a field whose characteristic does not
divide an integer $p\ge2$. Then restriction of degree-at-most-$r$
polynomial functions to
$A=\{x\in\{0,1\}^m:|x|\equiv0\pmod p\}$ is surjective.
The same statement holds in characteristic zero.
\end{lemma}

\begin{proof}
Extend $K$ to a field $K'$ containing a primitive $p$-th root of
unity $\omega$. Such a root exists because the characteristic does
not divide $p$. Let $B=(K')^{\{0,1\}^m}$ and let $V_r'$ be its
degree-at-most-$r$ subspace. Define
\[
 y_i=\omega^{x_i}=1+(\omega-1)x_i,
 \qquad T=\prod_{i=1}^m y_i=\omega^{|x|}.
\]
Since $\omega\ne1$, the products $y_S=\prod_{i\in S}y_i$ form a
basis of $B$, and $\{y_S:|S|\le r\}$ is a basis of $V_r'$.
For each $S\subseteq[m]$ with $|S|\le r$, the identity
$y_i x_i=\omega x_i$ on the Boolean cube gives
\begin{equation}\label{bd:eq:mod-high-expansion}
 T x_S=\left(\frac{\omega}{\omega-1}\right)^{|S|}
       \prod_{i\in S}(y_i-1)\prod_{i\notin S}y_i.
\end{equation}
Every basis monomial in this expansion has at least
$m-|S|\ge r+1$ distinct $y$-variables. Hence $TV_r'$ lies in the
span of the $y_U$ with $|U|\ge r+1$. Multiplication by $T$ is
invertible, since $T(x)\ne0$ everywhere, and both spaces have
dimension $2^{m-1}$. Therefore
\begin{equation}\label{bd:eq:mod-direct-sum}
 B=V_r'\oplus TV_r'.
\end{equation}
Any prescribed function on $A$ extends to a function on the full cube,
which by \eqref{bd:eq:mod-direct-sum} is $u+Tv$ for $u,v\in V_r'$.
On $A$ one has $T=1$, so its restriction equals $(u+v)|_A$.
This proves surjectivity over $K'$. The evaluation matrix of the
original restriction map has entries in $K$, and its rank is unchanged
by field extension. Surjectivity therefore holds over $K$ as well.
\end{proof}

\begin{proof}[Proof of Theorem~\ref{bd:thm:mod-coprime}]
Apply Lemma~\ref{bd:lem:mod-interpolation} with $K=\F_q$.
Theorem~\ref{bd:thm:balanced-transfer} gives the upper bound in
\eqref{bd:eq:mod-exact-base} and also gives $a\le1/2$.
The constant test $P=0$ has correlation $(1-2a)^t$, proving its lower
bound.

For completeness, the density estimate is uniform in $p$.
Using the complex root $\zeta=e^{2\pi i/p}$, which is independent
of the coefficient field, the roots-of-unity filter gives
\[
 a=\frac1p\sum_{j=0}^{p-1}
              \left(\frac{1+\zeta^j}{2}\right)^m.
\]
For $s=\min(j,p-j)$, the modulus of the $j$-th factor is
$\cos(\pi s/p)$. The inequality
$\cos u\le e^{-u^2/2}$ for $0\le u\le\pi/2$ therefore implies
\begin{equation}\label{bd:eq:mod-density}
 \left|a-\frac1p\right|
 \le\frac2p\sum_{s=1}^{\lfloor p/2\rfloor}
           \exp\left(-\frac{\pi^2ms^2}{2p^2}\right)
 \le\frac1{4p}\qquad(m\ge C_0p^2),
\end{equation}
for an absolute constant $C_0$. To justify the last bound, extend the
sum to all $s\ge1$ and use $s^2\ge s$; the resulting geometric
series is at most $1/8$ when $C_0$ is sufficiently large.
In particular, $3/(4p)\le a\le5/(4p)$ in this range.

Choose the absolute $C$ so that $m\ge Cp^2d^2$ implies both
$m\ge C_0p^2$ and $4d/\sqrt m\le1/(2p)\le a$.
Then \eqref{bd:eq:mod-exact-base} gives
\[
 \rho^{\mathrm B}_{\F_q,d}(f_{p,m}^{\oplus t})
 \le(1-a)^t\le\exp\left(-\frac{3t}{4p}\right).
\]
For the lower bound, $2a\le5/(2p)\le5/6$ since $p\ge3$.
Thus $-\ln(1-2a)\le 2a/(1-2a)\le15/p$, and the constant test
gives $(1-2a)^t\ge\exp(-15t/p)$.
This proves \eqref{bd:eq:mod-sharp-scale}; substituting
$n=tm$ and $m=\Theta(p^2d^2)$ gives \eqref{bd:eq:mod-N-scale}.
\end{proof}

\begin{corollary}[MOD XOR against Boolean maps and polynomial phases]
\label{bd:cor:mod-maps-phases}
Let $p\ge3$ be an integer, let $q$ be a prime power with
$\gcd(p,q)=1$, let $m\ge1$ be odd, and let $d\ge0$, $t\ge1$
be integers. Put $n=tm$, $H=f_{p,m}^{\oplus t}$,
$a=a_{p,m}$, and
\[
 \eta=\min\left\{1,\,1-2a+\frac{4(q-1)d}{\sqrt m}\right\}.
\]
For every polynomial $P:\{0,1\}^n\to\F_q$ of degree at most $d$:
\begin{enumerate}[label=(\arabic*)]
\item Every function $g:\F_q\to\{0,1\}$ satisfies
\begin{equation}\label{bd:eq:mod-maps}
 \left|\E_x(-1)^{H(x)+g(P(x))}\right|\le\eta^t.
\end{equation}
\item If $q$ is prime and $\omega_q=e^{2\pi i/q}$, then
\begin{equation}\label{bd:eq:mod-phases}
 \left|\E_x(-1)^{H(x)}\omega_q^{P(x)}\right|
 \le\min\left\{1,\,\frac q2\eta^t\right\}.
\end{equation}
\end{enumerate}
There is an absolute $C>0$ such that, for $d\ge1$ and odd
$m\ge Cp^2(q-1)^2d^2$, the two upper bounds can respectively be
replaced by
\begin{equation}\label{bd:eq:mod-maps-phases-scale}
 \exp\left(-\frac{3t}{4p}\right),
 \qquad
 \min\left\{1,\,\frac q2\exp\left(-\frac{3t}{4p}\right)\right\}.
\end{equation}
The second bound concerns prime $q$. In particular, choosing an odd
$m=\Theta(p^2(q-1)^2d^2)$ with a sufficiently large absolute
constant gives an exponent of order
$n/(p^3(q-1)^2d^2)$. For the phase bound the prefactor can be absorbed
when $t\ge(8p/3)\ln q$, yielding $\exp(-3t/(8p))$.
All bounds allow arbitrary cross-block terms in $P$.
\end{corollary}

\begin{proof}
Lemma~\ref{bd:lem:mod-interpolation} verifies the interpolation
hypothesis over $\F_q$. Apply
Corollary~\ref{bd:cor:maps-phases-transfer} to obtain
\eqref{bd:eq:mod-maps} and~\eqref{bd:eq:mod-phases}.
For the scale assertion, use the density estimate
\eqref{bd:eq:mod-density}. Choose $C$ so that the hypothesis implies
both $m\ge C_0p^2$ and
\[
 \frac{4(q-1)d}{\sqrt m}\le\frac1{2p}\le a.
\]
Then $\eta\le1-a\le\exp(-3/(4p))$. This proves
\eqref{bd:eq:mod-maps-phases-scale}. Substitution of $n=tm$ gives
the stated exponent. Finally, if $t\ge(8p/3)\ln q$, then
$q/2\le\exp(3t/(8p))$, proving the last phase bound.
\end{proof}

The target function is the explicit XOR of MOD blocks. The balanced
versatile extension is only a witness in the proof and need not be
constructed to evaluate the target. The argument combines the
root-of-unity interpolation lemma, extension of an independent set of
evaluations to a basis, and the versatile-function XOR theorem
of~\cite{mainrev}. The Boolean-valued-test bound
\eqref{bd:eq:mod-sharp-scale} has constants independent of the
coefficient field. The extensions in
Corollary~\ref{bd:cor:mod-maps-phases} use the larger degree budget
$(q-1)d$; their block length and exponent reflect this dependence.

\subsection{Complex MOD phases over coprime fields}
\label{phase:subsec:main}

We now bound a single modular phase on all input bits. This target
is complex-valued; it is different from the Boolean XOR of MOD
indicators in the preceding subsection. The modulus of the target
and the characteristic of the coefficient field remain independent.
For integers $p\ge2$, $n\ge0$, and $D\ge1$, define
\begin{equation}\label{phase:eq:gamma}
 \Gamma_p(n,D)=\exp\!\left[-\frac3{32p^2}
       \left\lfloor\frac{n}{86p^2D^2+1}\right\rfloor\right].
\end{equation}

\begin{theorem}[Complex modular phases against Boolean-valued polynomials]
\label{phase:thm:coprime}
Let $p\ge2$ be an integer, let $q$ be a prime power with
$\gcd(p,q)=1$, and let $n,d\ge1$ be integers. For every
Boolean-valued polynomial $P:\{0,1\}^n\to\{0,1\}$ represented
over $\F_q$ with degree at most $d$, and every $1\le j<p$,
\begin{equation}\label{phase:eq:main}
 \left|\E_x(-1)^{P(x)}e^{2\pi i j|x|/p}\right|
 \le\Gamma_p(n,d).
\end{equation}
In particular, if $n\ge174p^2d^2$, then
\begin{equation}\label{phase:eq:asymptotic}
 \left|\E_x(-1)^{P(x)}e^{2\pi i j|x|/p}\right|
 \le\exp\!\left(-\frac{n}{1856p^4d^2}\right).
\end{equation}
The constants are independent of $q$. Thus for each fixed $p$ the
bound is $\exp[-\Omega_p(n/d^2)]$ once $n\ge C_p d^2$.
For $q=2$ every polynomial test is Boolean-valued and $p$ is odd;
for odd $q$, even target moduli coprime to $q$ are allowed as well.
\end{theorem}

The proof chooses an evaluation basis maximizing a real projection
of the complex phase. A diagonal operator supplies enough valid
basis exchanges to force a positive correlation with the associated
versatile sign. We then transfer the versatile XOR bound to products
of phases using a complex remainder with small average absolute value.

\begin{lemma}[A versatile sign correlated with a modular phase]
\label{phase:lem:weighted-basis}
Let $p,q$ satisfy the assumptions of Theorem~\ref{phase:thm:coprime},
let $m=2r+1\ge1$ be odd, and let $\zeta\in\mathbb C$ be any
primitive $p$-th root of unity. There are a complex number
$\lambda$ with $|\lambda|=1$ and a Boolean function $h$ on $m$
bits, versatile over $\F_q$, such that, for
\[
 \phi(x)=\lambda\zeta^{|x|},\qquad
 S=(-1)^h,\qquad \kappa=\frac{\sqrt3}{2p},
\]
we have
\begin{equation}\label{phase:eq:witness}
 \operatorname{Re}\E_x[\phi(x)S(x)]\ge\kappa.
\end{equation}
Consequently, for every real $c\ge0$, the complex-valued
function $b=\phi-cS$ obeys
\begin{equation}\label{phase:eq:remainder}
 \E|b|\le\sqrt{1+c^2-2c\kappa}.
\end{equation}
\end{lemma}

\begin{proof}
Let $\Omega=\{0,1\}^m$, and let $V_r$ be its degree-at-most-$r$
polynomial function space over $\F_q$. For $0\le k<p$, put
\[
 \phi_k(x)=e^{-i\pi/(2p)}\zeta^{|x|+k},\qquad
 w_k(x)=\operatorname{Re}\phi_k(x).
\]
Since $\zeta$ is primitive, the $p$ possible projected values, in
decreasing order, are
\[
 c_a=\cos\frac{(a+1/2)\pi}{p}\qquad(0\le a<p).
\]
Let $\delta_a=\min_{b\ne a}|c_a-c_b|$. We first prove
\begin{equation}\label{phase:eq:weight-gap}
 \sum_{a=0}^{p-1}\delta_a\ge\frac74.
\end{equation}
Set $\alpha=\pi/(2p)$ and
$g_a=c_a-c_{a+1}=2\sin\alpha\sin((a+1)\pi/p)$ for
$0\le a\le p-2$. The sequence $(g_a)$ is unimodal and has
$g_0=g_{p-2}$. The endpoint nearest gaps are $g_0,g_{p-2}$,
and each interior nearest gap is the minimum of its two adjacent
gaps. If $k$ is a peak index, then $\min(g_{a-1},g_a)=g_{a-1}$
for $a\le k$ and equals $g_a$ for $a>k$, so
\[
 \sum_{a=1}^{p-2}\min(g_{a-1},g_a)
 =\sum_{a=0}^{p-2}g_a-g_k
 =\sum_{a=0}^{p-2}g_a-\max_{0\le a\le p-2}g_a.
\]
With empty sums interpreted as zero, this identity also covers a peak
at either endpoint, including $p=2$ and $p=3$. Consequently,
\[
 \sum_a\delta_a
 =\sum_{a=0}^{p-2}g_a+g_0+g_{p-2}
                       -\max_{0\le a\le p-2}g_a
 \ge 2\cos\alpha(1+4\sin^2\alpha)-2\sin\alpha.
\]
For $p\ge3$, put $s=\sin\alpha\le1/2$ and use
$\cos\alpha\ge1-s^2$ to lower-bound the last expression by
\[
 2-2s+6s^2-8s^4
 \ge2-2s+4s^2
 =\frac74+4(s-1/4)^2.
\]
For $p=2$, the gap sum is $2\sqrt2$, so
\eqref{phase:eq:weight-gap} holds in all cases.

For each $k$, choose $E_k\subseteq\Omega$ maximizing
$\sum_{x\in E_k}w_k(x)$ among sets whose point evaluations form
a basis of $V_r^*$. Such sets exist because all point evaluations
span the dual space, and $|E_k|=2^{m-1}$. Put $F_k=\Omega\setminus E_k$.
Weighted self-duality \eqref{bd:eq:weighted-self-duality}, as proved
in Theorem~\ref{bd:thm:balanced-transfer}, implies that restriction
to $F_k$ is also an isomorphism. Thus $h_k=\ind_{F_k}$ is balanced
and versatile over $\F_q$, with sign $S_k$ equal to $+1$ on $E_k$
and $-1$ on $F_k$.

Fix $k$ temporarily. Define the square matrix $M$, with rows
indexed by $F_k$ and columns by $E_k$, by
\begin{equation}\label{phase:eq:evaluation-matrix}
 u|_{F_k}=M(u|_{E_k})\qquad(u\in V_r).
\end{equation}
If $M_{f,e}\ne0$, replacing $e$ by $f$ in $E_k$ gives another
evaluation basis. Maximality of $E_k$ implies
\begin{equation}\label{phase:eq:exchange-order}
 M_{f,e}\ne0\quad\Longrightarrow\quad w_k(e)\ge w_k(f).
\end{equation}

Adjoin to $\F_q$ an algebraic primitive $p$-th root $\xi$, obtaining
a field $K$. This is possible because the characteristic does not
divide $p$. This algebraic root is distinct in role from the complex
root $\zeta$ used to measure correlation. Extend $V_r$ to $K$, and
set $T(x)=\xi^{|x|}$. The proof of
Lemma~\ref{bd:lem:mod-interpolation} gives
\begin{equation}\label{phase:eq:operator-splitting}
 K^\Omega=V_r\oplus TV_r.
\end{equation}
Explicitly, $y_i=\xi^{x_i}=1+(\xi-1)x_i$ gives a basis $y_A$;
$V_r$ is spanned by the $y_A$ with $|A|\le r$, whereas
$Tx_A$ for $|A|\le r$ is a combination of $y_B$ with
$|B|\ge m-|A|\ge r+1$. Both spaces have dimension $2^{m-1}$.
Evaluation bases and $M$ are unchanged by scalar extension.

Let $D_{E_k},D_{F_k}$ be diagonal matrices with entries $T(e),T(f)$.
The matrix
\begin{equation}\label{phase:eq:exchange-matrix}
 A=D_{F_k}M-MD_{E_k}
\end{equation}
is invertible over $K$. Indeed, if $Az=0$, let $u\in V_r$ be
the unique function with $u|_{E_k}=z$ and hence $u|_{F_k}=Mz$.
The equality $D_{F_k}Mz=MD_{E_k}z$ says that $Tu$ also satisfies
the evaluation relation \eqref{phase:eq:evaluation-matrix}, so
$Tu\in V_r$. But $Tu\in TV_r$ and the sum in
\eqref{phase:eq:operator-splitting} is direct. Thus $Tu=0$;
since $T$ is nowhere zero, $u=z=0$.

A nonzero term in the determinant expansion yields a bijection
$\pi_k:E_k\to F_k$ with
\[
 (T(\pi_k(e))-T(e))M_{\pi_k(e),e}\ne0
 \qquad(e\in E_k).
\]
Every matched pair is therefore a valid individual basis exchange
and has different Hamming-weight residues modulo $p$. Its projected
weights are distinct. Let $\Delta_k(x)$ be the nearest gap
$\delta_a$ corresponding to $w_k(x)=c_a$. By
\eqref{phase:eq:exchange-order}, each matched pair satisfies
\[
 w_k(e)-w_k(\pi_k(e))
 \ge\max\{\Delta_k(e),\Delta_k(\pi_k(e))\}
 \ge\frac{\Delta_k(e)+\Delta_k(\pi_k(e))}{2}.
\]
Since the matching covers all points,
\[
 \operatorname{Re}\E[\phi_k S_k]
 =2^{-m}\sum_{e\in E_k}(w_k(e)-w_k(\pi_k(e)))
 \ge\frac12\E_x\Delta_k(x).
\]
For every fixed $x$, varying $k$ traverses all $p$ projected
values exactly once. Averaging over $k$ and using
\eqref{phase:eq:weight-gap} gives
\[
 \frac1p\sum_{k=0}^{p-1}\operatorname{Re}\E[\phi_k S_k]
 \ge\frac1{2p}\sum_{a=0}^{p-1}\delta_a
 \ge\frac7{8p}\ge\frac{\sqrt3}{2p}.
\]
Choose a $k$ attaining at least this average and put
$\lambda=e^{-i\pi/(2p)}\zeta^k$, $h=h_k$.
Only individual exchanges were used; no simultaneous exchange of
all matched pairs is asserted.

Finally, $|\phi|=|S|=1$ and \eqref{phase:eq:witness} give, for $c\ge0$,
\[
 \E|\phi-cS|^2
 =1+c^2-2c\operatorname{Re}\E[\phi S]
 \le1+c^2-2c\kappa.
\]
Cauchy--Schwarz proves \eqref{phase:eq:remainder}.
\end{proof}

\begin{lemma}[Transfer with a complex remainder]
\label{phase:lem:complex-transfer}
Let $h$ be Boolean-valued and versatile over a field $K$ on an odd
number $m$ of bits, and write $S=(-1)^h$. Suppose a complex-valued
function $\phi$ has a decomposition $\phi=cS+b$, where
$c\in\mathbb C$ and $\E|b|\le\beta$. Then every Boolean-valued
degree-at-most-$d$ polynomial $P$ over $K$ on $t$ disjoint $m$-bit
blocks satisfies
\begin{equation}\label{phase:eq:complex-transfer}
 \left|\E(-1)^P\prod_{i=1}^t\phi(x^{(i)})\right|
 \le\left(\beta+\frac{4|c|d}{\sqrt m}\right)^t.
\end{equation}
\end{lemma}

\begin{proof}
Expand the product of $cS+b$ across blocks. In a term with $s$
sign factors, condition on all $t-s$ blocks carrying $b$.
The restricted polynomial remains Boolean-valued of degree at most
$d$, so \cite[Corollary~3.4(1)]{mainrev} bounds its correlation
with the remaining XOR by $(4d/\sqrt m)^s$. For $s=0$ use the
bound one. Taking absolute values of the complex factors outside
the conditional expectation and using independence bounds the term
by $|c|^s(4d/\sqrt m)^s\beta^{t-s}$. Sum over the subsets of
active blocks. No degree bound on $b$ or positivity of $b$ is needed.
\end{proof}

\begin{proof}[Proof of Theorem~\ref{phase:thm:coprime}]
First let $\zeta$ be any primitive $p$-th root. On each odd block
length $m$, choose $\phi=\lambda\zeta^{|x|}$ and $S$ as in
Lemma~\ref{phase:lem:weighted-basis}. Put
$\kappa=\sqrt3/(2p)$, $c=\kappa/2$, and $b=\phi-cS$.
Then $\E|b|\le\sqrt{1-3\kappa^2/4}$. Applying
Lemma~\ref{phase:lem:complex-transfer} gives
\begin{equation}\label{phase:eq:block-bound}
 \left|\E(-1)^P\zeta^{|x|}\right|
 \le\left(\sqrt{1-3\kappa^2/4}
              +\frac{2\kappa d}{\sqrt m}\right)^t,
 \qquad n=tm.
\end{equation}
The rotation $\lambda^t$ in the product of the $\phi$'s has
modulus one. Choose $m=86p^2d^2+1$, which is odd. Since
$86>256/3$, we have $4d/\sqrt m\le\kappa/2$, and hence
\[
 \sqrt{1-3\kappa^2/4}+\frac{2\kappa d}{\sqrt m}
 \le1-\frac{3\kappa^2}{8}+\frac{\kappa^2}{4}
 =1-\frac{\kappa^2}{8}=1-\frac3{32p^2}.
\]
For general $n$, use $t=\lfloor n/m\rfloor$ full blocks and
condition on the remaining bits. Their phase factor has modulus
one, and restriction preserves the test degree and Boolean-valuedness.
If $t=0$, use the trivial bound one. Otherwise apply
\eqref{phase:eq:block-bound} conditionally and average. The inequality
$(1-3/(32p^2))^t\le e^{-3t/(32p^2)}$ proves $\Gamma_p(n,d)$.

For $1\le j<p$, the root $e^{2\pi i j/p}$ has order
$p'=p/\gcd(p,j)\ge2$, which is still coprime to $q$.
Apply the primitive-root result with $p'$ and use
$\Gamma_{p'}(n,d)\le\Gamma_p(n,d)$; both the inverse square
and the floor in its exponent are at least as large for $p'$.
Finally, $m\le87p^2d^2$ and $n\ge174p^2d^2$ imply $n\ge2m$,
so $\lfloor n/m\rfloor\ge n/(2m)$. Thus the exponent in
$\Gamma_p(n,d)$ is at most
\[
 -\frac3{32p^2}\frac{n}{174p^2d^2}
 =-\frac{n}{1856p^4d^2},
\]
proving \eqref{phase:eq:asymptotic}.
\end{proof}

The maximizing evaluation bases are only auxiliary witnesses.
The target phase is explicitly evaluated from $|x|\bmod p$;
there is no need to construct a basis or a versatile function
in order to evaluate it. Averaging the projected gaps over rotations
improves the witness correlation to order $1/p$, and hence gives
the $p^4$ denominator above. We do not claim optimality in $p$:
already the constant test at $j=1$ has correlation
$|\cos(\pi/p)|^n=\exp[-\Theta(n/p^2)]$ as $p\to\infty$.
Thus a quadratic loss in $p$ is necessary for a uniform bound of
this form, while the present proof gives a quartic loss.

\subsection{Boolean maps, additive characters, and centered MOD}
\label{phase:subsec:corollaries}

\begin{corollary}[Modular phases against maps and additive characters]
\label{phase:cor:maps-characters}
Let $p\ge2$, let $q=\ell^s$ be a prime power with $\gcd(p,q)=1$,
and let $n,d\ge1$. Put $\zeta_p=e^{2\pi i/p}$. For every polynomial
$P:\{0,1\}^n\to\F_q$ of degree at most $d$ and $1\le j<p$:
\begin{enumerate}[label=(\arabic*)]
\item For every map $g:\F_q\to\{0,1\}$,
\begin{equation}\label{phase:eq:maps}
 \left|\E_x\zeta_p^{j|x|}(-1)^{g(P(x))}\right|
 \le\Gamma_p(n,(q-1)d).
\end{equation}
\item For every nontrivial additive character $\chi$ of $\F_q$,
\begin{equation}\label{phase:eq:additive}
 \left|\E_x\zeta_p^{j|x|}\chi(P(x))\right|
 \le\min\left\{1,\frac q2\Gamma_p(n,(q-1)d)\right\}.
\end{equation}
Here the characters are
\[
 \chi_a(z)=\exp\!\left(\frac{2\pi i}{\ell}
       \Tr_{\F_q/\F_\ell}(az)\right),\qquad a\in\F_q^*.
\]
For prime $q$ this includes the usual phases $e^{2\pi i aP/q}$.
\end{enumerate}
For fixed coprime $p,q$, both estimates give
$\exp[-\Omega_{p,q}(n/d^2)]$ when $n\ge C_{p,q}d^2$.
More explicitly, if $n\ge174p^2(q-1)^2d^2$, the first bound is at
most $\exp[-n/(1856p^4(q-1)^2d^2)]$ and the second is at most
$q/2$ times this quantity, capped at one.
\end{corollary}

\begin{proof}
Univariate interpolation represents $g$ by a polynomial of degree
at most $q-1$. Thus $g\circ P$ is Boolean-valued of degree at most
$(q-1)d$, and Theorem~\ref{phase:thm:coprime} proves (1).
For (2), use $\sum_{b\in\F_q}\chi(b)=0$ and the pointwise identity
\[
 \chi(P(x))=-\frac12\sum_{b\in\F_q}
           \chi(b)(-1)^{\ind[P(x)=b]}.
\]
Apply (1) to each fiber indicator and sum absolute values.
This cancellation is independent of the mean of the target phase.
For example, the prefactor can be absorbed with exponent
$-n/(3712p^4(q-1)^2d^2)$ once, in addition,
$n\ge3712p^4(q-1)^2d^2\ln q$. This justifies the stated
fixed-modulus asymptotic bound.
\end{proof}

\begin{corollary}[Centered Boolean MOD indicators]
\label{phase:cor:centered}
Under the assumptions of Theorem~\ref{phase:thm:coprime}, put
$f_p(x)=\ind[|x|\equiv0\pmod p]$. Every Boolean-valued
degree-at-most-$d$ polynomial $P$ over $\F_q$ satisfies
\begin{equation}\label{phase:eq:centered}
 \left|\E_x(-1)^{P(x)}\left(f_p(x)-\frac1p\right)\right|
 \le\frac{p-1}{p}\Gamma_p(n,d).
\end{equation}
Equivalently,
\begin{equation}\label{phase:eq:bias-term}
 \left|\E(-1)^{f_p+P}
       -\left(1-\frac2p\right)\E(-1)^P\right|
 \le\frac{2(p-1)}p\Gamma_p(n,d).
\end{equation}
The centering here is at $1/p$, not at the exact finite-$n$ mean.
If $a=\E f_p$, then also
\[
 \left|\E(-1)^P(f_p-a)\right|
 \le\frac{2(p-1)}p\Gamma_p(n,d).
\]
For arbitrary Boolean maps of degree-$d$ polynomial outputs, the
same statements hold with $d$ replaced by $(q-1)d$.
\end{corollary}

\begin{proof}
The roots-of-unity identity is
\[
 f_p(x)-\frac1p=\frac1p\sum_{j=1}^{p-1}e^{2\pi i j|x|/p}.
\]
Apply Theorem~\ref{phase:thm:coprime} term by term to obtain
\eqref{phase:eq:centered}; the identity $(-1)^{f_p}=1-2f_p$
then gives \eqref{phase:eq:bias-term}. Applying
\eqref{phase:eq:centered} also to the constant test $P=0$
bounds $|a-1/p|$ by $(p-1)\Gamma_p(n,d)/p$. The triangle
inequality proves the assertion centered at $a$.
Finally use Corollary~\ref{phase:cor:maps-characters}(1) for the
Boolean-map version.
\end{proof}

In particular, the exponentially small centered correlation does
not remove the bias contribution to ordinary Boolean correlation:
for fixed $p\ge3$, the constant test has correlation tending to
$1-2/p$. The complex-phase statement has no such constant bias term.

\paragraph{Acknowledgments.} Most of the work was done while the author was attending the Pseudorandomness and High-Dimensional Expansion program at Simons Institute in Fall 2026. The author thanks
the Simons Institute for its hospitality and support.

\paragraph{AI Disclosure.} Following the work of \cite{mainrev}, the author started exploring the questions mentioned in the introduction. The current results are obtained through numerous interactions between the author and ChatGPT Astra, where the author used Astra substantially for exploring proof ideas, literature survey, and drafting the manuscript.

\appendix
\section{The full criterion: long pairs, subspaces, and rank distance}\label{app:full-criterion}

The original condition counts only the largest shift. For projections we
can collect \emph{all} gaps longer than $d$ without loss. The following
linear-algebra fact holds over every field.

\begin{lemma}[Filtered normal form of a projection]
\label{lem:projection-normal}
Let $Q$ be a projection, meaning a linear operator satisfying
$Q^2=Q$, on a finite-dimensional filtered vector space over a field $k$.
There is a filtration-adapted weighted basis consisting of eigenvectors
$e$ with $Qe=0$ or $Qe=e$
and disjoint pairs $(u_i,v_i)$ with
\[
 Qu_i=v_i,\qquad Qv_i=v_i,\qquad
 w(u_i)=a_i<b_i=w(v_i).
\]
\end{lemma}
\begin{proof}
\emph{Step 1: record the vectors that have not yet split into eigenvectors.}
Put $K=\ker Q$ and $I=\im Q$. Since $Q$ is a projection, every
vector has the unique decomposition $x=(x-Qx)+Qx\in K\oplus I$.
For every jump weight $s$, form the quotient
\[
 M_s=F_s/\bigl((F_s\cap K)+(F_s\cap I)\bigr).
\]
Inclusion of filtered spaces induces linear maps between successive
$M_s$. This sequence is zero before the first jump and after the last,
because $K\oplus I$ is the whole space. A class in $M_s$ records a
vector already present in $F_s$ whose two eigencomponents cannot yet
both be taken in $F_s$.

\emph{Step 2: choose generators with definite birth and death weights.}
We spell out the elementary elimination used on this finite sequence
of vector spaces and maps. Maintain a basis at the current step, with
each basis vector represented by the image of a generator from an
earlier step, called its birth. For the next map, consider the flag
spanned by current generators born no later than each possible weight.
Choose a basis of the kernel adapted to its intersections with this
flag, and extend it to a basis of the current space adapted to the
same flag. This is ordinary basis extension along a nested list of
subspaces.

The resulting basis change only combines a generator with generators
born no later than it. It can therefore be made consistently along
their earlier images, from that generator's birth onward. At each
earlier step it is an invertible change among the generators then
present; generators that already died are left unchanged. Declare the
kernel generators dead at the next step. The images of the remaining
generators are independent, and extend them to a basis of the next
space, assigning the new vectors that step as their birth. Continue
until the terminal zero space.

We obtain intervals $[a_i,b_i)$: generator $i$ is born at $a_i$,
has nonzero images at all steps $a_i\le s<b_i$, and has zero image
at $b_i$. The surviving generator classes form a basis of every
$M_s$. In particular, $\dim M_s$ is the number of intervals containing
$s$. This is the interval decomposition needed here; the construction
above proves it using finite-dimensional elimination.

\emph{Step 3: lift each interval to a projection pair.}
Lift its birth generator to $u_i\in F_{a_i}$. Since its image in
$M_{b_i}$ is zero, write
\[
 u_i=c_i+v_i,\qquad
 c_i\in F_{b_i}\cap K,\quad v_i\in F_{b_i}\cap I.
\]
The decomposition is unique, so $Qu_i=v_i$ and $Qv_i=v_i$.
The vector $u_i$ has weight exactly $a_i$; an earlier representative
would contradict its birth. Both $c_i$ and $v_i$ have weight exactly
$b_i$. Indeed, if either had smaller weight, the other would too,
because $u_i\in F_{b_i^-}$, and the interval would have died before
$b_i$.

For intervals dying at the same $b$, the vectors $c_i$ are independent
modulo $F_{b^-}\cap K$. If a nontrivial linear combination belonged
to that space, the same combination of $v_i=u_i-c_i$ would belong
to $F_{b^-}\cap I$, since all these $u_i$ lie in $F_{b^-}$.
The corresponding combination of their classes in $M_{b^-}$ would
then be zero. This contradicts independence of the generators still
alive immediately before $b$. Interchanging $K$ and $I$ proves the
same assertion for the $v_i$.

\emph{Step 4: complete an adapted basis.}
In increasing order of death weights, extend the $c_i$ to a filtered
basis of $K$ and the $v_i$ to a filtered basis of $I$. The independence
just proved permits these extensions. Their union is a basis of the
whole space. Replace each selected $c_i$ by $u_i=c_i+v_i$; this is
an invertible basis change, since the corresponding $v_i$ is retained.
Give $u_i$ its weight $a_i$, and retain all other weights.

Every new basis vector of weight at most $s$ lies in $F_s$. Their
number is
\[
 \dim(F_s\cap K)+\dim(F_s\cap I)+\dim M_s=\dim F_s.
\]
Indeed, replacing $c_i$ by $u_i$ adds one vector at weights in
$[a_i,b_i)$ and changes the count nowhere else. The independent
vectors of weight at most $s$ therefore form a basis of $F_s$.
This proves the required adapted normal form.
\end{proof}

For $Q=\mu_f$, let $r_d(F,f)$ be the number of pairs in this normal
form with $b_i-a_i>d$. The next proposition in particular shows that
this number is independent of the choice of adapted normal form.
For any vector space $V$ over $k$, write
\[
 \operatorname{End}_{k}(V)
 =\{A:V\to V:\ A\text{ is }k\text{-linear}\}.
\]
These are its linear endomorphisms. In particular,
$\operatorname{End}_{\F_2}(B)$ consists of \emph{all} linear maps from
$B$ to itself, represented by $L\times L$ matrices over $\F_2$ after
a basis is chosen. They need not preserve multiplication or fix $1$;
the multiplication operators $\mu_f$ form only a special subclass.
For a filtration $F$ put
\[
 \mathcal E_d(F)=\{A\in\operatorname{End}_{\F_2}(B):
                         AF_s\subseteq F_{s+d}\text{ for every }s\}.
\]
This is a vector space of operators. In an adapted basis, its allowed
matrix entries are exactly those from weight $a$ to weight at most
$a+d$. In particular, the condition is on linear maps, not on the
degrees of polynomial expressions defining a multiplier.

For example, take $B=\F_2[x]/(x^2-x)$ with basis $(1,x)$ of weights
$(0,1)$. Using columns for inputs, we have
\[
 \mu_x=\begin{pmatrix}0&0\\1&1\end{pmatrix},\qquad
 \mathcal E_0(F)=
 \left\{\begin{pmatrix}a&b\\0&c\end{pmatrix}:a,b,c\in\F_2\right\}.
\]
The map $A(1)=0$, $A(x)=1$ belongs to $\mathcal E_0(F)$, but cannot
be multiplication by a function $g$: its value on $1$ would force
$g=0$. The fixed lower-left entry of $\mu_x-A$ also shows that the
minimum rank distance to $\mathcal E_0(F)$ is one, attained for example
by $A=\operatorname{diag}(0,1)$. This is the single long pair in the
normal form of $\mu_x$.

\begin{proposition}[Equivalent exact forms and simultaneous capping]
\label{prop:full-criterion}
For every coordinate-compatible filtration,
\begin{align}
 r_d(F,f)
 &=\sum_{s\text{ a jump of }F}
 \left[\dim(F_{s+d}+fF_s)-\dim(F_{s+d}+fF_{s^-})\right],
 \label{eq:subspace-criterion}\\
 &=\min_{A\in\mathcal E_d(F)}\rank(\mu_f-A).
 \label{eq:rank-distance-criterion}
\end{align}
If $r_d(F,f)>0$, there is another coordinate-compatible filtration whose
leading multiplication shift is greater than $d$ and whose leading rank
is exactly $r_d(F,f)$.
\end{proposition}
\begin{proof}
In the normal-form basis, the summand at $s=a_i$ in
\eqref{eq:subspace-criterion} counts $v_i$ exactly when $b_i>s+d$.
Earlier pairs are already included in $fF_{s^-}$, and eigenvectors add
nothing because $d\ge0$. This proves the first identity.

For the upper bound in \eqref{eq:rank-distance-criterion}, delete from
$\mu_f$ the arrows $u_i\mapsto v_i$ of length greater than $d$ and keep
every other arrow. The resulting operator lies in $\mathcal E_d(F)$ and
differs from $\mu_f$ in rank exactly $r_d(F,f)$.
For the reverse inequality, order the long pairs by nondecreasing $a_i$.
For $A\in\mathcal E_d(F)$ the matrix entry from $u_j$ to $v_i$ is zero
whenever $j\le i$, since $b_i>a_i+d\ge a_j+d$. The submatrix of
$\mu_f-A$ on these columns and rows is therefore triangular with diagonal
one, and has full rank $r_d(F,f)$.

Let $D$ be the smallest gap greater than $d$ and define
\begin{equation}\label{eq:capped-filtration}
 G_s=F_s+fF_{s-D}.
\end{equation}
Coordinate multipliers commute with $\mu_f$, so $x_jG_s\subseteq G_{s+1}$.
Idempotence also gives $fG_s\subseteq G_{s+D}$. 
To see why no preimage vector appears earlier, write $u_i=c_i+v_i$ as in
Lemma~\ref{lem:projection-normal}. The $c_i$'s together with the remaining
kernel eigenvectors form a basis of $\ker\mu_f$. For $s<a_i$, the
projection of $F_s$ onto $\ker\mu_f$ along $\im\mu_f$ is spanned by
the kernel eigenvectors already present and the $c_j$'s with $a_j\le s$,
so it does not contain $c_i$. Since $fF_{s-D}\subseteq\im\mu_f$ is
spanned entirely by image basis vectors, adding it leaves this kernel
projection unchanged. Hence $u_i\notin G_s$ for $s<a_i$.
In the normal-form basis, the weight of $u_i$ therefore stays $a_i$ and that of $v_i$ becomes
$\min\{b_i,a_i+D\}$; eigenvector weights stay unchanged. Thus all long
gaps become $D$, all other gaps remain at most $d$, and the leading rank
is exactly their number.
\end{proof}

\begin{definition}[Optimized rank density]\label{def:optimized-rank}
Define
\begin{equation}\label{eq:optimized-rank}
 R_d(f)=L^{-1}\max_{F\text{ coordinate-compatible}}r_d(F,f).
\end{equation}
The maximum exists: all candidate counts are integers in $[0,L/2]$,
and the trivial filtration with every basis weight zero supplies count
zero. Thus the set of candidate values is nonempty and finite.
\end{definition}
By Proposition~\ref{prop:full-criterion}, this is also the largest
normalized leading rank at any shift greater than $d$, with value
zero when there is no such positive-rank certificate. In particular,
the full sufficient condition and its consequence are
\begin{equation}\label{eq:full-sufficient-condition}
 \boxed{R_d(f)\ge\alpha
 \quad\Longrightarrow\quad
 \rho_d(f^{\oplus t})\le(1-2\alpha)^t\le e^{-2\alpha t}.}
\end{equation}
This formulation is lossless within the entire filtration method.
The rank-distance minimum is over \emph{all linear operators} of
filtration degree at most $d$, not just multiplication operators.

\begin{corollary}[An explicit ordinary-degree certificate]
\label{cor:ordinary-all-gaps}
Let $V_k$ be the degree-at-most-$k$ polynomials, with $V_k=0$ for $k<0$
and $V_k=B$ for $k\ge m$. Then
\begin{equation}\label{eq:ordinary-all-gaps}
 C_d(f):=2^{-m}\sum_{k=0}^{m-d-1}
 \left[\dim(V_{k+d}+fV_k)-\dim(V_{k+d}+fV_{k-1})\right]
 \le R_d(f).
\end{equation}
An empty sum is zero, and $\rho_d(f^{\oplus t})\le(1-2C_d(f))^t$.
\end{corollary}
\begin{proof}
Apply \eqref{eq:subspace-criterion} to $F_s=V_{\lfloor s\rfloor}$.
All terms with $k+d\ge m$ vanish. Since ordinary-degree gaps are
integers, the filtration $G_s=F_s+fF_{s-(d+1)}$ caps every gap greater
than $d$ at $D=d+1$. Its degree-$D$ symbol has rank precisely the
numerator in \eqref{eq:ordinary-all-gaps}. If this rank is positive,
the symbol is the leading operator; if it is zero, the asserted
correlation bound is the trivial bound one.
\end{proof}
The computable statistic $C_d$ uses only one filtration. The full theorem
optimizes over all compatible filtrations and is not restricted to this
ordinary-degree choice.

\end{document}